\documentclass[aps,prl,reprint,amsmath,amssymb,nofootinbib,raggedbottom,floatfix,superscriptaddress]{revtex4-2}
\usepackage[T1]{fontenc}
\usepackage{lmodern}
\usepackage{xcolor}
\usepackage{amsthm,mathtools,bm,booktabs,graphicx,tikz}
\usetikzlibrary{arrows.meta,calc}
\definecolor{prlgroup}{RGB}{241,244,249}
\definecolor{prlhighlight}{RGB}{231,241,253}
\definecolor{prlblue}{RGB}{16,78,158}
\definecolor{prlmuted}{RGB}{135,140,148}
\newcommand{\rowtint}[1]{\makebox[0pt][l]{\hspace{-4pt}\smash{\color{#1}\rule[-4.1pt]{\textwidth}{13.1pt}}}}
\usepackage[colorlinks=true,linkcolor=blue,citecolor=blue,urlcolor=blue]{hyperref}
\hypersetup{
  pdftitle={Norm-Tight Block-Encodings for Quantum Matrix Functions: Unifying Fractional Dynamics and Non-Hermitian Polynomials},
  pdfauthor={Chao Wang}
}

\newtheorem{theorem}{Theorem}
\newtheorem{lemma}{Lemma}

\newtheorem{definition}{Definition}

\newcommand{\ii}{\mathrm i}

\newcommand{\R}{\mathbb R}
\newcommand{\C}{\mathbb C}
\newcommand{\norm}[1]{\left\lVert#1\right\rVert}
\newcommand{\ket}[1]{\lvert#1\rangle}
\newcommand{\bra}[1]{\langle#1\rvert}
\DeclareMathOperator{\Rea}{Re}
\DeclareMathOperator{\Ima}{Im}
\DeclareMathOperator{\Res}{Res}
\DeclareMathOperator{\dist}{dist}
\DeclareMathOperator{\poly}{poly}

\newcommand{\casql}{Laboratory of Quantum Information, University of Science and Technology of China, Hefei, Anhui, 230026, China}
\newcommand{\casex}{Anhui Province Key Laboratory of Quantum Network, University of Science and Technology of China, Hefei 230026, China}
\newcommand{\aihf}{Institute of Artificial Intelligence, Hefei Comprehensive National Science Center, Hefei, Anhui, 230088, China}
\newcommand{\origin}{Origin Quantum Computing Technology (Hefei) Co., Ltd., Hefei, Anhui, 230026, China}

\begin{document}

\title{Norm-Tight Block-Encodings for Quantum Matrix Functions: Unifying Fractional Dynamics and Non-Hermitian Polynomials}

\author{Chao Wang}
\thanks{These authors contributed equally to this work.}
\affiliation{\origin}
\author{Xi-Ning Zhuang}
\thanks{These authors contributed equally to this work.}
\affiliation{\origin}
\author{Menghan Dou}
\affiliation{\origin}
\author{Zhao-Yun Chen}
\email{chenzhaoyun@iai.ustc.edu.cn}
\affiliation{\aihf}
\author{Yu-Chun Wu}
\email{wuyuchun@ustc.edu.cn}
\affiliation{\casql}
\affiliation{\casex}
\affiliation{\aihf}
\author{Guo-Ping Guo}
\email{gpguo@ustc.edu.cn}
\affiliation{\casql}
\affiliation{\casex}
\affiliation{\aihf}
\affiliation{\origin}

\date{\today}

\begin{abstract}
Unitary block-encodings of matrix functions $f(A)/C$ use $\mathcal{O}(C\|u_0\|/\|f(A)u_0\|)$ state-preparation queries, yet structure-blind scales $C$ can exceed the optimal class norm $C_\star$ exponentially. We introduce norm-tight output block-encodings ($C=\Theta(C_\star)$) attaining optimal initial-state queries and unifying QSVT, LCHS, and disk dilation. Using numerical ranges, we give circuits for all-order fractional dynamics ($\alpha>0$) and degree-$d$ polynomials, yielding exponential amplification gains ($3^d\to 4$), $\mathcal{O}(t^\alpha)$ fast-forwarding, and tight lower bounds.
\end{abstract}

\maketitle

Quantum algorithms for physical simulation, scientific computing, and quantitative finance~\cite{Shor1997Factoring,Liu2021Dissipative,Stamatopoulos2024Pricing} frequently reduce to preparing a normalized matrix-function state $f(A)u_0/\|f(A)u_0\|$ from an initial state $b=u_0/\|u_0\|$. Because quantum circuits are unitary, standard algorithms embed a rescaled operator $f(A)/C$ as a subspace block of a unitary $V$, with subnormalization $C\ge\|f(A)\|$~\cite{Gilyen2019}. Post-selection succeeds with probability $\|f(A)b\|^2/C^2$, and amplitude amplification requires $\Theta(C\|u_0\|/\|f(A)u_0\|)$ invocations of both the matrix block-encoding and initial-state preparation circuits~\cite{Brassard2002,Yoder2014}. Thus, the end-to-end quantum runtime scales linearly with $C$.

Substantial progress has reduced the per-block query cost of implementing $f(A)/C$, spanning Taylor linear combinations of unitaries (LCU)~\cite{Berry2015Taylor}, quantum signal processing (QSP) and singular value transformation (QSVT)~\cite{Low2017QSP,Gilyen2019,Dong2021Phases,Haah2019,Lu2026UN}, linear combinations of Hamiltonian simulations (LCHS)~\cite{An2023LCHS,An2026ImprovedLCHS,LowSomma2025,HuangAn2025,ApelBerntson2026,An2024Laplace}, generalized QSP (GQSP) with unitary dilation~\cite{Motlagh2024GQSP,Gutierrez2026Regular,Weyl2026,Wang2026LCHM}, contour quadrature~\cite{Takahira2022,Chen2026Contour,Wang2026CBMD}, Faber expansions~\cite{LowSu2024,ZhangWuYuan2025}, rational or matrix-sign embeddings~\cite{Shen2024Rational,Wang2026Sign,Childs2017QLS}, and Schr\"odingerization~\cite{Jin2024Schrodingerization,Jin2025Fractional,AnTrivisa2026}. Yet optimizing per-block queries in isolation conceals a severe bottleneck: structure-blind constructions that use only the oracle norm $\|A/\alpha_A\|\le 1$ inherit Taylor or full-disk normalizations $C$ that can exceed the physical operator norm $\|f(A)\|$ \emph{exponentially} in evolution time $t$ or polynomial degree $d$, erasing any polynomial or logarithmic query advantage during state preparation.

In this Letter, we establish the \emph{norm-tight output block-encoding} (NTOBE) framework, which benchmarks any quantum matrix-function circuit against the minimal uniform scale $C_\star$ compatible with the structural promise on $A$. Attaining $C=\Theta(C_\star)$ guarantees worst-case optimal queries to initial-state preparation---extending recent linear-system state-query optimality~\cite{LowSu2026Preconditioning} to arbitrary matrix functions---and unifies disparate quantum algorithmic paradigms into a single geometric hierarchy organized by the numerical range $W(A)=\{v^\dagger Av:\|v\|=1\}$ (Table~\ref{tab:unification}). Harnessing this principle, we resolve two broad non-Hermitian problems with exponential amplification speedups over prior art: (i) Caputo time-fractional dynamics ${}^{\rm C}D_t^\alpha u=-Au$ across \emph{all} orders $\alpha>0$, seamlessly bridging subdiffusive fast-forwarding ($0<\alpha<1$), optimal Markovian LCHS ($\alpha=1$)~\cite{LowSomma2025}, damped wave sectors ($1<\alpha<2$), wave propagation ($\alpha=2$), and higher-order dispersion ($\alpha>2$); and (ii) arbitrary degree-$d$ polynomials $p(A)$ over any compact convex enclosure $K\supseteq W(A)$, combining the newly proved Crouzeix theorem ($\|p(A)\|\le 2\max_K|p|$)~\cite{LoristSchwenninger2026,Jin2026Crouzeix} with a single QSVT linear-system inversion to lower upwind-transport normalization from $3^d$ to at most $4$ while establishing a matching $\Omega(\alpha_A d^2/\operatorname{diam}K)$ query lower bound.

\begin{table*}[t]
\caption{Unifying landscape of quantum matrix-function algorithms under input oracle $X=A/\alpha_A$ ($\|X\|\le 1$) and structural promise $\mathcal{M}$. For polynomials $p(\alpha_A z)=\sum_{j=0}^d a_j z^j$ on a convex enclosure $K\supseteq W(A)$, $M=\max_K|p|$ and $D=\operatorname{diam}K$. In the NTOBE column, \textcolor{prlblue}{$\checkmark$} denotes $C=\Theta(C_\star)$ on $\mathcal{M}$, $\checkmark_{\mathbb{D}}$ denotes norm-tightness only on the full unit disk $\mathbb{D}$, and \textcolor{prlmuted}{$\times$} denotes non-tight or history-dilated normalization.}
\label{tab:unification}
\footnotesize
\setlength{\tabcolsep}{1.2pt}
\setlength{\aboverulesep}{0pt}
\setlength{\belowrulesep}{0pt}
\renewcommand{\arraystretch}{1.34}
\begin{tabular*}{\textwidth}{@{\hspace{4pt}}l@{\extracolsep{\fill}}llcll@{\hspace{4pt}}}
\toprule
\textbf{Method / paradigm} & \textbf{Promise $\mathcal{M}$} & \textbf{Output scale $C$} & \textbf{NTOBE} & \textbf{Queries $Q_{\mathrm{block}}$} & \textbf{Unification / key gain} \\
\midrule
\multicolumn{6}{@{\hspace{4pt}}l@{\hspace{4pt}}}{\rowtint{prlgroup}\textbf{(a) Degree-$d$ matrix polynomials $p(A)$}} \\
QSP / QSVT~\cite{Low2017QSP,Gilyen2019} & $W(X)\subseteq[-1,1]$ & $\Theta(\max_{[-\alpha_A,\alpha_A]}|p|)$ & \textcolor{prlblue}{$\checkmark$} & $\Theta(d)$ & Recovered (1D limit) \\
Monomial LCU & $\|X\|\le 1$ (disk) & $\sum_{j=0}^d|a_j|$ & \textcolor{prlmuted}{$\times$} & $\mathcal{O}(d)$ & $\le\sqrt{d+1}\times$ full-disk max \\
GQSP / LCHM~\cite{Motlagh2024GQSP,Gutierrez2026Regular,Weyl2026,Wang2026LCHM} & $\|X\|\le 1$ (disk) & $\max_{|z|\le\alpha_A}|p(z)|$ & $\checkmark_{\mathbb{D}}$ & $\Theta(d)$ & Up to $3^d$ blowup vs.\ $W(A)$ \\
Contour / Faber~\cite{Takahira2022,Chen2026Contour,LowSu2024,ZhangWuYuan2025} & $W(A)\subseteq K$ & Loose $\ell_1$ / ext. & \textcolor{prlmuted}{$\times$} & Multi-solve / Faber & No uniform $C_\star$ block \\
\rowtint{prlhighlight}\textbf{This work (Single-QSVT)} & $W(A)\subseteq K$ & \textcolor{prlblue}{$\bm{4M=\Theta(C_\star)}$} & \textcolor{prlblue}{$\checkmark$} & $\mathcal{O}((\alpha_A d^2/D)\log\epsilon_{\mathrm{BE}}^{-1})$ & \textbf{Tight $\Omega(\alpha_A d^2/D)$; $3^d\!\to\! 4$} \\
\midrule
\multicolumn{6}{@{\hspace{4pt}}l@{\hspace{4pt}}}{\rowtint{prlgroup}\textbf{(b) Non-unitary and Caputo fractional dynamics $E_\alpha(-t^\alpha A)$ ($\alpha>0$)}} \\
Taylor LCU~\cite{Berry2015Taylor} & $\|X\|\le 1$, $\alpha>0$ & $\Theta(\exp[t\alpha_A^{1/\alpha}])$ & \textcolor{prlmuted}{$\times$} & $\mathcal{O}(t\alpha_A^{1/\alpha}+\log\epsilon_{\mathrm{BE}}^{-1})$ & Exponential $C$ blowup \\
Schr\"odingerization~\cite{Jin2024Schrodingerization,Jin2025Fractional} & $L\succeq 0$, $\alpha>0$ & History-dilated & \textcolor{prlmuted}{$\times$} & $\poly(t,1/\epsilon)$ & History grid; non-log $\epsilon$ \\
Optimal LCHS~\cite{An2023LCHS,An2026ImprovedLCHS,LowSomma2025,HuangAn2025,ApelBerntson2026} & $L\succeq 0$, $\alpha=1$ & $\Theta(1)$ ($C_\star=1$) & \textcolor{prlblue}{$\checkmark$} & $\Theta(t\alpha_A\log\epsilon_{\mathrm{BE}}^{-1})$ & \textbf{Recovered at $\alpha=1$} \\
\rowtint{prlhighlight}\textbf{This work (Fractional)} & $L\succeq 0$ / sector & \textcolor{prlblue}{$\bm{\Theta(C_\star)}$} (Table~\ref{tab:fractional}) & \textcolor{prlblue}{$\checkmark$} & See Table~\ref{tab:fractional} & \textbf{$\mathcal{O}(t^\alpha)$ fast-fwd.; exp.\ gain} \\
\bottomrule
\end{tabular*}
\end{table*}

\emph{Universal norm-tightness and literature unification.}---We assume standard access to a controlled block-encoding $U_A$ and its adjoint~\cite{Gilyen2019} satisfying $(\bra{0^a}\otimes I)U_A(\ket{0^a}\otimes I)=X=A/\alpha_A$ with known $\alpha_A>0$ and $\|X\|\le 1$, counting each call to $U_A$ or $U_A^\dagger$ as one matrix query. Available structural knowledge restricts $X$ to an admissible class $\mathcal{M}$ (for instance, an additional certificate $\|A\|\le\rho\alpha_A$ restricts $\|X\|\le\rho<1$). Because any unitary subblock is a contraction, a single circuit scale $C$ valid across $\mathcal{M}$ cannot be smaller than the class benchmark
\begin{equation}
 C_\star(\mathcal{M})=\sup_{X\in\mathcal{M}}\|f(\alpha_A X)\|,\qquad 0<C_\star<\infty .
 \label{eq:benchmark}
\end{equation}
We define an NTOBE at normalized block error $\epsilon_{\mathrm{BE}}$ as a unitary $V$ whose all-zero auxiliary block $V_{00}$ satisfies $\|V_{00}-f(A)/C\|\le\epsilon_{\mathrm{BE}}$ for all $X\in\mathcal{M}$ at a known scale $C_\star\le C\le\gamma C_\star$, where $\gamma=\mathcal{O}(1)$ is independent of dimension, $\alpha_A$, $t$, $d$, and $\epsilon_{\mathrm{BE}}$.

Norm-tightness directly governs state preparation. Defining the intrinsic response ratio $R_f(A,u_0)=C_\star\|u_0\|/\|f(A)u_0\|$, the ideal success amplitude on $b=u_0/\|u_0\|$ is $\sqrt{p_{\mathrm{succ}}}=(C_\star/C)R_f^{-1}$. Here $R_f$ captures physical attenuation relative to the worst-case admissible input, whereas $C/C_\star$ is pure algorithmic overhead. Choosing $\epsilon_{\mathrm{BE}}\le\epsilon C_\star/(2CR_f)$ bounds the normalized output Euclidean error by $\epsilon$; with a constant-factor amplitude estimate (or adaptively via geometric amplitude estimation without prior norm knowledge; see Supplemental Material~\cite{SM}, Sec.~\ref{sec:SM-framework}), amplitude amplification prepares the state with $\Omega(1)$ success probability using
\begin{equation}
 Q_A^{\mathrm{state}}=\mathcal{O}\!\left[R_f\,Q_{\mathrm{block}}\!\left(\frac{\epsilon}{c R_f}\right)\right],\qquad
 Q_0^{\mathrm{state}}=\mathcal{O}(R_f)
 \label{eq:state-cost}
\end{equation}
matrix and initial-state queries, respectively, for a constant $c$ fixed by $\gamma$. Crucially, $Q_0^{\mathrm{state}}=\Theta(R_f)$ is worst-case optimal: for $f(x)=x$ and projector $P=\ket{0}\bra{0}+\ket{1}\bra{1}$ ($C_\star=1$), two initial-state unitaries rotating $\ket{2}\mapsto\sqrt{1-r^2}\ket{2}+r\ket{j}$ ($j=0,1$) differ in operator norm by $\mathcal{O}(r)$ where $r=1/R_f$, yet yield orthogonal target states $\ket{0},\ket{1}$, forcing $\Omega(R_f)$ state queries by hybrid distinguishability. Any non-tight encoding ($C\gg C_\star$) inflates \emph{both} $Q_0^{\mathrm{state}}$ and $Q_A^{\mathrm{state}}$ by $C/C_\star$.

Viewing $\mathcal{M}$ geometrically through $A=L+\ii H$---with Hermitian parts $L=(A+A^\dagger)/2$ and $H=(A-A^\dagger)/(2\ii)$ directly accessible via $(X\pm X^\dagger)/2$---and the numerical range $W(X)=W(A)/\alpha_A$ unifies existing quantum matrix-function frameworks (Table~\ref{tab:unification}):
(1) When $W(X)\subseteq[-1,1]$ (Hermitian contractions), spectral calculus yields $C_\star=\max_{x\in[-1,1]}|f(\alpha_A x)|$, attained for degree-$d$ polynomials in $d$ queries by QSP/QSVT~\cite{Low2017QSP,Gilyen2019}.
(2) When $\mathcal{M}$ comprises all contractions ($W(X)\subseteq\mathbb{D}=\{|z|\le 1\}$), von Neumann's inequality~\cite{SzNagy2010} yields $C_\star=\max_{|z|\le 1}|f(\alpha_A z)|$, attained for degree-$d$ polynomials in $\mathcal{O}(d)$ queries via GQSP with regular unitary dilation~\cite{Motlagh2024GQSP,Gutierrez2026Regular}, Weyl-calculus LCHS~\cite{Weyl2026}, or linear combinations of Hermitian matrices (LCHM)~\cite{Wang2026LCHM}. However, for any normalized polynomial $p(z)=\sum_{j=0}^d a_j z^j$, Parseval's identity on $|z|=1$~\cite{SteinShakarchi2003} and Cauchy--Schwarz give
\begin{equation}
 \sum_{j=0}^d |a_j|\le\sqrt{d+1}\left(\sum_{j=0}^d |a_j|^2\right)^{1/2}\le\sqrt{d+1}\max_{|z|\le 1}|p(z)|.
 \label{eq:parseval}
\end{equation}
Equation~\eqref{eq:parseval} reveals a fundamental limitation: full-disk methods can improve upon naive monomial-LCU normalization by \emph{at most} $\sqrt{d+1}$---and when series terms align at $X=-I$ (as in Mittag-Leffler Taylor truncations), full-disk processing gives \emph{zero} normalization gain over Taylor LCU. Achieving exponential state-preparation speedups strictly requires exploiting geometric promises $W(X)\subsetneq\mathbb{D}$.
(3) When $W(X)$ lies in the right half-disk ($L\succeq 0$, accretive generators), $\|e^{-tA}\|\le 1$ since $\frac{d}{dt}\|e^{-tA}v\|^2=-2v(t)^\dagger Lv(t)\le 0$, giving $C_\star=1$ for $e^{-tA}$, attained in optimal $\mathcal{O}(t\alpha_A\log(1/\epsilon_{\mathrm{BE}}))$ queries by LCHS~\cite{An2023LCHS,An2026ImprovedLCHS,LowSomma2025}. We now show that extending numerical-range promises beyond $e^{-tA}$ unlocks norm-tightness across all-order fractional dynamics and general non-Hermitian polynomials.

\begin{table*}[t]
\caption{Phase diagram of NTOBEs for the fractional Mittag-Leffler propagator $E_\alpha(-t^\alpha A)$ ($t\alpha_A^{1/\alpha}\ge 1$, $0<\epsilon_{\mathrm{BE}}<1/4$; for shorter times replace the dimensionless time factor by $1$). Shaded blue rows achieve constant normalization $C_\star=\Theta(1)$ and full $\Theta(\exp[t\alpha_A^{1/\alpha}])$ amplification gain over Taylor/disk LCU ($C_{\mathrm{Tay}}$). Here $c_\alpha=\cos[\pi/(2\alpha)]$, $K_\theta=\{re^{\ii\phi}:0\le r\le 1,\,|\phi|\le\theta\}$ (strict $K_\theta$ requires $\theta<\pi-\pi\alpha/2$), and in the last row $\|A\|\le\rho\alpha_A$ ($0<\rho\le 1$) and $c_\theta=\cos[(\pi-\theta)/\alpha]$ (recovering the half-disk row at $\rho=1,\theta=\pi/2$). ``Time-tight'' denotes matching lower bounds $\Omega(t\alpha_A^{1/\alpha})$ or $\Omega(t^\alpha\alpha_A)$ [Theorem~\ref{thm:higher}(iv)].}
\label{tab:fractional}
\footnotesize
\setlength{\tabcolsep}{1.2pt}
\setlength{\aboverulesep}{0pt}
\setlength{\belowrulesep}{0pt}
\renewcommand{\arraystretch}{1.34}
\begin{tabular*}{\textwidth}{@{\hspace{4pt}}l@{\extracolsep{\fill}}llll@{\hspace{4pt}}}
\toprule
\textbf{Order \& promise $\mathcal{M}$} & \textbf{Construction} & \textbf{Class norm $C_\star$} & \textbf{Gain $C_{\mathrm{Tay}}/C$} & \textbf{Queries $Q_{\mathrm{block}}$ \& optimality} \\
\midrule
Any $\alpha>0$, $\|X\|\le 1$ & Taylor LCU~\cite{Berry2015Taylor} & $\Theta(\exp[t\alpha_A^{1/\alpha}])$ & $1$ (baseline) & $\mathcal{O}(t\alpha_A^{1/\alpha}+\log\epsilon_{\mathrm{BE}}^{-1})$ \\
\midrule
\multicolumn{5}{@{\hspace{4pt}}l@{\hspace{4pt}}}{\rowtint{prlgroup}\textbf{Contractive regime ($0<\alpha\le 1$, accretive $L\succeq 0$): constant class norm $C_\star=1$}} \\
\rowtint{prlhighlight}$0<\alpha<1$, $L\succeq 0$ & CBMD + QSVT & \textcolor{prlblue}{$\bm{1}$} & $\Theta(\exp[t\alpha_A^{1/\alpha}])$ & $\mathcal{O}(t^\alpha\alpha_A\log^{2-\alpha}\epsilon_{\mathrm{BE}}^{-1})$ (\textbf{fast-fwd. $t^\alpha$}) \\
\rowtint{prlhighlight}$0<\alpha\le 1$, $L\succeq 0$ & Jacobi LCHS + tail & \textcolor{prlblue}{$\bm{1}$} & $\Theta(\exp[t\alpha_A^{1/\alpha}])$ & $\mathcal{O}(t\alpha_A^{1/\alpha}\log\epsilon_{\mathrm{BE}}^{-1})$ (\textbf{opt.\ LCHS}, $\alpha=1$) \\
\midrule
\multicolumn{5}{@{\hspace{4pt}}l@{\hspace{4pt}}}{\rowtint{prlgroup}\textbf{Super-first-order regime ($\alpha>1$): geometric suppression of exponential growth}} \\
$\alpha>1$, $L\succeq 0$ & Half-disk contour & $\Theta(\exp[c_\alpha t\alpha_A^{1/\alpha}])$ & $\Theta(\exp[(1-c_\alpha)t\alpha_A^{1/\alpha}])$ & $\mathcal{O}(t\alpha_A^{1/\alpha}\log\epsilon_{\mathrm{BE}}^{-1})$ (\textbf{time-tight}) \\
$\alpha=m\ge 2$, $L\succeq 0$ & $m$-clock + LCHS & $\Theta(\exp[c_m t\alpha_A^{1/m}])$ & $\Theta(\exp[(1-c_m)t\alpha_A^{1/m}])$ & $\mathcal{O}(t\alpha_A^{1/m}\log\epsilon_{\mathrm{BE}}^{-1})$ (\textbf{contour-free}) \\
\rowtint{prlhighlight}$1<\alpha<2$, strict $K_\theta$ & Keyhole contour & \textcolor{prlblue}{$\bm{\Theta(1)}$} & $\Theta(\exp[t\alpha_A^{1/\alpha}])$ & $\mathcal{O}(t^\alpha\alpha_A\log\epsilon_{\mathrm{BE}}^{-1})$ (\textbf{time-tight}) \\
$\alpha>2$, $K_\theta$, $\|X\|\le\rho$ & Offset contour & $\Theta(\exp[c_\theta t(\rho\alpha_A)^{1/\alpha}])$ & $\Theta(\exp[(1-c_\theta\rho^{1/\alpha})t\alpha_A^{1/\alpha}])$ & $\mathcal{O}(\rho^{-1}t(\rho\alpha_A)^{1/\alpha}\log\epsilon_{\mathrm{BE}}^{-1})$ \\
\bottomrule
\end{tabular*}
\end{table*}

\emph{All-order fractional dynamics and fast-forwarding.}---Non-Markovian relaxation, anomalous diffusion in complex media, and viscoelastic wave propagation~\cite{MetzlerKlafter2000,Gorenflo2020,Haubold2011} obey the Caputo fractional evolution equation~\cite{Caputo1967}
\begin{equation}
\begin{aligned}
 {}^{\rm C}D_t^\alpha u(t)&=-Au(t),\qquad u(0)=u_0,\\
 u(t)&=E_\alpha(-t^\alpha A)u_0=\sum_{k=0}^\infty\frac{(-t^\alpha A)^k}{\Gamma(1+\alpha k)}u_0,
\end{aligned}
\label{eq:caputo}
\end{equation}
with $\alpha>0$ and $u^{(j)}(0)=0$ for $1\le j<\lceil\alpha\rceil$, where ${}^{\rm C}D_t^\alpha u(t)=\Gamma(m-\alpha)^{-1}\int_0^t(t-\xi)^{m-\alpha-1}u^{(m)}(\xi)\,d\xi$ ($m=\lceil\alpha\rceil$ for $\alpha\notin\mathbb{N}$) weights the memory of past derivatives and Laplace inversion yields the matrix Mittag-Leffler propagator $M_\alpha(t)=E_\alpha(-t^\alpha A)$~\cite{Higham2008}. Equation~\eqref{eq:caputo} continuously interpolates from power-law subdiffusion ($0<\alpha<1$) through Markovian decay ($\alpha=1$, $e^{-tA}$) and damped fractional waves ($1<\alpha<2$) to the wave equation ($\alpha=2$, $\cos(t\sqrt{A})$) and higher-order dispersion ($\alpha>2$).

Existing quantum approaches face sharp barriers on Eq.~\eqref{eq:caputo}. Taylor LCU~\cite{Berry2015Taylor} (and full-disk polynomial circuits) requires scale $C_{\mathrm{Tay}}=E_\alpha(t^\alpha\alpha_A)=\Theta(e^{t\alpha_A^{1/\alpha}})$, causing exponential post-selection decay. Memory-variable and Schr\"odingerization schemes~\cite{Jin2024Schrodingerization,Jin2025Fractional} discretize the non-local history integral, introducing auxiliary continuous-variable registers and algebraic $\poly(1/\epsilon)$ time-discretization costs. By contrast, we construct direct, history-free Mittag-Leffler NTOBEs with logarithmic precision dependence across the entire phase diagram $\alpha>0$ (Table~\ref{tab:fractional}; long-time regime $t\alpha_A^{1/\alpha}\ge 1$ and $0<\epsilon_{\mathrm{BE}}<1/4$ throughout).

\begin{theorem}[Subdiffusive and Markovian NTOBEs]\label{thm:low}
For $0<\alpha\le 1$ and accretive $A$ ($L\succeq 0$), the class benchmark for $E_\alpha(-t^\alpha A)$ is $C_\star=1$. For $0<\alpha<1$, two constant-scale NTOBEs achieve normalized error $\epsilon_{\mathrm{BE}}$ using
\begin{equation}
\begin{aligned}
 Q_{\mathrm{samp}}&=\mathcal{O}\!\left(t^\alpha\alpha_A\log^{2-\alpha}(1/\epsilon_{\mathrm{BE}})\right),\\
 Q_{\mathrm{tail}}&=\mathcal{O}\!\left(t\alpha_A^{1/\alpha}\log(1/\epsilon_{\mathrm{BE}})\right)
\end{aligned}
\label{eq:low-queries}
\end{equation}
matrix queries, respectively. At $\alpha=1$, both bounds coincide with the optimal LCHS complexity $\mathcal{O}(t\alpha_A\log(1/\epsilon_{\mathrm{BE}}))$ for $e^{-tA}$~\cite{LowSomma2025}.
\end{theorem}

The benchmark $C_\star=1$ follows from Pollard's completely monotonic Laplace representation $E_\alpha(-t^\alpha A)=\int_0^\infty e^{-st^\alpha A}\mu_\alpha(ds)$ for $0<\alpha<1$~\cite{Pollard1948,Mainardi2010}, where $\mu_\alpha$ is a positive probability measure and each $e^{-st^\alpha A}$ is a contraction under $L\succeq 0$ (saturated at $A=0$). Our two circuits exploit complementary physical aspects of this representation (\cite{SM}, Sec.~\ref{sec:SM-low}):
First, extending contour-based matrix decomposition (CBMD)~\cite{Wang2026CBMD}, we write $F(z)=E_\alpha[-\ii t^\alpha(H+zL)]$ so that $F(-\ii)=E_\alpha(-t^\alpha A)$, while real nodes $z=x\in\R$ yield Hermitian signals $H+xL$ transformed via constant-scale QSVT~\cite{Gilyen2019} and combined by a Gaussian residue rule of bounded $\ell_1$ weight $\le 2e$. Because $\alpha<1$, $Q_{\mathrm{samp}}$ scales \emph{sublinearly} in physical time as $\mathcal{O}(t^\alpha)$ at fixed $\alpha_A$ and $\epsilon_{\mathrm{BE}}$---achieving genuine quantum fast-forwarding of subdiffusive dynamics.
Second, to attain single-logarithmic precision, we split $\mu_\alpha$ at a precision-independent cutoff $S=[(2a+1)^{1/\alpha}+\log(4/\alpha)]/(a+1)$ ($a=t^\alpha\alpha_A$). On $[0,S]$, instead of summing quadrature nodes via separate LCHS runs, we compress an $n$-point Gauss rule into a \emph{single} accretive tensor-product evolution $\mu_0(\bra{v}\otimes I)e^{-aS(J\otimes X)}(\ket{v}\otimes I)$ using the Golub--Welsch Jacobi multiplication matrix $0\preceq J\preceq I$~\cite{GolubWelsch1969}, requiring one LCHS circuit of cost $\mathcal{O}(t\alpha_A^{1/\alpha}\log(1/\epsilon_{\mathrm{BE}}))$. Above $S$, expanding in powers $(-X)^k$ yields positive tail coefficients of total mass $\le 1/4$ at all precisions, adding only $\mathcal{O}(t\alpha_A^{1/\alpha}+\log(1/\epsilon_{\mathrm{BE}}))$ queries. As $\alpha\to 1$, $\mu_1$ concentrates at $s=1$ and both routes recover optimal LCHS~\cite{An2023LCHS,An2026ImprovedLCHS,LowSomma2025}, extending Laplace-LCHS~\cite{An2024Laplace} with coherent node compression and analytic tail control.

\begin{figure*}[t]
\centering
\begin{tikzpicture}[
  >=Stealth, font=\footnotesize,
  enclosure/.style={draw=blue!65!black,fill=blue!10,thick},
  contour/.style={draw=red!70!black,line width=1pt},
  disk/.style={draw=gray!65!black,dashed,thin},
  axis/.style={->,gray!75!black,thin},
  scale=0.86]
\begin{scope}
  \path[enclosure] (0,-1.45) arc[start angle=-90,end angle=90,radius=1.45] -- cycle;
  \draw[axis] (-.82,0)--(2.22,0) node[right] {$\Re z$};
  \draw[axis] (0,-1.95)--(0,2.05) node[above] {$\Im z$};
  \pgfmathsetmacro{\junction}{acos(-0.27/1.72)}
  \draw[contour] (-\junction:1.72)
    arc[start angle=-\junction,end angle=\junction,radius=1.72] -- cycle;
  \fill[red!70!black] (\junction:1.72) circle (2pt)
                      (-\junction:1.72) circle (2pt);
  \node at (.74,.38) {$W(X)$};
  \node at (.70,-2.32) {(a) Accretive ($\alpha>1$)};
\end{scope}
\begin{scope}[xshift=4.65cm]
  \path[enclosure] (0,0)--(30:1.45)
    arc[start angle=30,end angle=-30,radius=1.45]--cycle;
  \draw[axis] (-.82,0)--(2.22,0) node[right] {$\Re z$};
  \draw[axis] (0,-1.95)--(0,2.05) node[above] {$\Im z$};
  \draw[contour] (-40:1.92) arc[start angle=-40,end angle=40,radius=1.92] --
    (40:.40) arc[start angle=40,end angle=320,radius=.40] -- cycle;
  \node at (1.00,.21) {$W(X)$};
  \node at (.70,-2.32) {(b) Stable sector ($1<\alpha<2$)};
\end{scope}
\begin{scope}[xshift=9.3cm]
  \path[enclosure] (0,0)--(30:1.45)
    arc[start angle=30,end angle=-30,radius=1.45]--cycle;
  \draw[axis] (-.82,0)--(2.22,0) node[right] {$\Re z$};
  \draw[axis] (0,-1.95)--(0,2.05) node[above] {$\Im z$};
  \draw[contour] (240:.18) -- ($(-30:1.45)+(240:.18)$)
    arc[start angle=240,end angle=330,radius=.18]
    arc[start angle=-30,end angle=30,radius=1.63]
    arc[start angle=30,end angle=120,radius=.18] -- (120:.18)
    arc[start angle=120,end angle=240,radius=.18] -- cycle;
  \node[font=\scriptsize] at (0.86,.18) {$W(X/\rho)$};
  \node at (.70,-2.32) {(c) Certified sector ($\alpha>2$)};
\end{scope}
\begin{scope}[xshift=14.55cm]
  \draw[disk] (0,0) circle (1.58);
  \node[gray!60!black,font=\scriptsize] at (-1.18,1.48) {$|z|\le\alpha_A$};
  \draw[axis] (-1.85,0)--(2.05,0) node[right] {$\Re z$};
  \draw[axis] (0,-1.95)--(0,2.05) node[above] {$\Im z$};
  \path[enclosure] (0.72,0) circle (0.64);
  \draw[contour] (0.72,0) circle (0.88);
  \foreach \ang in {0,30,...,330} {
    \fill[red!70!black] ($(0.72,0)+(\ang:0.88)$) circle (1.3pt);
  }
  \node[font=\scriptsize] at (0.72,0.18) {$K$};
  \node[font=\tiny,blue!70!black] at (0.72,-0.18) {$(\supseteq W(A))$};
  \node at (0.12,-2.32) {(d) Convex $K$ vs.\ disk ($p(A)$)};
\end{scope}
\end{tikzpicture}
\caption{Geometric contours (red) enclosing numerical-range promises (blue) that yield exponential normalization gains over unrestricted disk bounds. (a) For $\alpha>1$ and accretive $X$, scalar weights peak near the chord junctions (dots) at distance $\eta=\Theta((t\alpha_A^{1/\alpha})^{-1})$. (b) For $1<\alpha<2$ in a strict stable sector, rays remain in the decaying Mittag-Leffler region while an inner arc of radius $r_0$ encloses zero eigenvalues, giving $C_\star=\Theta(1)$. (c) Uniformly offset contour around sector $K_\theta$ for $\alpha>2$ with $\|X\|\le\rho$. (d) Conformal trapezoidal nodes $\psi(e^{1/d}e^{2\pi\ii j/m})$ hugging a convex enclosure $K\supseteq W(A)$ inside the full oracle disk $|z|\le\alpha_A$ (dashed), lowering upwind-shift normalization from $3^d$ (at $z=-\alpha_A$) to $4M\le 4$.}
\label{fig:contours}
\end{figure*}
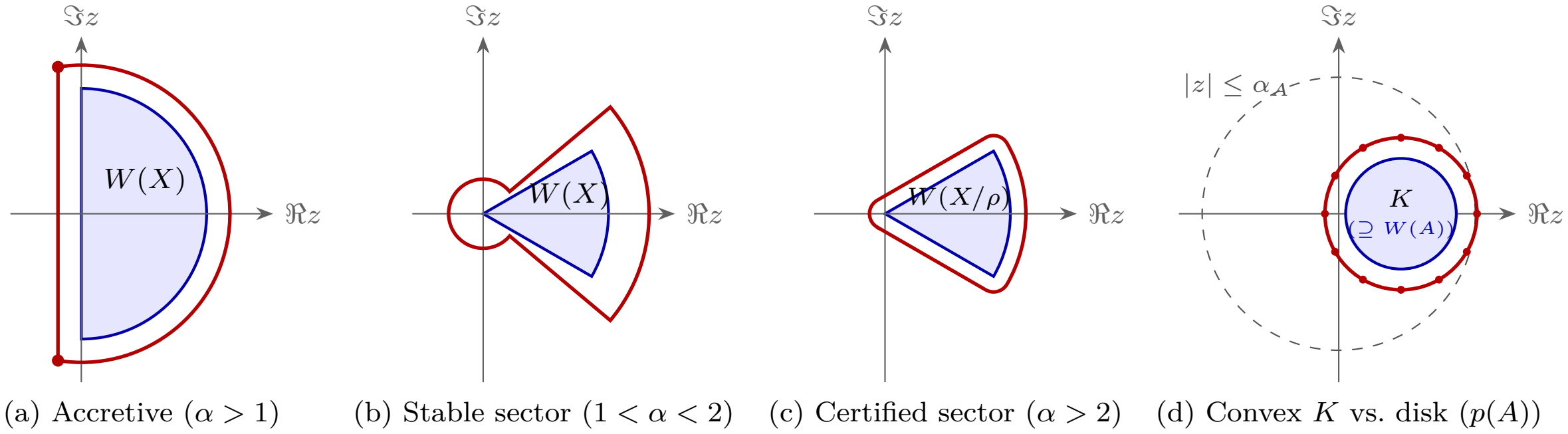

Above first order ($\alpha>1$), positive Laplace measures cease to exist and purely imaginary modes ($A=\ii\alpha_A I$) grow as $\alpha^{-1}\exp[t\alpha_A^{1/\alpha}\cos(\pi/(2\alpha))]$. Nevertheless, geometric promises dramatically suppress normalization blowup.

\begin{theorem}[Super-first-order and sectorial NTOBEs]\label{thm:higher}
(i) For fixed $\alpha>1$ and accretive $A$ ($L\succeq 0$, $\|A\|\le\alpha_A$), $C_\star=\Theta(\exp[t\alpha_A^{1/\alpha}\cos(\pi/(2\alpha))])$, attained by an NTOBE in $\mathcal{O}(t\alpha_A^{1/\alpha}\log(1/\epsilon_{\mathrm{BE}}))$ queries.
(ii) For fixed $1<\alpha<2$, if $W(A)$ lies in a strict stable sector $-(\tan\theta)L\preceq H\preceq(\tan\theta)L$ with $0\le\theta<\pi(1-\alpha/2)$, then $C_\star=\Theta(1)$, attained at constant scale in $\mathcal{O}(t^\alpha\alpha_A\log(1/\epsilon_{\mathrm{BE}}))$ queries.
(iii) For fixed $\alpha>2$, $0\le\theta\le\pi/2$, $W(A)$ in the sector of half-angle $\theta$, and $\|A\|\le\rho\alpha_A$ ($0<\rho\le 1$), $C_\star=\Theta(\exp[t(\rho\alpha_A)^{1/\alpha}\cos((\pi-\theta)/\alpha)])$, attained in $\mathcal{O}(\rho^{-1}t(\rho\alpha_A)^{1/\alpha}\log(1/\epsilon_{\mathrm{BE}}))$ queries.
(iv) At fixed small block error, uniform NTOBEs require $\Omega(t\alpha_A^{1/\alpha})$ queries in case~(i) and $\Omega(t^\alpha\alpha_A)$ queries in case~(ii).
\end{theorem}

Comparing our scales $C$ in Theorems~\ref{thm:low} and~\ref{thm:higher} against Taylor/full-disk LCU ($C_{\mathrm{Tay}}=\Theta(e^{t\alpha_A^{1/\alpha}})$) at identical target state accuracy $\epsilon$ reveals an \emph{exponential} reduction in amplification calls (with $c_\alpha=\cos[\pi/(2\alpha)]$):
\begin{equation}
 \frac{C}{C_{\mathrm{Tay}}}=
 \begin{cases}
  \Theta(e^{-t\alpha_A^{1/\alpha}}), & \alpha\le 1\text{ or sector},\\[2pt]
  \Theta(e^{-(1-c_\alpha)t\alpha_A^{1/\alpha}}), & \alpha>1\text{ (accretive)}.
 \end{cases}
 \label{eq:taylor-ratio}
\end{equation}
In case~(iii), narrowing $\theta$ from $\pi/2$ (accretive) to $0$ ($A\succeq 0$) further drops the growth exponent cosine from $\cos(\pi/(2\alpha))$ to $\cos(\pi/\alpha)$ (e.g., $0.809\to 0.309$ at $\alpha=5/2$).

To construct the circuits of Theorem~\ref{thm:higher}, we apply Cauchy's integral $E_\alpha(-t^\alpha A)=(2\pi\ii)^{-1}\oint_\Gamma E_\alpha(-t^\alpha\alpha_A z)(zI-X)^{-1}dz$ on tailored contours enclosing $W(X)$ (Fig.~\ref{fig:contours}(a)--(c); \cite{SM}, Sec.~\ref{sec:SM-high}). Because $\|(zI-X)v\|\ge\dist(z,W(X))$ holds even for non-normal $X$, certifying node distances $d_j\le\dist(z_j,W(X))$ enables odd-polynomial QSVT on $((z_jI-X)/4)^\dagger$ to encode $Z_j\approx(d_j/4)(z_jI-X)^{-1}$ at unit scale in $\mathcal{O}(d_j^{-1}\log(1/\epsilon_{\mathrm{BE}}))$ queries. Coherently combining quadrature weights $a_j=\omega_j E_\alpha(-t^\alpha\alpha_A z_j)$ yields
\begin{equation}
 \sum_j\frac{4|a_j|}{Cd_j}e^{\ii\arg a_j}\!\left[\frac{d_j}{4}(z_jI-X)^{-1}\right],\quad C\ge\sum_j\frac{4|a_j|}{d_j}.
 \label{eq:cauchy-lcu}
\end{equation}
On the rounded half-disk at margin $\eta=\Theta((t\alpha_A^{1/\alpha})^{-1})$ [Fig.~\ref{fig:contours}(a)], Mittag-Leffler weights concentrate near the two chord junctions so that $\sum_j|a_j|=\mathcal{O}(C_\star\eta)$, cancelling $\eta^{-1}$ to achieve $C=\mathcal{O}(C_\star)$. On the strict-sector keyhole [Fig.~\ref{fig:contours}(b)], $|E_\alpha(-t^\alpha\alpha_A z)|\lesssim(1+t^\alpha\alpha_A r)^{-1}$ along the rays while $d_j=\Omega(r)$, making $\int_{r_0}^2 dr/[r(1+t^\alpha\alpha_A r)]\le\log 4$ uniformly bounded in $t$; an inner arc at $r_0=\min\{1,(t^\alpha\alpha_A)^{-1}\}$ encloses zero eigenvalues and sets the $\mathcal{O}(t^\alpha\alpha_A)$ query cost. Because all nodes share $U_A$, one block call costs only the tightest node inversion. Both time powers are provably optimal [Theorem~\ref{thm:higher}(iv)], witnessed by $\mathcal{O}((t\alpha_A^{1/\alpha})^{-1})$-rotated eigenvalues near $\ii$ and $\mathcal{O}((t^\alpha\alpha_A)^{-1})$-separated eigenvalues near $0$.

Notably, at any integer order $\alpha=m\ge 2$, an $m$-state cyclic clock generator $C_m=\sum_{j=0}^{m-2}\ket{j}\bra{j+1}\otimes I-\ket{m-1}\bra{0}\otimes X$ satisfies $C_m^m=-I_m\otimes X$, embedding $E_m(-t^m A)=[e^{t\alpha_A^{1/m}C_m}]_{00}$ directly without contour quadrature. A Schur-complement positivity bound proves $C_m+C_m^\dagger\preceq 2\cos(\pi/(2m))I$, allowing shifted LCHS to attain the accretive NTOBE benchmark in $\mathcal{O}(t\alpha_A^{1/m}\log(1/\epsilon_{\mathrm{BE}}))$ queries (\cite{SM}, Sec.~\ref{sec:SM-high}). For non-integer rational orders $\alpha=p/q>1$ in lowest terms, advancing the $p$-state clock by $q$ steps at once ($C_p^q$) selects the index-$0\bmod q$ subseries $[e^{t\alpha_A^{1/\alpha}C_p^q}]_{00}=E_p((-t^\alpha A)^q)$ (reducing at $t=1$ to $E_p((-A)^q)$); recovering the full propagator $E_{p/q}(-t^\alpha A)$ requires all $q$ residue classes, and encoding them separately via LCU destroys exponential cancellation (inflating the zeroth summand to $\Theta(e^{t\alpha_A^{1/\alpha}})$), demonstrating why our coherent contour construction is indispensable. At $\alpha=2$ ($E_2(-t^2A)=\cos(t\sqrt{A})$), separate bounds $L\succeq\ell I$ and $\|H\|\le h_{\max}$ also admit positive quadratic Hermitian samples achieving the sharp wave exponent $t\sqrt{(\sqrt{\ell^2+h_{\max}^2}-\ell)/2}$ (\cite{SM}, Sec.~\ref{sec:SM-high}).

\emph{Non-Hermitian polynomials on convex numerical ranges.}---Beyond fixed dynamical series, consider an arbitrary complex polynomial $p(z)$ of degree $d\ge 1$ given a compact convex enclosure $W(A)\subseteq K\subseteq\{|z|\le\alpha_A\}$ of diameter $D=\max_{z,w\in K}|z-w|>0$ and scalar maximum $M=\max_{z\in K}|p(z)|>0$. The recently resolved Crouzeix conjecture proves $\|p(A)\|\le 2M$~\cite{LoristSchwenninger2026,Jin2026Crouzeix} (sharpening Crouzeix--Palencia's $1+\sqrt{2}$~\cite{Crouzeix2017}), while scalar inputs $A=zI$ ($z\in K$) give $C_\star\ge M$, bracketing $M\le C_\star\le 2M$. Encoding $p(A)/(4M)$ therefore provides a universal NTOBE across all matrices with $W(A)\subseteq K$.

Two non-normal benchmarks illustrate the resulting exponential advantage over full-disk methods~\cite{Motlagh2024GQSP,Gutierrez2026Regular,Wang2026LCHM} [Fig.~\ref{fig:contours}(d)]. First, for the $n$-site open-chain forward shift $S_n$ ($S_n e_j=e_{j+1}$ for $j<n$, $S_n e_n=0$), the upwind difference operator and its transport polynomial
\begin{equation}
 A=\frac{I-S_n}{2},\ \ p(z)=(1-2z)^d,\ \ p(A)=S_n^d\ (1\le d<n)
 \label{eq:upwind}
\end{equation}
have $\alpha_A=1$ and translate a localized wavepacket $e_1\mapsto e_{d+1}$ with unit norm $\|p(A)\|=1$. Full-disk GQSP with regular dilation normalizes by $\max_{|z|\le 1}|1-2z|^d=3^d$ (at $z=-1$), collapsing success probability on $e_1$ to $9^{-d}$ and requiring $\Theta(3^d)$ amplification calls. Because $W(S_n)$ is the disk of radius $c_n=\cos(\pi/(n+1))$~\cite{Haagerup1992Nilpotent,Wu1998Jordan}, $W(A)=\{|z-1/2|\le c_n/2\}$ gives $M=c_n^d\le 1$: our $4M$ NTOBE lowers the normalization from $3^d$ to $4c_n^d\le 4$, maintaining \emph{constant} success probability $\ge 1/16$ ($\mathcal{O}(1)$ amplification calls; at $n=3,d=2$, $\|p(A)\|=2M=1$, saturating Crouzeix's constant $2$). Second, for the defective block $A=I+\bigl(\begin{smallmatrix}0&0\\1&0\end{smallmatrix}\bigr)$ ($\alpha_A=2$) under Chebyshev $T_d$, $W(A)=\{|z-1|\le 1/2\}$ lowers normalization exponentially in $d$ from the disk maximum $|T_d(2\ii)|$ to $4T_d(3/2)$ ($51\,841$ vs.\ $4\,414$ already at $d=8$, whereas $\|T_d(A)\|\approx d^2$).

\begin{theorem}[Single-QSVT polynomial NTOBE and lower bound]\label{thm:poly}
Given classical access to the exterior conformal map $\psi$ of $K$, $\psi'$, quadrature data, and $M>0$, for $0<\epsilon_{\mathrm{BE}}\le 1/4$ a single singular value transformation block-encodes $p(A)/(4M)$ to normalized error $\epsilon_{\mathrm{BE}}$ using
\begin{equation}
 Q_{\mathrm{poly}}=\mathcal{O}\!\left(\frac{\alpha_A d^2\log(1/\epsilon_{\mathrm{BE}})}{D}\right),\qquad
 Q_{\mathrm{poly}}^{\mathrm{wc}}=\Omega\!\left(\frac{\alpha_A d^2}{D}\right)
 \label{eq:poly-bound}
\end{equation}
matrix queries, where the worst-case lower bound $Q_{\mathrm{poly}}^{\mathrm{wc}}$ holds for $d\ge 2$, $\alpha_A\ge D$, and $\epsilon_{\mathrm{BE}}\le 1/8$, even for diagonal Hermitian matrices with fixed known $W(A)$.
\end{theorem}

Theorem~\ref{thm:poly} markedly advances non-Hermitian polynomial algorithms (\cite{SM}, Sec.~\ref{sec:SM-poly}). Prior contour-quadrature circuits~\cite{Takahira2022,Chen2026Contour} combine shifted inverses via LCU, whose $\ell_1$ weight sum inflates $C$ above $\Theta(M)$. Low and Su~\cite{LowSu2024} construct operator blocks on real spectra and use Faber series for complex-domain state preparation, while Ref.~\cite{ZhangWuYuan2025} requires an external norm bound with final amplification and depends implicitly on Faber coefficients and derivatives. Instead, we discretize Cauchy's integral at $m=\mathcal{O}(d\log((d+1)/\epsilon_{\mathrm{BE}}))$ conformal nodes $z_j=\psi(e^{1/d}e^{2\pi\ii j/m})$ [Fig.~\ref{fig:contours}(d)]---where Koebe's quarter theorem~\cite{Duren1983} and potential theory certify node distances $h_j\ge D/(128d^2)$---and couple all $m$ resolvent equations $(z_jI-A)x_j=x$ with their weighted readout $4My=\sum_j\omega_j p(z_j)x_j$ inside \emph{one} $3\times 3$ block-lower-triangular system:
\begin{equation}
 {\setlength{\arraycolsep}{2.8pt}
 \mathcal{S}=\begin{pmatrix}
  \eta I & 0 & 0\\
  -\frac{\sqrt{d}}{4\kappa}J & \mathcal{D} & 0\\
  0 & -\mathcal{C}/s & \frac{1}{4s}I
 \end{pmatrix}},\ \ 
 \left[\frac{\eta}{4}\mathcal{S}^{-1}\right]_{\mathrm{out,in}}=Y\approx\frac{p(A)}{4M}.
 \label{eq:poly-system}
\end{equation}
Here $\mathcal{D}=\bigoplus_j(z_jI-\alpha_A X)/(\kappa h_j)$ applies $U_A$ coherently across all nodes so $\mathcal{S}/5$ uses $\mathcal{O}(1)$ matrix queries. Crucially, bounding nodes individually would give $\eta^{-1}=\mathcal{O}(\alpha_A d^3/D)$; instead, expanding node resolvents in Faber polynomials $F_\ell(A)$ of $K$ and applying Beckermann's bound $\|F_\ell(A)\|\le 2$~\cite{Beckermann2005} proves a collective energy estimate $m^{-1}\sum_j\|w_j\psi'(w_j)(z_jI-A)^{-1}u\|^2\le 16d$, sharpening $\eta^{-1}$ to $\mathcal{O}(\alpha_A d^2/D)$ while guaranteeing $\|(\eta/4)\mathcal{S}^{-1}\|<5/8$. One odd-polynomial QSVT inversion on $(\mathcal{S}/5)^\dagger$ then outputs $p(A)/(4M)$ directly (an optional second QSVT clips singular values to the sharp Crouzeix endpoint $p(A)/(2M)$ at $\mathcal{O}(1/\epsilon_{\mathrm{BE}})$ factor cost).

Finally, our lower bound $Q_{\mathrm{poly}}^{\mathrm{wc}}=\Omega(\alpha_A d^2/D)$ uncovers a fundamental quantum complexity duality. Distinguishing $A_0=\operatorname{diag}(-r,r,r)$ from $A_1=\operatorname{diag}(-r,r,r\cos(\pi/d))$ under $p(z)=T_d(z/r)$---both sharing $W(A)=[-r,r]$ ($D=2r,M=1$) at oracle scale $\alpha_A\ge 2r$---requires $\Omega(\alpha_A d^2/r)$ queries because $1-\cos(\pi/d)=\Theta(d^{-2})$ shifts the third output entry from $+1$ to $-1$. Thus, while full-disk dilation~\cite{Gutierrez2026Regular} uses $\Theta(d)$ queries at the price of up to exponential subnormalization $C$ (e.g., $3^d$), compressing $C$ to the numerical-range benchmark $\Theta(M)$ provably demands---and our single-QSVT circuit achieves---quadratic degree scaling $\Theta(\alpha_A d^2/D)$ (or dimensionless $d^2/\operatorname{diam}W(X)$ for $K=W(A)$).

\emph{Outlook.}---Our results demonstrate that the true quantum complexity of non-unitary matrix functions is governed jointly by per-block resolvent queries and domain-determined output normalization $C_\star(\mathcal{M})$. Classical validation against $80$--$100$ digit references across non-normal matrices and Jordan blocks confirms machine-precision accuracy of all contour and Laplace-tail approximants (\cite{SM}, Secs.~\ref{sec:SM-low} and~\ref{sec:SM-high}). Beyond analytical design, NTOBE provides a rigorous two-metric benchmark for artificial-intelligence (AI) circuit synthesis---including diffusion models, reinforcement learning, and learned QSP sequences~\cite{Furrutter2024Diffusion,Furrutter2026Multimodal,AlphaTensor2025,Sensing2026QSP}---by evaluating candidate unitaries via
\begin{equation}
 \frac{C}{C_\star},\qquad
 \sup_{X\in\mathcal{M}}\left\|V_{00}(X)-\frac{f(\alpha_A X)}{C}\right\|,
 \label{eq:ai-metrics}
\end{equation}
separating amplification overhead from uniform worst-case accuracy. Extending $C_\star=\sup_{(X_1,X_2)\in\mathcal{M}}\|f(\alpha_1 X_1,\alpha_2 X_2)\|$ to multivariable and non-commuting QSP~\cite{Rossi2022Multi,Rossi2025Modular,Low2026Multivariate}, two-parameter Mittag-Leffler dynamics, and linear-query subclasses within restricted numerical ranges defines rich directions for future work.

\renewcommand{\bibfont}{\fontsize{8.6}{10}\selectfont}

\clearpage
\onecolumngrid
\allowdisplaybreaks
\begin{center}
\textbf{\large Supplemental Material for ``Norm-Tight Block-Encodings for Quantum Matrix Functions: Unifying Fractional Dynamics and Non-Hermitian Polynomials''}\\[6pt]
Chao Wang, Xi-Ning Zhuang, Menghan Dou, Zhao-Yun Chen, Yu-Chun Wu, and Guo-Ping Guo
\end{center}
\vspace{8pt}

\setcounter{secnumdepth}{2}
\setcounter{equation}{0}
\setcounter{figure}{0}
\setcounter{table}{0}
\setcounter{page}{1}
\setcounter{section}{0}
\setcounter{lemma}{0}
\setcounter{theorem}{0}
\setcounter{proposition}{0}
\setcounter{definition}{0}
\renewcommand{\thepage}{S\arabic{page}}
\renewcommand{\theequation}{S\arabic{equation}}
\renewcommand{\thefigure}{S\arabic{figure}}
\renewcommand{\thetable}{S\arabic{table}}
\renewcommand{\thesection}{S-\Roman{section}}
\renewcommand{\thesubsection}{\Alph{subsection}}
\renewcommand{\thelemma}{S\arabic{lemma}}
\renewcommand{\thetheorem}{S\arabic{theorem}}
\renewcommand{\theproposition}{S\arabic{proposition}}
\renewcommand{\thedefinition}{S\arabic{definition}}
\def\theHpage{S\arabic{page}}
\def\theHequation{S\arabic{equation}}
\def\theHfigure{S\arabic{figure}}
\def\theHtable{S\arabic{table}}
\def\theHsection{S-\Roman{section}}
\def\theHsubsection{\theHsection.\Alph{subsection}}
\def\theHlemma{S\arabic{lemma}}
\def\theHtheorem{S\arabic{theorem}}
\def\theHproposition{S\arabic{proposition}}
\def\theHdefinition{S\arabic{definition}}

This Supplemental Material provides complete, step-by-step derivations, explicit quantum circuit constructions, classical preprocessing analyses, and numerical validations for all results stated in the main Letter:
\begin{itemize}
\item \textbf{Section~\ref{sec:SM-framework}}: Input block-encoding model, formal definition of norm-tight output block-encodings (NTOBEs), normalization benchmarks across matrix promises (including the Parseval bound for full-disk polynomials), state-preparation error propagation, the $\Omega(R_f)$ initial-state query lower bound, adaptive amplitude estimation without prior norm estimates, and the exact padded Taylor-LCU comparison.
\item \textbf{Section~\ref{sec:SM-low}}: Laplace-transform derivation of the Caputo fractional propagator $E_\alpha(-t^\alpha A)$, Pollard's positive Laplace measure for $0<\alpha\le 1$, the CBMD Hermitian-sampling circuit ($\mathcal{O}(t^\alpha)$ fast-forwarding), and the coherent Gauss--Jacobi LCHS head plus computed Laplace-tail circuit, including classical M-Wright bit-precision, Gram-matrix conditioning, and $\alpha=1/2$ numerical verification.
\item \textbf{Section~\ref{sec:SM-high}}: Super-first-order fractional dynamics ($\alpha>1$), covering scalar growth envelopes, the rounded half-disk Cauchy contour, the bounded odd reciprocal polynomial (Lemma~\ref{lem:SM-reciprocal}), adjoint-QSVT shifted-inverse LCU synthesis, strict stable-sector contours ($1<\alpha<2$), positive-axis modes and certified offset-sector contours ($\alpha>2$), oracle-distinguishing time lower bounds, integer-order $m$-state clock circuits (Theorem~\ref{thm:SM-integer}), rational-order $E_p((-t^\alpha A)^q)$ clock compression and loss of cancellation under residue splitting, quadratic Hermitian wave subordination, all-order real-node residue formulas, and $80$--$100$ digit numerical validations (Tables~\ref{tab:SM-validation}--\ref{tab:SM-higher-witnesses}).
\item \textbf{Section~\ref{sec:SM-poly}}: Matrix polynomials $p(A)$ on compact convex numerical-range enclosures $W(A)\subseteq K$, covering the defective Chebyshev and upwind-difference benchmarks, matrix-intrinsic diameter bounds, exterior conformal quadrature, Koebe and Green-potential distance certificates, the unscaled and scaled block-triangular resolvent system, the $5$-way block-encoding $U_{\mathcal{S}}$, Beckermann's Faber-polynomial collective energy bound (and comparison with node-by-node estimation), single-QSVT inversion, $2M$ endpoint clipping, alternative Hamiltonian-simulation readout, and the matching $\Omega(\alpha_A d^2/D)$ query lower bound.
\end{itemize}

\section{Formal NTOBE Framework, Promise Benchmarks, and State-Preparation Optimality}
\label{sec:SM-framework}

\subsection{Input oracle, output block-encoding, and the NTOBE benchmark}
\label{sec:SM-model}

We use the standard unitary block-encoding oracle~\cite{Gilyen2019}. The input consists of a controlled unitary $U_A$ and its adjoint $U_A^\dagger$, acting jointly on the target system and an $a$-qubit auxiliary register. Preparing and post-selecting the all-zero auxiliary state $\ket{0^a}$ yields
\begin{equation}
 (\bra{0^a}\otimes I)U_A(\ket{0^a}\otimes I)=X,
 \qquad
 X=\frac{A}{\alpha_A},
 \qquad
 \alpha_A>0,
 \qquad
 \|X\|\le 1,
 \label{eq:SM-oracle}
\end{equation}
where $\|\cdot\|$ denotes the spectral operator norm (and Euclidean norm on vectors). One application of $U_A$ or $U_A^\dagger$ (controlled or uncontrolled) counts as one matrix query.

Note that the supplied scale $\alpha_A$ can strictly exceed $\|A\|$. For instance, if an additional norm certificate guarantees $\|A\|\le\rho\alpha_A$ with known $0<\rho<1$, the oracle in Eq.~\eqref{eq:SM-oracle} still encodes the same matrix $X=A/\alpha_A$, while the certificate narrows the admissible class of inputs to matrices obeying $\|X\|\le\rho$.

Our goal is to construct a unitary $V$ acting on the same system register together with a new auxiliary register. Partitioning $V$ into the all-zero auxiliary subspace and its orthogonal complement gives, in the ideal zero-error case,
\begin{equation}
 V=\begin{pmatrix}
  f(A)/C & *\\
  * & *
 \end{pmatrix},
 \label{eq:SM-V-block}
\end{equation}
where $*$ denotes the remaining blocks needed for unitarity. Applying $V$ to $\ket{0^{a'}}\otimes b$ for any unit vector $b$ produces the post-selected component $f(A)b/C$ on the all-zero auxiliary label, with selection probability
\begin{equation}
 p_{\mathrm{succ}}=\frac{\|f(A)b\|^2}{C^2}.
 \label{eq:SM-psucc-raw}
\end{equation}
Multiplying $C$ by $10$ divides $p_{\mathrm{succ}}$ by $100$ and increases the number of amplitude-amplification rounds~\cite{Brassard2002,Yoder2014} by a factor of $10$ at fixed target success probability.

The prior structural information supplied with the oracle defines a class $\mathcal{M}$ of admissible normalized inputs $X$. A single classically known output scale $C$ must apply uniformly across every $X\in\mathcal{M}$. Because every block of a unitary has spectral norm at most $1$, the smallest common scale making every exact target block $f(\alpha_A X)/C$ a contraction is
\begin{equation}
 C_\star=\sup_{X\in\mathcal{M}}\|f(\alpha_A X)\|,
 \qquad
 0<C_\star<\infty.
 \label{eq:SM-benchmark}
\end{equation}
For a specific matrix $A=\alpha_A X$ in the class, $\|f(A)\|$ may be substantially smaller than $C_\star$; the gap records the intrinsic uncertainty in the response remaining after specifying $\mathcal{M}$.

\begin{definition}[Norm-Tight Output Block-Encoding (NTOBE)]\label{def:SM-tight}
Let $V_{00}=(\bra{0^{a'}}\otimes I)V(\ket{0^{a'}}\otimes I)$ denote the all-zero auxiliary block of the implemented unitary $V$. At normalized block error $\epsilon_{\mathrm{BE}}>0$, we require for every admissible $X\in\mathcal{M}$ that
\begin{equation}
 \left\|V_{00}-\frac{f(A)}{C}\right\|\le\epsilon_{\mathrm{BE}}.
 \label{eq:SM-blockerror}
\end{equation}
The implementation is a \emph{norm-tight output block-encoding (NTOBE)} if its known scale $C$ satisfies
\begin{equation}
 C_\star\le C\le\gamma\,C_\star
 \label{eq:SM-tight-ineq}
\end{equation}
for a constant $\gamma\ge 1$ independent of the Hilbert-space dimension, input scale $\alpha_A$, evolution time $t$, polynomial degree $d$, and accuracy $\epsilon_{\mathrm{BE}}$.
\end{definition}

Multiplying Eq.~\eqref{eq:SM-blockerror} by $C$ shows that the absolute operator error in recovering $f(A)$ from $CV_{00}$ is at most $C\epsilon_{\mathrm{BE}}$. The lower bound $C\ge C_\star$ makes $C$ a valid norm certificate for the exact operator across $\mathcal{M}$. Even for an approximate block-encoding not assuming $C\ge C_\star$ beforehand, unitarity ($\|V_{00}\|\le 1$) and the triangle inequality give, for every $X\in\mathcal{M}$,
\begin{align}
 \frac{\|f(\alpha_A X)\|}{C}
 &\le\|V_{00}\|+\left\|V_{00}-\frac{f(\alpha_A X)}{C}\right\|\nonumber\\
 &\le 1+\epsilon_{\mathrm{BE}},
 \label{eq:SM-approx-cert}
\end{align}
and taking the supremum over $X\in\mathcal{M}$ yields $C_\star\le C(1+\epsilon_{\mathrm{BE}})$.

For any nonzero initial state $u_0$ with $f(A)u_0\ne 0$, define the response ratio
\begin{equation}
 R_f(A,u_0)=\frac{C_\star\|u_0\|}{\|f(A)u_0\|}.
 \label{eq:SM-Rf}
\end{equation}
Inserting $b=u_0/\|u_0\|$ into Eq.~\eqref{eq:SM-psucc-raw} gives the inverse ideal success amplitude
\begin{equation}
 \frac{1}{\sqrt{p_{\mathrm{succ}}}}
 =\frac{C\|u_0\|}{\|f(A)u_0\|}
 =\frac{C}{C_\star}\,R_f(A,u_0).
 \label{eq:SM-inv-amp}
\end{equation}
Here $C/C_\star$ measures the pure algorithmic subnormalization overhead of the chosen circuit, while $R_f(A,u_0)$ compares the largest response allowed by $\mathcal{M}$ against the response on $u_0$. An NTOBE maintains $C/C_\star\le\gamma=\mathcal{O}(1)$, so amplitude amplification requires $\mathcal{O}(R_f)$ calls to the block-encoding and initial-state circuits.

\subsection{Matrix promises, numerical ranges, and Parseval's bound on full-disk polynomials}
\label{sec:SM-promises}

For fractional evolution we decompose the physical matrix $A$ into its Hermitian and skew-Hermitian parts via two Hermitian operators $L$ and $H$:
\begin{equation}
 L=\frac{A+A^\dagger}{2},\qquad
 H=\frac{A-A^\dagger}{2\ii},\qquad
 A=L+\ii H.
 \label{eq:SM-LH}
\end{equation}
Combining the input oracle $U_A$ (encoding $X=A/\alpha_A$) with its adjoint $U_A^\dagger$ (encoding $X^\dagger$) directly yields block-encodings of the normalized Hermitian parts:
\begin{equation}
 \frac{L}{\alpha_A}=\frac{X+X^\dagger}{2},\qquad
 \frac{H}{\alpha_A}=\frac{X-X^\dagger}{2\ii}.
 \label{eq:SM-LH-norm}
\end{equation}
Accretivity is the condition $L\succeq 0$. For the first-order semigroup $v(t)=e^{-tA}v(0)$ ($t\ge 0$), differentiating $\|v(t)\|^2=v(t)^\dagger v(t)$ gives
\begin{align}
 \frac{d}{dt}\|v(t)\|^2
 &=\left(-Av(t)\right)^\dagger v(t)+v(t)^\dagger\left(-Av(t)\right)\nonumber\\
 &=-v(t)^\dagger(A^\dagger+A)v(t)\nonumber\\
 &=-2\,v(t)^\dagger L\,v(t)\le 0.
 \label{eq:SM-diff-accretive}
\end{align}
Thus $\|e^{-tA}v(0)\|\le\|v(0)\|$ for every $v(0)$, giving $\|e^{-tA}\|\le 1$, with equality attained at $A=0$. For $t\alpha_A\ge 1$ and $0<\epsilon_{\mathrm{BE}}\le 1/4$, time-independent LCHS implements $e^{-tA}$ at constant scale $C=\mathcal{O}(1)$ in $\mathcal{O}(t\alpha_A\log(1/\epsilon_{\mathrm{BE}}))$ matrix queries~\cite{An2023LCHS,LowSomma2025}.

More generally, geometric promises on $A$ are formulated via the numerical range
\begin{equation}
 W(A)=\{v^\dagger A v : \|v\|=1\},\qquad
 W(X)=\frac{W(A)}{\alpha_A}.
 \label{eq:SM-numrange}
\end{equation}
Since $v^\dagger A v=v^\dagger Lv+\ii v^\dagger Hv$, accretivity states precisely that $W(A)$ lies in the closed right half-plane $\{z\in\C:\Rea z\ge 0\}$. Two baseline matrix classes highlight the role of the promised domain:

\paragraph{1. Hermitian contractions ($W(X)\subseteq[-1,1]$).}
For the class of all Hermitian contractions ($X=X^\dagger$, $\|X\|\le 1$), spectral calculus gives
\begin{equation}
 C_\star=\max_{-1\le x\le 1}|f(\alpha_A x)|,
 \label{eq:SM-interval-scale}
\end{equation}
which is attained by a scalar matrix $X=xI$. For any real degree-$d$ polynomial of definite parity, Hermitian QSVT attains this exact scale in $d$ matrix queries~\cite{Gilyen2019}. Splitting an arbitrary complex polynomial into even, odd, real, and imaginary parts costs at most a constant factor in normalization~\cite{Gilyen2019}. Moreover, degree $d$ is necessary for exact uniform transformation: on a scalar rotation oracle with signal $\cos\phi$, any $q$-query QSP amplitude has trigonometric degree at most $q$. A narrower spectral promise modifies the subinterval on which the circuit polynomial must approximate the target function, while the circuit polynomial must still remain bounded by $1$ throughout $[-1,1]$~\cite{Low2017QSP,Haah2019}.

\paragraph{2. All contractions ($W(X)\subseteq\{|z|\le 1\}$) and Parseval's limitation.}
If every contraction $\|X\|\le 1$ is admissible and $f$ is holomorphic in a neighborhood of the physical disk $\{|z|\le\alpha_A\}$, von Neumann's inequality for contractions~\cite{SzNagy2010} gives
\begin{equation}
 C_\star=\max_{|z|\le 1}|f(\alpha_A z)|,
 \label{eq:SM-disk-scale}
\end{equation}
again attained by a scalar input $X=zI$. Generalized QSP with regular unitary dilation attains this full-disk scale for a degree-$d$ polynomial in $d$ queries~\cite{Motlagh2024GQSP,Gutierrez2026Regular}, and the LCHM construction also achieves linear matrix-query cost~\cite{Wang2026LCHM}.

Now consider any degree-$d$ polynomial $p(z)=\sum_{j=0}^d a_j z^j$ in the normalized variable $X$. Applying the Cauchy--Schwarz inequality and Parseval's identity for the Fourier coefficients of $p(e^{\ii\phi})=\sum_{j=0}^d a_j e^{\ii j\phi}$~\cite{SteinShakarchi2003} gives step by step:
\begin{align}
 \sum_{j=0}^d |a_j|
 &=\sum_{j=0}^d 1\cdot |a_j|\nonumber\\
 &\le\left(\sum_{j=0}^d 1^2\right)^{1/2}\left(\sum_{j=0}^d |a_j|^2\right)^{1/2}\nonumber\\
 &=\sqrt{d+1}\left(\int_0^{2\pi}\left|p(e^{\ii\phi})\right|^2\frac{d\phi}{2\pi}\right)^{1/2}\nonumber\\
 &\le\sqrt{d+1}\max_{|z|\le 1}|p(z)|.
 \label{eq:SM-parseval-steps}
\end{align}
Equation~\eqref{eq:SM-parseval-steps} bounds the normalization improvement of full-disk polynomial processing over naive monomial LCU by at most $\sqrt{d+1}$. In particular, for a degree-$d$ Mittag-Leffler Taylor truncation $p_d(X)=\sum_{k=0}^d\frac{(-t^\alpha\alpha_A)^k}{\Gamma(1+\alpha k)}X^k$, evaluating at $X=-I$ aligns the signs of all terms:
\[
 p_d(-I)=\sum_{k=0}^d\frac{(t^\alpha\alpha_A)^k}{\Gamma(1+\alpha k)}=\sum_{k=0}^d |a_k|=\max_{|z|\le 1}|p_d(z)|.
\]
Hence monomial LCU and full-disk polynomial processing suffer the \emph{exact same} normalization scale and the same amplification overhead on Mittag-Leffler truncations; at this common truncation degree both use $\mathcal{O}(d)$ matrix queries per block (with gate costs additionally reflecting coefficient preparation versus phase synthesis).

\subsection{\texorpdfstring{From a block-encoding to an output state: error bound, $\Omega(R_f)$ lower bound, adaptive estimation, and Taylor LCU}{From a block-encoding to an output state: error bound, lower bound, adaptive estimation, and Taylor LCU}}
\label{sec:SM-state}

\paragraph{1. Relation between normalized block error and final state error.}
Fix a normalized initial state $b=u_0/\|u_0\|$ with $\|f(A)b\|>0$. Recall $R_f(A,u_0)=C_\star/\|f(A)b\|$ and $\sqrt{p_{\mathrm{succ}}}=C_\star/(C R_f)$. Define the exact and implemented post-selected vectors
\begin{equation}
 w=\frac{f(A)b}{C},\qquad
 \widetilde{w}=V_{00}b,\qquad
 \|\widetilde{w}-w\|=\left\|\left(V_{00}-\frac{f(A)}{C}\right)b\right\|\le\epsilon_{\mathrm{BE}},
 \label{eq:SM-w-tildew}
\end{equation}
noting $\|w\|=C_\star/(CR_f)$. Assume $\epsilon_{\mathrm{BE}}<\|w\|$, so that $\|\widetilde{w}\|\ge\|w\|-\epsilon_{\mathrm{BE}}>0$. Using the triangle inequality and $|\|\widetilde{w}\|-\|w\||\le\|\widetilde{w}-w\|$, we bound the Euclidean distance between the normalized states:
\begin{align}
 \left\|\frac{\widetilde{w}}{\|\widetilde{w}\|}-\frac{w}{\|w\|}\right\|
 &=\left\|\frac{\widetilde{w}}{\|\widetilde{w}\|}-\frac{\widetilde{w}}{\|w\|}+\frac{\widetilde{w}}{\|w\|}-\frac{w}{\|w\|}\right\|\nonumber\\
 &\le\|\widetilde{w}\|\left|\frac{1}{\|\widetilde{w}\|}-\frac{1}{\|w\|}\right|+\frac{\|\widetilde{w}-w\|}{\|w\|}\nonumber\\
 &=\frac{\big|\|w\|-\|\widetilde{w}\|\big|+\|\widetilde{w}-w\|}{\|w\|}\nonumber\\
 &\le\frac{2\|\widetilde{w}-w\|}{\|w\|}\nonumber\\
 &\le\frac{2\epsilon_{\mathrm{BE}}}{\|w\|}.
 \label{eq:SM-state-err-derivation}
\end{align}
To ensure Euclidean state error at most $\epsilon$, it therefore suffices to set
\begin{equation}
 \epsilon_{\mathrm{BE}}\le\frac{\epsilon\|w\|}{2}=\frac{\epsilon\,C_\star}{2C\,R_f}.
 \label{eq:SM-epsBE-req}
\end{equation}
With a constant-factor estimate of $\|w\|$ and an NTOBE ($C/C_\star\le\gamma$), amplitude amplification prepares the normalized state to error $\epsilon$ with constant success probability using
\begin{equation}
 Q_A^{\mathrm{state}}=\mathcal{O}\!\left[R_f\,Q_{\mathrm{block}}\!\left(\frac{\epsilon}{c R_f}\right)\right],\qquad
 Q_0^{\mathrm{state}}=\mathcal{O}(R_f),
 \label{eq:SM-state-Q}
\end{equation}
where $Q_{\mathrm{block}}$ counts calls to $U_A,U_A^\dagger$ per block, $Q_0^{\mathrm{state}}$ counts calls to the preparation unitary for $b=u_0/\|u_0\|$ and its inverse, and $c$ depends only on $\gamma$ and the error constants.

\paragraph{2. Worst-case optimality $Q_0^{\mathrm{state}}=\Omega(R_f)$.}
To prove that linear scaling of $Q_0^{\mathrm{state}}$ in $R_f$ cannot be improved in the worst case, take $f(x)=x$ and fix the $3$-dimensional projector
\begin{equation}
 P=\ket{0}\bra{0}+\ket{1}\bra{1},\qquad C=C_\star=1.
 \label{eq:SM-proj-P}
\end{equation}
For any $0<r\le 1/2$, define two candidate normalized initial states by rotating $\ket{2}$ into $\ket{j}$ ($j\in\{0,1\}$):
\begin{equation}
 b_j=\sqrt{1-r^2}\,\ket{2}+r\ket{j},\qquad j=0,1.
 \label{eq:SM-bj}
\end{equation}
Then $Pb_j=r\ket{j}$, so both instances satisfy $\|Pb_j\|=r$ and $R_f=C_\star/\|Pb_j\|=1/r$, while their exact normalized target states are the orthogonal vectors $\ket{0}$ and $\ket{1}$.

For each $j\in\{0,1\}$, define the initial-state preparation oracle to be the rotation through angle $\arcsin r$ in $\operatorname{span}\{\ket{2},\ket{j}\}$ and the identity on the remaining $1$-dimensional complement $\operatorname{span}\{\ket{1-j}\}$:
\begin{align}
 U_{0,j}\ket{2}&=\sqrt{1-r^2}\,\ket{2}+r\ket{j},\nonumber\\
 U_{0,j}\ket{j}&=-r\ket{2}+\sqrt{1-r^2}\,\ket{j},\nonumber\\
 U_{0,j}\ket{1-j}&=\ket{1-j}.
 \label{eq:SM-U0j-def}
\end{align}
In $\operatorname{span}\{\ket{2},\ket{j}\}$, the eigenvalues of $U_{0,j}-I$ are $e^{\pm\ii\arcsin r}-1$, whose modulus is $2\sin(\tfrac{1}{2}\arcsin r)\le 2r$. Hence $\|U_{0,j}-I\|\le 2r$, and by the triangle inequality,
\begin{equation}
 \|U_{0,0}-U_{0,1}\|\le\|U_{0,0}-I\|+\|U_{0,1}-I\|\le 4r=\mathcal{O}(r),
 \label{eq:SM-U0j-diff}
\end{equation}
with the same bound holding for $U_{0,j}^\dagger$ and their controlled versions. After $q$ calls to the initial-state oracle (or its inverse), replacing the $q$ calls from $U_{0,0}$ to $U_{0,1}$ one at a time via the hybrid telescoping argument bounds the distance between the two final quantum states by
\begin{equation}
 \|\psi_0-\psi_1\|\le q\,\|U_{0,0}-U_{0,1}\|\le 4qr=\mathcal{O}(qr).
 \label{eq:SM-U0-hybrid}
\end{equation}
Because the two ideal normalized outputs $\ket{0}$ and $\ket{1}$ are orthogonal, achieving a fixed heralded success probability and a sufficiently small fixed state error requires constant distinguishability $\|\psi_0-\psi_1\|=\Omega(1)$, which forces $q=\Omega(1/r)=\Omega(R_f)$.

\paragraph{3. Adaptive amplitude estimation when $\|f(A)b\|$ is unknown.}
Put $r=\|f(A)b\|/C=(C_\star/C)R_f^{-1}>0$. To prepare the output state without prior knowledge of $r$, run stages $j=0,1,2,\dots$ with decreasing thresholds, block tolerances, and failure budgets:
\begin{equation}
 h_j=2^{-j},\qquad
 \epsilon_{\mathrm{BE},j}=\frac{\epsilon h_j}{64},\qquad
 \delta_j=\frac{\epsilon_{\mathrm{fail}}}{4(j+1)^2}.
 \label{eq:SM-adapt-params}
\end{equation}
Summing the estimation failure budgets over all stages gives
\begin{equation}
 \sum_{j=0}^\infty \delta_j
 =\frac{\epsilon_{\mathrm{fail}}}{4}\sum_{j=0}^\infty \frac{1}{(j+1)^2}
 =\frac{\pi^2}{24}\,\epsilon_{\mathrm{fail}}<\frac{\epsilon_{\mathrm{fail}}}{2}.
 \label{eq:SM-adapt-fail-sum}
\end{equation}
At stage $j$, construct the block-encoding at tolerance $\epsilon_{\mathrm{BE},j}$ (so the actual success amplitude $\|V_{00}^{(j)}b\|$ differs from $r$ by at most $\epsilon_{\mathrm{BE},j}\le h_j/64$). Estimate $\|V_{00}^{(j)}b\|$ to additive error $h_j/16$ using Brassard--H\o{}yer--Mosca--Tapp amplitude estimation~\cite{Brassard2002} boosted by $\mathcal{O}(\log(1/\delta_j))$ independent median repetitions so that the estimate fails with probability at most $\delta_j$. Accept at the first stage $j$ whose estimate exceeds $h_j$.

Assuming all estimation stages succeed (probability $>1-\epsilon_{\mathrm{fail}}/2$):
\begin{itemize}
\item Whenever stage $j$ accepts, the estimate exceeds $h_j$, so
\begin{align}
 \|V_{00}^{(j)}b\|&\ge h_j-\frac{h_j}{16}=\frac{15}{16}h_j>\frac{h_j}{2},\nonumber\\
 r&\ge\|V_{00}^{(j)}b\|-\epsilon_{\mathrm{BE},j}\ge\frac{15}{16}h_j-\frac{h_j}{64}=\frac{59}{64}h_j>\frac{h_j}{2}.
 \label{eq:SM-adapt-accept}
\end{align}
By Eq.~\eqref{eq:SM-state-err-derivation}, the normalized output state at stage $j$ then has Euclidean error at most
\begin{equation}
 \frac{2\epsilon_{\mathrm{BE},j}}{r}
 \le\frac{2(\epsilon h_j/64)}{(59/64)h_j}
 =\frac{2}{59}\epsilon<\epsilon.
 \label{eq:SM-adapt-err}
\end{equation}
\item At stage $J=\lceil\log_2(2/r)\rceil$, we have $h_J=2^{-J}\le r/2$, hence $r\ge 2h_J$ and the estimated amplitude is at least
\begin{equation}
 r-\epsilon_{\mathrm{BE},J}-\frac{h_J}{16}
 \ge 2h_J-\frac{h_J}{64}-\frac{h_J}{16}
 =\frac{123}{64}h_J>h_J.
 \label{eq:SM-adapt-stop}
\end{equation}
Therefore acceptance is guaranteed by stage $J$, with the accepted threshold $h_j$ obeying $r/4<h_J\le h_j\le\frac{64}{59}r$ (within constant factors of $r$), and hence $\epsilon_{\mathrm{BE},j}=\epsilon h_j/64\ge\epsilon r/256$.
\end{itemize}
Upon acceptance at stage $j$, amplify a freshly prepared block using the certified lower bound $h_j/2$ on the success amplitude. Each heralded amplification run succeeds with constant probability in $\mathcal{O}(1/h_j)=\mathcal{O}(1/r)$ calls; repeating on fresh inputs $\mathcal{O}(\log(1/\epsilon_{\mathrm{fail}}))$ times reduces the amplification failure probability to at most $\epsilon_{\mathrm{fail}}/2$. By a union bound, total failure probability is at most $\epsilon_{\mathrm{fail}}$. Summing the geometric stage query costs $\sum_{k=0}^j 2^k=\mathcal{O}(2^j)=\mathcal{O}(1/r)$ yields
\begin{equation}
 Q_A^{\mathrm{state}}
 =\mathcal{O}\!\left(\frac{\log((J+2)/\epsilon_{\mathrm{fail}})}{r}\,Q_{\mathrm{block}}\!\left(\frac{\epsilon r}{256}\right)\right),
 \qquad
 Q_0^{\mathrm{state}}
 =\mathcal{O}\!\left(\frac{\log((J+2)/\epsilon_{\mathrm{fail}})}{r}\right).
 \label{eq:SM-appstate-adaptive}
\end{equation}

\paragraph{4. Exact comparison with padded Taylor LCU for fractional state preparation.}
Consider the Mittag-Leffler propagator $E_\alpha(-t^\alpha A)=\sum_{k=0}^\infty c_k(-X)^k$ implemented by Taylor LCU~\cite{Berry2015Taylor} in $X=A/\alpha_A$, where
\begin{equation}
 c_k=\frac{(t^\alpha\alpha_A)^k}{\Gamma(1+\alpha k)}>0,\qquad
 C_{\mathrm{Tay}}=\sum_{k=0}^\infty c_k=E_\alpha(t^\alpha\alpha_A)=\Theta\!\left(e^{t\alpha_A^{1/\alpha}}\right).
 \label{eq:SM-taylor-ck}
\end{equation}
Truncating after degree $d$ leaves tail norm bounded by
\begin{equation}
 \left\|\sum_{k>d}c_k(-X)^k\right\|
 \le\sum_{k>d}c_k
 \le 2^{-d-1}\sum_{k>d}2^k c_k
 \le 2^{-d-1}E_\alpha(2t^\alpha\alpha_A).
 \label{eq:SM-taylor-trunc}
\end{equation}
Choosing $d=\mathcal{O}(t\alpha_A^{1/\alpha}+\log(1/\epsilon_{\mathrm{BE}}))$ ensures that the normalized truncation error is at most $\epsilon_{\mathrm{BE}}$, and the retained coefficient sum $\sum_{k=0}^d c_k$ is within relative error $\epsilon_{\mathrm{BE}}$ of $C_{\mathrm{Tay}}$. To realize the exact known scale $C_{\mathrm{Tay}}$, prepare the branch distribution
\begin{equation}
 \Pr(k)=\frac{c_k}{C_{\mathrm{Tay}}}\quad (0\le k\le d),\qquad
 \Pr(\mathrm{pad})=1-\sum_{k=0}^d \frac{c_k}{C_{\mathrm{Tay}}}.
 \label{eq:SM-taylor-probs}
\end{equation}
On branch $k\in\{0,\dots,d\}$, multiplying $k$ copies of $U_A$ with separate signal ancillas and applying phase $(-1)^k$ block-encodes $(-X)^k$. On branch $\mathrm{pad}$, flipping a fresh ancilla implements a zero signal block. Unpreparing the branch register returns
\begin{equation}
 \frac{1}{C_{\mathrm{Tay}}}\sum_{k=0}^d c_k(-X)^k.
 \label{eq:SM-taylor-out}
\end{equation}
When preparing $u(t)/\|u(t)\|$ to Euclidean error $\epsilon$, Eq.~\eqref{eq:SM-epsBE-req} sets each circuit's block tolerance proportional to $\epsilon\|u(t)\|/(C\|u_0\|)$, and the number of amplification calls scales as $C\|u_0\|/\|u(t)\|$. Taking the ratio between our NTOBE scale $C$ and $C_{\mathrm{Tay}}$ cancels $\|u(t)\|$ and $\|u_0\|$ identically:
\begin{equation}
 \frac{C}{C_{\mathrm{Tay}}}=
 \begin{cases}
  \Theta\!\left(e^{-t\alpha_A^{1/\alpha}}\right), & 0<\alpha\le 1\text{ (accretive) or }1<\alpha<2\text{ (strict sector)},\\[4pt]
  \Theta\!\left(e^{-t\alpha_A^{1/\alpha}[1-\cos(\pi/(2\alpha))]}\right), & \alpha>1\text{ (accretive)}.
 \end{cases}
 \label{eq:SM-nt-state-taylor-ratio}
\end{equation}
These exponential reductions occur in the outer number of amplification rounds, dominating any polynomial differences in per-call query, gate, or classical data-loading costs at long times (determining a finite-time crossover at a specific $t$ requires inserting the actual circuit and data-loading gate counts).

\section{\texorpdfstring{Caputo Fractional Evolution and NTOBEs for Fractional Orders at Most One ($0<\alpha\le 1$)}{Caputo Fractional Evolution and NTOBEs for Fractional Orders at Most One}}
\label{sec:SM-low}

\subsection{Laplace-transform derivation of the Caputo fractional propagator}
\label{sec:SM-caputo}

We consider the time-fractional initial-value problem of real order $\alpha>0$:
\begin{equation}
 {}^{\rm C}D_t^\alpha u(t)=-Au(t),\qquad
 u(0)=u_0,\qquad
 u^{(j)}(0)=0\quad (1\le j<\lceil\alpha\rceil).
 \label{eq:SM-caputo-eq}
\end{equation}
For noninteger $\alpha$, set $m=\lceil\alpha\rceil$. The Caputo derivative integrates the ordinary $m$th derivative over the history of $u$~\cite{Caputo1967}:
\begin{equation}
 {}^{\rm C}D_t^\alpha u(t)
 =\frac{1}{\Gamma(m-\alpha)}\int_0^t (t-\xi)^{m-\alpha-1}u^{(m)}(\xi)\,d\xi.
 \label{eq:SM-caputo-int}
\end{equation}
For integer order $\alpha=m$, ${}^{\rm C}D_t^m u(t)=u^{(m)}(t)$ is the ordinary $m$th derivative. Define the Laplace transform $\widehat{u}(s)=\int_0^\infty e^{-st}u(t)\,dt$. By the convolution theorem and the vanishing higher initial derivatives $u^{(j)}(0)=0$ ($1\le j<m$),
\begin{align}
 \mathcal{L}\big\{{}^{\rm C}D_t^\alpha u\big\}(s)
 &=\frac{1}{s^{m-\alpha}}\left(s^m\widehat{u}(s)-\sum_{j=0}^{m-1}s^{m-1-j}u^{(j)}(0)\right)\nonumber\\
 &=s^\alpha\widehat{u}(s)-s^{\alpha-1}u_0.
 \label{eq:SM-caputo-L}
\end{align}
Applying the Laplace transform to Eq.~\eqref{eq:SM-caputo-eq} therefore gives
\begin{equation}
 s^\alpha\widehat{u}(s)-s^{\alpha-1}u_0=-A\widehat{u}(s)
 \quad\Longrightarrow\quad
 (s^\alpha I+A)\widehat{u}(s)=s^{\alpha-1}u_0.
 \label{eq:SM-caputo-alg}
\end{equation}
For real $s>0$ with $s^\alpha>\|A\|$, we have $\|s^{-\alpha}A\|<1$, so expanding the inverse as a geometric series yields
\begin{align}
 \widehat{u}(s)
 &=s^{\alpha-1}(s^\alpha I+A)^{-1}u_0\nonumber\\
 &=s^{-1}(I+s^{-\alpha}A)^{-1}u_0\nonumber\\
 &=\sum_{k=0}^\infty \frac{(-A)^k u_0}{s^{1+\alpha k}}.
 \label{eq:SM-caputo-series}
\end{align}
Since the Laplace transform of $t^{\alpha k}/\Gamma(1+\alpha k)$ is $s^{-1-\alpha k}$, inverting Eq.~\eqref{eq:SM-caputo-series} term by term gives $u(t)=M_\alpha(t)u_0$, where the propagator is the matrix Mittag-Leffler function~\cite{Higham2008,Gorenflo2020}
\begin{align}
 M_\alpha(t)
 &=E_\alpha(-t^\alpha A)\nonumber\\
 &=\sum_{k=0}^\infty \frac{(-t^\alpha A)^k}{\Gamma(1+\alpha k)}\nonumber\\
 &=E_\alpha(-t^\alpha\alpha_A X).
 \label{eq:SM-mlseries}
\end{align}

Throughout our fractional-evolution analysis we assume $A=L+\ii H$ with $L\succeq 0$, fix an efficiently computable order $\alpha>0$, and take $0<\epsilon_{\mathrm{BE}}<1/4$. At $t=0$ the propagator is simply $I$. For $t>0$, the query bounds in the main text are stated in the long-time regime $t\alpha_A^{1/\alpha}\ge 1$ (or $t(\rho\alpha_A)^{1/\alpha}\ge 1$ for a norm certificate $\|A\|\le\rho\alpha_A$); for shorter times, replace the dimensionless time factor by its maximum with $1$ (retaining the prefactor $1/\rho$ in the certified-norm case).

\subsection{\texorpdfstring{The positive Laplace measure and the Hermitian-sampling circuit ($0<\alpha\le 1$)}{The positive Laplace measure and the Hermitian-sampling circuit}}
\label{sec:SM-low-contour}

\paragraph{1. Pollard's positive measure and exact benchmark $C_\star=1$.}
For $0<\alpha<1$, Pollard's theorem~\cite{Pollard1948,Mainardi2010,Gorenflo2020} provides a positive probability measure $\mu_\alpha$ on $[0,\infty)$ of total mass $1$ whose moments are
\begin{equation}
 \int_0^\infty s^k\,\mu_\alpha(ds)=\frac{k!}{\Gamma(1+\alpha k)}\qquad (k=0,1,2,\dots).
 \label{eq:SM-pollard-k}
\end{equation}
Expanding the matrix exponential $e^{-st^\alpha A}$ in powers of $-t^\alpha A$ and integrating term by term yields
\begin{align}
 \int_0^\infty e^{-st^\alpha A}\,\mu_\alpha(ds)
 &=\int_0^\infty \left(\sum_{k=0}^\infty \frac{(-t^\alpha A)^k}{k!}s^k\right)\mu_\alpha(ds)\nonumber\\
 &=\sum_{k=0}^\infty \frac{(-t^\alpha A)^k}{k!}\int_0^\infty s^k\,\mu_\alpha(ds)\nonumber\\
 &=\sum_{k=0}^\infty \frac{(-t^\alpha A)^k}{\Gamma(1+\alpha k)}\nonumber\\
 &=E_\alpha(-t^\alpha A).
 \label{eq:SM-tail-laplace}
\end{align}
Interchanging summation and integration is justified because the integrated sum of operator norms is bounded by
\[
 \sum_{k=0}^\infty \frac{(t^\alpha\alpha_A)^k}{k!}\int_0^\infty s^k\,\mu_\alpha(ds)
 =E_\alpha(t^\alpha\alpha_A)<\infty.
\]
By accretivity ($L\succeq 0$), for every vector $v$ and $s\ge 0$,
\begin{equation}
 \frac{d}{ds}\|e^{-sA}v\|^2
 =-2\,(e^{-sA}v)^\dagger L\,(e^{-sA}v)\le 0,
 \label{eq:SM-exp-contract}
\end{equation}
so $\|e^{-st^\alpha A}\|\le 1$ for all $s\ge 0$. Taking operator norms in Eq.~\eqref{eq:SM-tail-laplace} gives
\begin{equation}
 \|E_\alpha(-t^\alpha A)\|
 \le\int_0^\infty \|e^{-st^\alpha A}\|\,\mu_\alpha(ds)
 \le\int_0^\infty \mu_\alpha(ds)=1.
 \label{eq:SM-low-norm1}
\end{equation}
Because $A=0$ is accretive and gives $\|E_\alpha(0)\|=1$ at every $t$, we obtain the exact class benchmark $C_\star=1$ for all $0<\alpha<1$. At $\alpha=1$, $\mu_1$ is the point mass concentrated at $s=1$, where time-independent LCHS achieves $C=\mathcal{O}(1)$ in $\mathcal{O}(t\alpha_A\log(1/\epsilon_{\mathrm{BE}}))$ matrix queries~\cite{LowSomma2025}.

\paragraph{2. Complexified entire function $F(z)$ and rectangular residue identity.}
For direct Hermitian sampling via CBMD~\cite{Wang2026CBMD} ($0<\alpha<1$), introduce the matrix-valued entire function
\begin{equation}
 F(z)=E_\alpha\!\big[-\ii t^\alpha(H+zL)\big],
 \qquad
 a=t^\alpha\alpha_A>0.
 \label{eq:SM-Fz}
\end{equation}
Since $-\ii(H-\ii L)=-(L+\ii H)=-A$, evaluating at $z=-\ii$ gives the target propagator $F(-\ii)=E_\alpha(-t^\alpha A)$, whereas every real point $z=x\in\R$ gives a Hermitian argument $H+xL$.

Write $z=x+\ii y$ ($x,y\in\R$). Then
\[
 -\ii(H+zL)=-\ii\big(H+(x+\ii y)L\big)=yL-\ii(H+xL),
\]
whose Hermitian part is $yL$. Differentiating $\|e^{-\ii st^\alpha(H+zL)}v\|^2$ with respect to $s\ge 0$ gives
\begin{equation}
 \frac{d}{ds}\left\|e^{-\ii st^\alpha(H+zL)}v\right\|^2
 =2y\,t^\alpha\,\big(e^{-\ii st^\alpha(H+zL)}v\big)^\dagger L\,\big(e^{-\ii st^\alpha(H+zL)}v\big).
 \label{eq:SM-Fz-diff}
\end{equation}
When $y\le 0$, $L\succeq 0$ implies the right-hand side is $\le 0$, so $\|e^{-\ii st^\alpha(H+zL)}\|\le 1$. When $y>0$, $\|L\|\le\alpha_A$ bounds the right-hand side by $2ya\|e^{-\ii st^\alpha(H+zL)}v\|^2$, giving $\|e^{-\ii st^\alpha(H+zL)}\|\le e^{say}$. Integrating against $\mu_\alpha(ds)$ via Eq.~\eqref{eq:SM-tail-laplace} therefore yields
\begin{equation}
 \left\|e^{-\ii st^\alpha(H+zL)}\right\|\le e^{sa\max(0,y)},
 \qquad
 \|F(z)\|\le
 \begin{cases}
  1, & y\le 0,\\[2pt]
  E_\alpha(ay), & y\ge 0.
 \end{cases}
 \label{eq:SM-Fz-bound}
\end{equation}

To express $F(-\ii)$ in terms of real nodes $jh$, fix parameters $\gamma\ge 1$ and $h>0$, and define
\begin{equation}
 w_\gamma(z)=\frac{\exp\!\big[1-\ii z-(z^2+1)/(4\gamma^2)\big]}{\pi(1+z^2)},
 \qquad
 k_h(z)=\frac{e^{-2\pi/h}-1}{e^{-2\pi\ii z/h}-1}.
 \label{eq:SM-wg-kh}
\end{equation}
Consider the counterclockwise rectangular contour with:
\begin{itemize}
\item horizontal extent $[-R,R]$ where $R=(J+\tfrac{1}{2})h$ and $J\in\mathbb{N}$ is chosen so that $R\ge 2\gamma^2$,
\item lower horizontal edge at $\Ima z=-2\gamma^2$,
\item upper horizontal edge at $\Ima z=d\in(0,1/2]$.
\end{itemize}
Inside this rectangle, $w_\gamma(z)k_h(z)F(z)$ has simple poles at $z=-\ii$ (from $1+z^2=(z+\ii)(z-\ii)$, while $z=+\ii$ lies strictly above $\Ima z=d\le 1/2$) and at the real mesh points $z=jh$ for $|j|\le J$ (from $e^{-2\pi\ii z/h}-1=0$). Evaluating each residue explicitly:
\begin{align}
 2\pi\ii\,\Res_{z=-\ii}\big(w_\gamma k_h F\big)
 &=2\pi\ii\cdot\frac{\exp[1-\ii(-\ii)-0]}{\pi(-2\ii)}\cdot\frac{e^{-2\pi/h}-1}{e^{-2\pi/h}-1}\cdot F(-\ii)
 =-F(-\ii),\\[4pt]
 2\pi\ii\,\Res_{z=jh}\big(w_\gamma k_h F\big)
 &=2\pi\ii\cdot w_\gamma(jh)\cdot\frac{e^{-2\pi/h}-1}{-2\pi\ii/h}\cdot F(jh)
 =c_j\,F(jh),
 \label{eq:SM-cbmd-res}
\end{align}
where
\begin{equation}
 c_j=(1-e^{-2\pi/h})h\,w_\gamma(jh),\qquad |j|\le J.
 \label{eq:SM-cj-def}
\end{equation}
By the residue theorem~\cite{Wang2026CBMD,Trefethen2014}, the contour integral around the rectangle equals $\sum_{j=-J}^J c_j F(jh)-F(-\ii)$.

\paragraph{3. Edge-by-edge bounds on the rectangular contour integral.}
We bound the integral of $\|w_\gamma(z)k_h(z)F(z)\|$ on each of the four sides explicitly:

\emph{Upper edge ($z=x+\ii d$, $-R\le x\le R$, $0<d\le 1/2$).}
Here $|e^{-2\pi\ii(x+\ii d)/h}-1|=|e^{2\pi d/h}e^{-2\pi\ii x/h}-1|\ge e^{2\pi d/h}-1$, so $|k_h(z)|\le(e^{2\pi d/h}-1)^{-1}$. In the denominator of $w_\gamma$,
\begin{align}
 |1+(x+\ii d)^2|
 &=\sqrt{(1-d^2+x^2)^2+4x^2 d^2}\nonumber\\
 &\ge x^2+1-d^2\nonumber\\
 &\ge x^2+(1-d)^2,
\end{align}
since $1-d^2-(1-d)^2=2d(1-d)>0$. In the numerator of $w_\gamma$,
\[
 \Rea\!\left[1-\ii(x+\ii d)-\frac{(x+\ii d)^2+1}{4\gamma^2}\right]
 =1+d-\frac{x^2+(1-d^2)}{4\gamma^2}
 \le 1+d\le\frac{3}{2}.
\]
Using $\|F(x+\ii d)\|\le E_\alpha(ad)$ and $\int_{-\infty}^\infty \frac{dx}{\pi[x^2+(1-d)^2]}=\frac{1}{1-d}\le 2$, the upper-edge integral is bounded by
\begin{equation}
 \int_{-R}^R \|w_\gamma(x+\ii d)k_h(x+\ii d)F(x+\ii d)\|\,dx
 \le\frac{e^{3/2}E_\alpha(ad)}{e^{2\pi d/h}-1}\int_{-\infty}^\infty\frac{dx}{\pi[x^2+(1-d)^2]}
 \le\frac{2e^{3/2}E_\alpha(ad)}{e^{2\pi d/h}-1}.
 \label{eq:SM-upper-edge}
\end{equation}

\emph{Lower edge ($z=x-2\ii\gamma^2$, $-R\le x\le R$, $\gamma\ge 1$).}
Here $|e^{-2\pi\ii z/h}|=e^{-4\pi\gamma^2/h}\le e^{-2\pi/h}$, so
\[
 |k_h(z)|
 =\frac{1-e^{-2\pi/h}}{|e^{-2\pi\ii x/h}e^{-4\pi\gamma^2/h}-1|}
 \le\frac{1-e^{-2\pi/h}}{1-e^{-4\pi\gamma^2/h}}
 \le 1.
\]
For $w_\gamma$, the real part of the exponent is
\[
 \Rea\!\left[1-\ii(x-2\ii\gamma^2)-\frac{(x-2\ii\gamma^2)^2+1}{4\gamma^2}\right]
 =1-2\gamma^2-\frac{x^2-4\gamma^4+1}{4\gamma^2}
 =1-\gamma^2-\frac{x^2+1}{4\gamma^2}
 \le 1-\gamma^2,
\]
and the denominator satisfies $|1+z^2|=|z-\ii||z+\ii|=\sqrt{x^2+(2\gamma^2+1)^2}\sqrt{x^2+(2\gamma^2-1)^2}\ge x^2+(2\gamma^2-1)^2$. Since $\|F(z)\|\le 1$ and $2\gamma^2-1\ge 1$, the lower-edge integral is bounded by
\begin{equation}
 \int_{-R}^R \|w_\gamma(x-2\ii\gamma^2)k_h(x-2\ii\gamma^2)F(x-2\ii\gamma^2)\|\,dx
 \le e^{1-\gamma^2}\int_{-\infty}^\infty \frac{dx}{\pi[x^2+(2\gamma^2-1)^2]}
 =\frac{e^{1-\gamma^2}}{2\gamma^2-1}
 \le e^{1-\gamma^2}.
 \label{eq:SM-lower-edge}
\end{equation}

\emph{Vertical edges ($z=\pm R+\ii y$, $-2\gamma^2\le y\le d$, $R=(J+\tfrac{1}{2})h\ge 2\gamma^2$).}
Because $R/h=J+\tfrac{1}{2}$, we have $e^{-2\pi\ii(\pm R)/h}=-1$, so
\begin{equation}
 |k_h(\pm R+\ii y)|
 =\frac{1-e^{-2\pi/h}}{|-e^{2\pi y/h}-1|}
 =\frac{1-e^{-2\pi/h}}{e^{2\pi y/h}+1}
 \le\begin{cases}
  1, & y\le 0,\\[2pt]
  e^{-2\pi y/h}, & y\ge 0.
 \end{cases}
 \label{eq:SM-kh-vert}
\end{equation}
Assume $h$ satisfies $2\pi d/h\ge\log E_\alpha(ad)$. Because $y\mapsto E_\alpha(ay)=\int_0^\infty e^{say}\mu_\alpha(ds)$ is the moment-generating function of a positive probability measure, $\log E_\alpha(ay)$ is convex on $[0,d]$ with $\log E_\alpha(0)=0$. Hence for every $y\in[0,d]$,
\begin{align}
 \log E_\alpha(ay)
 &\le\frac{y}{d}\log E_\alpha(ad)
 \le\frac{y}{d}\cdot\frac{2\pi d}{h}
 =\frac{2\pi y}{h}
 \quad\Longrightarrow\quad
 E_\alpha(ay)\le e^{2\pi y/h}.
\end{align}
Combining this with Eqs.~\eqref{eq:SM-Fz-bound} and~\eqref{eq:SM-kh-vert} gives $\|k_h(\pm R+\ii y)F(\pm R+\ii y)\|\le 1$ across the entire vertical segment $-2\gamma^2\le y\le d$. Next, because $R\ge 2\gamma^2\ge 2$ and $y\in[-2\gamma^2,d]$ ($d\le 1/2$), we have $|1+(\pm R+\ii y)^2|\ge R^2$ and
\[
 \Rea\!\left[1-\ii(\pm R+\ii y)-\frac{(\pm R+\ii y)^2+1}{4\gamma^2}\right]
 =1+y-\frac{R^2-y^2+1}{4\gamma^2}
 \le 1-\gamma^2+y+\frac{y^2}{4\gamma^2},
\]
using $R^2/(4\gamma^2)\ge\gamma^2$. On $[-2\gamma^2,0]$, $y+y^2/(4\gamma^2)=y(1+y/(4\gamma^2))\le y/2$; on $[0,d]$, $y+y^2/(4\gamma^2)\le d+d^2/(4\gamma^2)$. Summing the two vertical sides gives
\begin{align}
 \sum_{\pm}\int_{-2\gamma^2}^d \|w_\gamma(\pm R+\ii y)k_h(\pm R+\ii y)F(\pm R+\ii y)\|\,dy
 &\le\frac{2e^{1-\gamma^2}}{\pi R^2}\left(\int_{-2\gamma^2}^0 e^{y/2}\,dy+\int_0^d e^{d+d^2/(4\gamma^2)}\,dy\right)\nonumber\\
 &\le\frac{2e^{1-\gamma^2}}{4\pi\gamma^4}\left(2+\frac{1}{2}e^{1/2+1/16}\right)\nonumber\\
 &<1.9\,e^{-\gamma^2}.
 \label{eq:SM-vert-edge}
\end{align}

\emph{Combined sampling error and $\ell_1$ weight sum.}
Adding Eqs.~\eqref{eq:SM-upper-edge}, \eqref{eq:SM-lower-edge}, and~\eqref{eq:SM-vert-edge} (noting $2e^{3/2}<10$ and $e+1.9<5$), and using $|w_\gamma(jh)|\le\frac{e}{\pi(1+j^2h^2)}$ together with the identity $\sum_{j\in\mathbb{Z}}\frac{h}{\pi(1+j^2h^2)}=\coth(\pi/h)$ gives
\begin{align}
 \left\|F(-\ii)-\sum_{j=-J}^J c_j F(jh)\right\|
 &\le\frac{10\,E_\alpha(ad)}{e^{2\pi d/h}-1}+5\,e^{-\gamma^2},\\[4pt]
 \sum_{j=-J}^J |c_j|
 &\le e(1-e^{-2\pi/h})\coth\!\left(\frac{\pi}{h}\right)
 =e(1+e^{-2\pi/h})\le 2e.
 \label{eq:SM-cbmd-final-err}
\end{align}
For any absolute sampling tolerance $0<\epsilon_{\mathrm{samp}}<1/4$, choose
\begin{equation}
 \gamma^2=\log\frac{10}{\alpha\epsilon_{\mathrm{samp}}},\qquad
 d=\min\!\left\{\frac{1}{2},\,\frac{\gamma^{2\alpha}}{a}\right\},\qquad
 h=\frac{2\pi d}{\log\big(1+20\,E_\alpha(ad)/\epsilon_{\mathrm{samp}}\big)},
 \label{eq:SM-cbmd-choice}
\end{equation}
and let $J$ be the smallest integer satisfying $(J+\tfrac{1}{2})h\ge 2\gamma^2$. Then $2\pi d/h\ge\log E_\alpha(ad)$ holds automatically, both terms in Eq.~\eqref{eq:SM-cbmd-final-err} are at most $\epsilon_{\mathrm{samp}}/2$, and $Jh=\mathcal{O}(\log(1/\epsilon_{\mathrm{samp}}))$.

\paragraph{4. Hermitian signal encoding, QSVT polynomial degree, and query count.}
At each node $jh$ ($|j|\le J$), express the scaled Hermitian operator in terms of $X$ and $X^\dagger$:
\begin{equation}
 \frac{H+jh\,L}{\alpha_A(1+Jh)}
 =\frac{jh-\ii}{2(1+Jh)}\,X+\frac{jh+\ii}{2(1+Jh)}\,X^\dagger.
 \label{eq:SM-cbmd-herm-lcu}
\end{equation}
The two coefficient moduli sum to
\[
 \left|\frac{jh-\ii}{2(1+Jh)}\right|+\left|\frac{jh+\ii}{2(1+Jh)}\right|
 =\frac{\sqrt{1+j^2h^2}}{1+Jh}\le 1.
\]
Padding the unused weight with a zero-signal branch block-encodes $(H+jhL)/[\alpha_A(1+Jh)]$ coherently across $j$ at unit scale (spectrum inside $[-1,1]$) with one controlled matrix query.

On the real scalar variable $x\in[-1,1]$, the circuit approximates $E_\alpha(-\ii bx)$ with $b=t^\alpha\alpha_A(1+Jh)$. To bound the required polynomial degree, use Markov's inequality and the positive-axis estimate $E_\alpha(y)\le\alpha^{-1}e^{y^{1/\alpha}}$~\cite{Gorenflo2020} for any $y>0$ and $s>0$:
\begin{align}
 \mu_\alpha([s,\infty))
 &\le e^{-ys}\int_0^\infty e^{yu}\,\mu_\alpha(du)\nonumber\\
 &=e^{-ys}E_\alpha(y)\nonumber\\
 &\le\alpha^{-1}\exp\!\big(-ys+y^{1/\alpha}\big).
 \label{eq:SM-mu-tail}
\end{align}
Setting the derivative with respect to $y$ to zero gives $-s+\alpha^{-1}y^{(1-\alpha)/\alpha}=0$, i.e., $y=(\alpha s)^{\alpha/(1-\alpha)}$, at which
\begin{align}
 -ys+y^{1/\alpha}
 &=-(\alpha s)^{\frac{\alpha}{1-\alpha}}s+(\alpha s)^{\frac{1}{1-\alpha}}\nonumber\\
 &=-(1-\alpha)\alpha^{\frac{\alpha}{1-\alpha}}s^{\frac{1}{1-\alpha}},
\end{align}
yielding
\begin{equation}
 \mu_\alpha([s,\infty))\le\alpha^{-1}\exp\!\left[-(1-\alpha)\alpha^{\frac{\alpha}{1-\alpha}}s^{\frac{1}{1-\alpha}}\right].
 \label{eq:SM-mu-superexp}
\end{equation}
Truncating the integral $E_\alpha(-\ii bx)=\int_0^\infty e^{-\ii bsx}\mu_\alpha(ds)$ at $s=\mathcal{O}(\log^{1-\alpha}(1/\epsilon_{\mathrm{samp}}))$ loses at most $\mathcal{O}(\epsilon_{\mathrm{samp}})$ uniformly on $x\in[-1,1]$, since $|e^{-\ii bsx}|=1$. On the remaining interval $[0,s]$, the Taylor remainder of $e^{-\ii bsx}$ after degree $m-1$ has modulus at most $(bs)^m/m!$, so taking
\begin{equation}
 m=\mathcal{O}\!\left(b\log^{1-\alpha}\frac{1}{\epsilon_{\mathrm{samp}}}+\log\frac{1}{\epsilon_{\mathrm{samp}}}\right)
 \label{eq:SM-cbmd-m}
\end{equation}
controls the truncation uniformly. Integrating this Taylor polynomial against $\mu_\alpha$ produces an even real polynomial and $\ii$ times an odd real polynomial, each bounded in magnitude by $1+\mathcal{O}(\epsilon_{\mathrm{samp}})$ on $[-1,1]$. Dividing each by $2$, implementing both branches via Hermitian QSVT~\cite{Gilyen2019}, attaching phase $\ii$ to the odd branch, and combining with equal weights encodes each node at scale $4$. Combining all nodes with weights $c_j$ ($\sum_{|j|\le J}|c_j|\le 2e$) and padding with a zero-signal branch gives the fixed constant NTOBE scale $C=8e$. Setting $\epsilon_{\mathrm{samp}}$ to a fixed multiple of $\epsilon_{\mathrm{BE}}$ and substituting $b=t^\alpha\alpha_A(1+\mathcal{O}(\log(1/\epsilon_{\mathrm{BE}})))$ into Eq.~\eqref{eq:SM-cbmd-m} gives the all-time query bound
\begin{equation}
 \mathcal{O}\!\left(t^\alpha\alpha_A\log^{2-\alpha}\frac{1}{\epsilon_{\mathrm{BE}}}+\log\frac{1}{\epsilon_{\mathrm{BE}}}\right),
 \label{eq:SM-cbmd-qall}
\end{equation}
which reduces to Eq.~(5) of the main text for $t^\alpha\alpha_A\ge 1$.

\subsection{Splitting the Laplace integral, coherent Gauss--Jacobi LCHS, classical bit precision, and numerical check}
\label{sec:SM-low-tail}

\paragraph{1. Precision-independent Laplace cutoff and bounded-mass power-series tail.}
The second low-order circuit begins with the same positive measure $\mu_\alpha$ in Eq.~\eqref{eq:SM-tail-laplace} and sets a cutoff $S$ independent of the requested accuracy $\epsilon_{\mathrm{BE}}$. With $a=t^\alpha\alpha_A$, define
\begin{equation}
 S=\frac{(2a+1)^{1/\alpha}+\log(4/\alpha)}{a+1},\qquad
 d_k=\frac{a^k}{k!}\int_S^\infty s^k\,\mu_\alpha(ds)\qquad (k\ge 0).
 \label{eq:SM-tail-S}
\end{equation}
Note that for all $a>0$ and $0<\alpha<1$, $(2a+1)^{1/\alpha}>2a+1>a+1$ and $\log(4/\alpha)>0$, so $S>1$. Expanding $e^{-asX}$ in powers of $-X$ only on the tail $[S,\infty)$ splits the propagator into two parts:
\begin{equation}
 E_\alpha(-t^\alpha A)
 =\int_0^S e^{-asX}\,\mu_\alpha(ds)+\sum_{k=0}^\infty d_k(-X)^k.
 \label{eq:SM-laplace-split}
\end{equation}
Summing the nonnegative tail coefficients $d_k$ and using the positive-axis estimate $E_\alpha(y)\le\alpha^{-1}e^{y^{1/\alpha}}$ at $y=2a+1$ gives
\begin{align}
 \sum_{k=0}^\infty d_k
 &=\int_S^\infty \left(\sum_{k=0}^\infty \frac{(as)^k}{k!}\right)\mu_\alpha(ds)\nonumber\\
 &=\int_S^\infty e^{as}\,\mu_\alpha(ds)\nonumber\\
 &=\int_S^\infty e^{-(a+1)s}e^{(2a+1)s}\,\mu_\alpha(ds)\nonumber\\
 &\le e^{-(a+1)S}\int_0^\infty e^{(2a+1)s}\,\mu_\alpha(ds)\nonumber\\
 &=e^{-(a+1)S}\,E_\alpha(2a+1)\nonumber\\
 &\le e^{-(a+1)S}\,\alpha^{-1}e^{(2a+1)^{1/\alpha}}
 =\frac{1}{4}.
 \label{eq:SM-dk-sum}
\end{align}
Thus the total tail weight is at most $1/4$ at every time and every requested precision. Truncating the tail series at degree $D$ leaves operator-norm error (since $\|X\|\le 1$) bounded by
\begin{align}
 \left\|\sum_{k>D}d_k(-X)^k\right\|
 &\le\sum_{k>D}d_k\nonumber\\
 &\le 2^{-D-1}\sum_{k>D}2^k d_k\nonumber\\
 &=2^{-D-1}\sum_{k>D}\frac{(2a)^k}{k!}\int_S^\infty s^k\,\mu_\alpha(ds)\nonumber\\
 &\le 2^{-D-1}E_\alpha(2a).
 \label{eq:SM-dk-tail}
\end{align}
Since $\log E_\alpha(2a)=\mathcal{O}(a^{1/\alpha})=\mathcal{O}(t\alpha_A^{1/\alpha})$, choosing $D=\mathcal{O}(t\alpha_A^{1/\alpha}+\log(1/\epsilon_{\mathrm{BE}}))$ makes the truncation error a small constant multiple of $\epsilon_{\mathrm{BE}}$. On the quantum circuit, a product of $k$ input blocks $U_A$ with fresh auxiliary zero flags and phase $(-1)^k$ block-encodes $(-X)^k$; coherently selecting $0\le k\le D$ takes at most $D$ matrix queries with total coefficient sum $\sum_{k=0}^D d_k\le 1/4$.

\paragraph{2. Restricted Gauss quadrature and coherent tensor-product LCHS.}
On $[0,S]$, take the $n$-point Gauss quadrature rule associated with the restricted positive measure $\mu_\alpha|_{[0,S]}$. Its weights are positive and sum to $\mu_0=\mu_\alpha([0,S])\le 1$. Expand $e^{-asX}$ in $s$ through degree $2n-1$; the integral Taylor remainder is
\begin{equation}
 \frac{(-asX)^{2n}}{(2n-1)!}\int_0^1 (1-v)^{2n-1}e^{-vasX}\,dv.
 \label{eq:SM-taylor-rem}
\end{equation}
Because $vas\ge 0$ and $L\succeq 0$, contractivity gives $\|e^{-vasX}\|\le 1$ on $v\in[0,1]$, so for every $s\in[0,S]$ the remainder has norm at most
\[
 \frac{(as)^{2n}}{(2n-1)!}\|X\|^{2n}\int_0^1 (1-v)^{2n-1}\,dv
 \le\frac{(aS)^{2n}}{(2n)!}.
\]
Because the $n$-point Gauss rule integrates polynomials of degree $\le 2n-1$ exactly, the difference between the continuous head integral and the $n$-point Gauss sum has operator norm at most $2(aS)^{2n}/(2n)!$. From Eq.~\eqref{eq:SM-tail-S},
\begin{equation}
 aS=\frac{a}{a+1}\left[(2a+1)^{1/\alpha}+\log(4/\alpha)\right]
 =\begin{cases}
  \mathcal{O}(a), & a\le 1,\\
  \mathcal{O}(a^{1/\alpha})=\mathcal{O}(t\alpha_A^{1/\alpha}), & a\ge 1.
 \end{cases}
 \label{eq:SM-aS-scale}
\end{equation}
Hence choosing $n=\mathcal{O}(t\alpha_A^{1/\alpha}+\log(1/\epsilon_{\mathrm{BE}}))$ suffices to control the head quadrature error.

To evaluate the entire $n$-node Gauss sum using a single LCHS circuit rather than separate runs per node, define the scaled moments $\mu_j$ and the $n\times n$ Gram matrices $G$ and $G_1$:
\begin{equation}
 \mu_j=\int_0^S \left(\frac{s}{S}\right)^j\mu_\alpha(ds),
 \qquad
 G=(\mu_{j+k})_{j,k=0}^{n-1},
 \qquad
 G_1=(\mu_{j+k+1})_{j,k=0}^{n-1}.
 \label{eq:SM-G-G1}
\end{equation}
Since $\mu_\alpha$ has positive density on $(0,S)$ and $0\le s/S\le 1$, for every nonzero $c=(c_0,\dots,c_{n-1})^\top$,
\begin{align}
 c^\dagger G c&=\int_0^S\left|\sum_{j=0}^{n-1}c_j\left(\frac{s}{S}\right)^j\right|^2\mu_\alpha(ds)>0,\nonumber\\
 0\le c^\dagger G_1 c&=\int_0^S \frac{s}{S}\left|\sum_{j=0}^{n-1}c_j\left(\frac{s}{S}\right)^j\right|^2\mu_\alpha(ds)\le c^\dagger G c,
\end{align}
so $G\succ 0$ and $0\preceq G_1\preceq G$. Transforming to orthonormal coordinates defines the Hermitian multiplication operator $J$ and the unit vector $v$:
\begin{equation}
 J=G^{-1/2}G_1 G^{-1/2},
 \qquad
 v=\frac{G^{1/2}e_0}{\sqrt{\mu_0}},
 \qquad
 0\preceq J\preceq I,
 \qquad
 \|v\|=1.
 \label{eq:SM-J-v}
\end{equation}
Write the spectral decomposition $J=\sum_{j=0}^{n-1}x_j\ket{j}\bra{j}$ ($0\le x_j\le 1$). Multiplying orthogonal polynomials by $s/S$ yields the classical Gauss Jacobi matrix in a unitarily equivalent orthonormal basis; by the Golub--Welsch theorem~\cite{GolubWelsch1969}, the $n$-point Gauss nodes and weights on $[0,S]$ are $Sx_j$ and $\mu_0|\langle j|v\rangle|^2$. Substituting the spectral decomposition of $J$ gives
\begin{align}
 \mu_0(\bra{v}\otimes I)e^{-aS(J\otimes X)}(\ket{v}\otimes I)
 &=\sum_{j=0}^{n-1}\mu_0|\langle j|v\rangle|^2\,e^{-aS x_j X},\\[4pt]
 \Rea(J\otimes X)
 &=\frac{(J\otimes X)+(J\otimes X)^\dagger}{2}
 =J\otimes\left(\frac{L}{\alpha_A}\right)\succeq 0.
 \label{eq:SM-JX-lchs}
\end{align}
Because $0\preceq J\preceq I$, tensoring a block-encoding of $J$ with $U_A$ encodes $J\otimes X$ at unit scale using \emph{one} matrix query acting coherently on all node labels in superposition. Applying time-independent LCHS~\cite{LowSomma2025} implements $e^{-aS(J\otimes X)}/C_{\mathrm{head}}$ at fixed constant scale $C_{\mathrm{head}}\ge 1$ in $\mathcal{O}(\max\{1,aS\}\log(1/\epsilon_{\mathrm{BE}}))$ matrix queries. Combining the head block (weight $\mu_0 C_{\mathrm{head}}$) with the tail block (weight $\sum_{k=0}^D d_k\le 1/4$) and padding the unused weight with a zero-signal branch gives the fixed common scale $C_{\mathrm{head}}+1/4=\mathcal{O}(1)$ for all tolerances. Adding the head queries and the $D$ tail queries gives $\mathcal{O}(t\alpha_A^{1/\alpha}\log(1/\epsilon_{\mathrm{BE}}))$ for $t^\alpha\alpha_A\ge 1$ (and $\mathcal{O}(\log(1/\epsilon_{\mathrm{BE}}))$ for $t^\alpha\alpha_A\le 1$), proving Theorem~1 of the main text.

\paragraph{3. Classical preprocessing, Gram-matrix conditioning, and Duhamel rounding analysis.}
The matrix $J$, vector $v$, and tail coefficients $d_k$ depend only on scalars and are computed classically. Integrating the M-Wright density series term by term over $[0,S]$ yields~\cite{Mainardi2010}
\begin{equation}
 \mu_j=\sum_{k=0}^\infty \frac{(-1)^k S^{k+1}}{k!\,\Gamma(1-\alpha(k+1))(j+k+1)},
 \qquad
 d_j=\frac{a^j}{\Gamma(1+\alpha j)}-\frac{(aS)^j}{j!}\mu_j.
 \label{eq:SM-mwright}
\end{equation}
Because $1/\Gamma(z)$ vanishes at every nonpositive integer, Eq.~\eqref{eq:SM-mwright} remains valid at rational orders where specific terms vanish. By Euler's reflection formula $\Gamma(1-z)\Gamma(z)=\pi/\sin(\pi z)$, the $k$th density term has modulus bounded by
\begin{equation}
 \left|\frac{S^k}{k!\,\Gamma(1-\alpha(k+1))}\right|
 =\frac{S^k|\sin(\pi\alpha(k+1))|\,\Gamma(\alpha(k+1))}{\pi\,k!}
 \le\frac{S^k\Gamma(\alpha(k+1))}{\pi\,k!}.
 \label{eq:SM-stirling-term}
\end{equation}
Stirling's inequalities give an absolute sum $\exp[\mathcal{O}(S^{1/(1-\alpha)})]$ and a geometrically decaying tail beyond $\mathcal{O}(S^{1/(1-\alpha)})$ terms, where $S>1$ and $S^{1/(1-\alpha)}=\mathcal{O}(a^{1/\alpha})$ for $a\ge 1$. Hence for target absolute precision $2^{-b}$, summing $N=\mathcal{O}(S^{1/(1-\alpha)}+b)$ terms (each evaluated to absolute error $2^{-b-1}/N$) in fixed-point arithmetic using $\mathcal{O}(S^{1/(1-\alpha)}+\log(2+N))$ guard bits beyond the $b$ output bits keeps total arithmetic error at most $2^{-b}$.

To verify that inverting $G^{1/2}$ requires only polynomially many working bits, fix $s_0\in(0,1]$ small enough that the M-Wright density is bounded below by a positive constant $c_0>0$ on $[0,s_0]\subseteq[0,S]$. Restricting the quadratic form of $G$ to $[0,s_0]$ and substituting $u=s/s_0\in[0,1]$ gives, for every $c=(c_0,\dots,c_{n-1})^\top$,
\begin{align}
 c^\dagger G c
 &\ge c_0\int_0^{s_0}\left|\sum_{j=0}^{n-1}c_j\left(\frac{s}{S}\right)^j\right|^2 ds\nonumber\\
 &=c_0 s_0\int_0^1\left|\sum_{j=0}^{n-1}c_j\left(\frac{s_0}{S}\right)^j u^j\right|^2 du.
 \label{eq:SM-hilbert-bound}
\end{align}
The right-hand side is $c_0 s_0$ times a diagonal rescaling by $\operatorname{diag}(1,s_0/S,\dots,(s_0/S)^{n-1})$ of the $n\times n$ Hilbert matrix $(\frac{1}{j+k+1})_{j,k=0}^{n-1}$. The Hilbert matrix has smallest eigenvalue $\exp[-\mathcal{O}(n)]$, and the smallest diagonal rescaling entry squared is $(s_0/S)^{2n-2}$, so
\begin{equation}
 \lambda_{\min}(G)\ge c_0 s_0\left(\frac{s_0}{S}\right)^{2n-2}\exp[-\mathcal{O}(n)]
 =\exp\!\big[-\mathcal{O}\big(n\log(2+nS)\big)\big].
 \label{eq:SM-G-cond}
\end{equation}
Thus forming $J$, $v$, and $d_k$ requires only polynomially many working bits. If a computed Hermitian approximation $\widehat{J}$ obeys $\|\widehat{J}-J\|\le\epsilon_J$, replace it by the guaranteed positive contraction
\begin{equation}
 \frac{\widehat{J}+\epsilon_J I}{1+2\epsilon_J},
 \qquad
 0\preceq\frac{\widehat{J}+\epsilon_J I}{1+2\epsilon_J}\preceq I,
 \qquad
 \left\|\frac{\widehat{J}+\epsilon_J I}{1+2\epsilon_J}-J\right\|\le 3\epsilon_J.
 \label{eq:SM-J-round}
\end{equation}
By Duhamel's formula and contractivity of both accretive matrix exponentials, the resulting error in $e^{-aS(J\otimes X)}$ is bounded by $\mathcal{O}(aS\epsilon_J)$. Rounding each $d_k$ to absolute precision $\mathcal{O}(\epsilon_{\mathrm{BE}}/(D+1))$ controls the sum of all tail coefficient errors. For any fixed efficiently computable order with polynomial-bit-cost gamma evaluation (e.g., a fixed rational order), all scalar and local gate costs are polynomial in $t\alpha_A^{1/\alpha}+\log(1/\epsilon_{\mathrm{BE}})$.

\paragraph{4. Numerical check at $\alpha=1/2$.}
Take $\alpha=1/2$, $t=1$, $\alpha_A=1/4$, and
\begin{equation}
 L=\begin{pmatrix}0.12 & 0\\ 0 & 0\end{pmatrix},\qquad
 H=\begin{pmatrix}0.04 & 0.05\\ 0.05 & -0.02\end{pmatrix},\qquad
 u_0=\begin{pmatrix}2\\ 1+\ii\end{pmatrix},\qquad
 [L,H]=0.006\begin{pmatrix}0 & 1\\ -1 & 0\end{pmatrix}.
 \label{eq:SM-num-half}
\end{equation}
Here Eq.~\eqref{eq:SM-tail-S} gives $S=3.463553233\ldots$ and the infinite tail coefficient mass is $\sum_{k=0}^\infty d_k=0.03845194<1/4$. Holding the head integral fixed and increasing $D$ from $0$ to $12$ reduces the tail operator error from $6.55\times 10^{-3}$ to $3.97\times 10^{-16}$. Evaluating the full finite approximant with a $15$-node head rule, a Gaussian LCHS grid $|j|\le 321$, a common degree-$206$ exponential polynomial, and tail degree $D=29$ gave operator error $2.27\times 10^{-12}$ and normalized-state error $1.03\times 10^{-12}$ against an independent $80$-digit reference computed via $E_{1/2}(z)=e^{z^2}\operatorname{erfc}(-z)$ and matrix interpolation.

\section{\texorpdfstring{The Fractional Propagator Above First Order ($\alpha>1$)}{The Fractional Propagator Above First Order}}
\label{sec:SM-high}

\subsection{\texorpdfstring{Scalar growth, rounded half-disk contour, Lemma~\ref{lem:SM-reciprocal}, and proof of Theorem~\ref{thm:higher}(i)}{Scalar growth, rounded half-disk contour, Lemma S1, and proof of Theorem 2(i)}}
\label{sec:SM-high-accretive}

Fix $\alpha>1$ and $t\ge 0$. Every admissible normalized input $X=A/\alpha_A$ satisfies $\|X\|\le 1$ and $(X+X^\dagger)/2=L/\alpha_A\succeq 0$. Write
\begin{equation}
 f_t(z)=E_\alpha(-t^\alpha\alpha_A z),\qquad
 f_t(X)=E_\alpha(-t^\alpha A),\qquad
 c_\alpha=\cos\!\left(\frac{\pi}{2\alpha}\right),\qquad
 r=\frac{1}{\alpha}.
 \label{eq:SM-accall-defs}
\end{equation}

\paragraph{1. Roots-of-unity filter and scalar growth envelope.}
Set $m=\lceil\alpha/2\rceil$ and $\beta=\alpha/m\in(1,2]$. Averaging $m$th roots of unity yields
\begin{equation}
 \frac{1}{m}\sum_{j=0}^{m-1}e^{2\pi\ii jk/m}=
 \begin{cases}
  1, & m\mid k,\\
  0, & m\nmid k.
 \end{cases}
 \label{eq:SM-root-avg}
\end{equation}
Summing the series of $E_\beta$ over the rotated $m$th roots $e^{2\pi\ii j/m}w^{1/m}$ therefore retains only indices $k=mn$, where $(e^{2\pi\ii j/m}w^{1/m})^{mn}=w^n$ and $\Gamma(1+\beta mn)=\Gamma(1+\alpha n)$:
\begin{equation}
 E_\alpha(w)=\frac{1}{m}\sum_{j=0}^{m-1}E_\beta\!\left(e^{2\pi\ii j/m}w^{1/m}\right).
 \label{eq:SM-accall-filter}
\end{equation}
For $1<\beta<2$, the classical principal-sector asymptotic expansion gives $E_\beta(v)=\beta^{-1}\exp(v^{1/\beta})+\mathcal{O}(|v|^{-1})$ on $|\arg v|\le\mu$ (for any fixed $\beta\pi/2<\mu<\pi$) and $E_\beta(v)=\mathcal{O}(|v|^{-1})$ on $|\arg v|\ge\mu$; at $\beta=2$, $E_2(v)=\cosh(\sqrt{v})$~\cite{Gorenflo2020,HilferSeybold2006}. Taking the largest real exponent among the $m$ terms in Eq.~\eqref{eq:SM-accall-filter} yields a constant $K_\alpha>0$ such that
\begin{equation}
 |E_\alpha(w)|\le K_\alpha\exp\!\left[|w|^r\max\!\big(0,\cos(r\arg w)\big)\right].
 \label{eq:SM-accall-envelope}
\end{equation}
Near $z=\ii$, the principal root $(-z)^r=e^{-\ii\pi/(2\alpha)}$ has strictly largest real part $c_\alpha>0$, separated by a fixed positive gap from all other branches in Eq.~\eqref{eq:SM-accall-filter}. Continuity extends this gap to a small closed neighborhood of $z=\ii$, giving for some $\sigma_\alpha>0$:
\begin{equation}
 f_t(z)=\alpha^{-1}e^{t\alpha_A^{1/\alpha}(-z)^r}\Big(1+\mathcal{O}\big(e^{-\sigma_\alpha t\alpha_A^{1/\alpha}}\big)\Big).
 \label{eq:SM-accall-leading}
\end{equation}
The admissible scalar contraction $X=\ii I$ therefore satisfies $|f_t(\ii)|\sim\alpha^{-1}e^{c_\alpha t\alpha_A^{1/\alpha}}$, while $X=0$ gives $f_t(0)=1$ at every time.

\paragraph{2. Rounded half-disk contour $\Gamma_\eta$ and junction weight concentration.}
Set $\eta=\kappa_\alpha/\max\{1,t\alpha_A^{1/\alpha}\}$ for a sufficiently small fixed constant $\kappa_\alpha\in(0,1/4)$, and let $\Gamma_\eta$ be the counterclockwise boundary of
\begin{equation}
 \{z\in\C : |z|\le 1+\eta,\ \Rea z\ge-\eta\}.
 \label{eq:SM-accall-contour}
\end{equation}
This boundary consists of a circular arc of radius $1+\eta$ (at distance $\ge\eta$ from the unit disk) and a vertical chord at $\Rea z=-\eta$ (at distance $\eta$ from the right half-plane), so every $z\in\Gamma_\eta$ satisfies $\dist(z,W(X))\ge\eta$. For any unit vector $v$, $v^\dagger Xv\in W(X)$ gives
\begin{equation}
 \|(zI-X)v\|
 \ge|v^\dagger(zI-X)v|
 =|z-v^\dagger Xv|
 \ge\dist(z,W(X))
 \ge\eta,
 \label{eq:SM-resolvent-gap}
\end{equation}
even when $X$ is nonnormal. Hence the resolvent $R_X(z)=(zI-X)^{-1}$ obeys $\|R_X(z)\|\le\eta^{-1}$ on $\Gamma_\eta$, and Cauchy's formula~\cite{Higham2008} gives
\begin{equation}
 E_\alpha(-t^\alpha A)=\frac{1}{2\pi\ii}\oint_{\Gamma_\eta} f_t(z)R_X(z)\,dz.
 \label{eq:SM-accall-cauchy}
\end{equation}

Define $g(z)=|z|^r\cos(r\arg(-z))$ (using its continuous real value along the negative real axis and $g(0)=0$). We examine $g$ on the upper half of $\Gamma_\eta$ (the lower half follows by conjugate symmetry):
\begin{itemize}
\item On the upper circular arc $z=(1+\eta)e^{\ii\phi}$ ($0\le\phi\le\phi_\eta=\arccos[-\eta/(1+\eta)]$):
\begin{align}
 g(z)&=(1+\eta)^r\cos\!\big(r(\pi-\phi)\big),\\[4pt]
 \frac{dg}{d\phi}&=(1+\eta)^r\,r\sin\!\big(r(\pi-\phi)\big).
 \label{eq:SM-g-arc}
\end{align}
Near the upper junction $\phi=\phi_\eta$, $\frac{dg}{d\phi}$ has a fixed positive lower bound, and $g$ attains its maximum $c_\alpha+\mathcal{O}(\eta)$ at $\phi=\phi_\eta$. Away from $\phi_\eta$, strict monotonicity gives a fixed gap below $c_\alpha$.

\item On the upper vertical chord $z=-\eta+\ii y$ ($0\le y\le Y_\eta=\sqrt{1+2\eta}$):
\begin{align}
 g(z)&=\Rea\big((\eta+\ii y)^r\big),\\[4pt]
 \frac{dg}{dy}&=r|\eta+\ii y|^{r-1}\sin\!\big((1-r)\arg(\eta+\ii y)\big).
 \label{eq:SM-g-chord}
\end{align}
For $1/2\le y\le Y_\eta$ and sufficiently small $\kappa_\alpha$, $\frac{dg}{dy}$ has a fixed positive lower bound. On $0\le y\le 1/2$, the $\eta=0$ maximum is $2^{-r}c_\alpha<c_\alpha$, leaving a fixed gap below $c_\alpha$ for small $\kappa_\alpha$.
\end{itemize}
Consequently, along each piece adjacent to either junction $(-\eta,\pm Y_\eta)$, in a fixed arclength neighborhood $s\in[0,s_0]$ measured from the junction,
\begin{equation}
 g(z)\le c_\alpha+\mathcal{O}(\eta)-b\,s\qquad (b>0),
 \label{eq:SM-g-linear-drop}
\end{equation}
with $g>0$ there, while on the remainder of $\Gamma_\eta$ (which has bounded arclength), $\max(0,g(z))\le c_\alpha-b_\alpha$ for a fixed gap $b_\alpha>0$. Integrating Eq.~\eqref{eq:SM-accall-envelope} over each junction neighborhood using $t\alpha_A^{1/\alpha}\eta=\mathcal{O}(1)$ gives
\begin{equation}
 \int_0^{s_0} e^{-b\,t\alpha_A^{1/\alpha}s}\,ds
 \le\min\!\left\{s_0,\,\frac{1}{b\,t\alpha_A^{1/\alpha}}\right\},
 \label{eq:SM-junc-int}
\end{equation}
and combining all four junction neighborhoods with the exponentially suppressed remainder yields
\begin{equation}
 \int_{\Gamma_\eta}|f_t(z)|\,|dz|
 =\mathcal{O}\!\left(\frac{e^{c_\alpha t\alpha_A^{1/\alpha}}}{\max\{1,t\alpha_A^{1/\alpha}\}}\right).
 \label{eq:SM-accall-mass}
\end{equation}
Inserting $\|R_X(z)\|\le\eta^{-1}=\mathcal{O}(\max\{1,t\alpha_A^{1/\alpha}\})$ into Eq.~\eqref{eq:SM-accall-cauchy} yields $\|E_\alpha(-t^\alpha A)\|=\mathcal{O}(e^{c_\alpha t\alpha_A^{1/\alpha}})$, which together with $X=\ii I$ and $X=0$ proves $C_\star=\Theta(e^{c_\alpha t\alpha_A^{1/\alpha}})$ for $t\alpha_A^{1/\alpha}\ge 1$.

\paragraph{3. Panel Gauss quadrature and discrete weight mass.}
Partition the arc and chord (splitting at the endpoints of the fixed junction neighborhoods if needed) into panels of arclength at most $a\eta$ for a fixed small $a>0$, and apply a positive $k$-point Gauss rule in arclength $s$ on each panel, incorporating the oriented tangent $z'(s)$ into the integrand. The chord parametrization is affine, and the arc parametrization $z(s)=(1+\eta)\exp[\ii(\phi_0+s/(1+\eta))]$ has $|z'(s)|=1$ on the real parameter interval and bounded $|z'(s)|$ in a complex neighborhood. For a fixed Bernstein ellipse parameter $\varrho>1$, choosing $a$ sufficiently small ensures that the complexified image of every panel ellipse lies within distance $\eta/4$ of the panel. On each panel ellipse we therefore have:
\begin{itemize}
\item $\dist(z,W(X))\ge 3\eta/4$, so $\|R_X(z)\|=\mathcal{O}(\eta^{-1})$;
\item $|z|\le 1+\mathcal{O}(\eta)$ and $\Rea z\ge-\mathcal{O}(\eta)$, so $|f_t(z)|=\mathcal{O}(e^{c_\alpha t\alpha_A^{1/\alpha}})$ (inside a small fixed disk around $0$, $|z|^r\le c_\alpha/2$; outside that disk, $|\arg(-z)|\ge\pi/2-\mathcal{O}(\eta)$).
\end{itemize}
Applying the Bernstein-ellipse quadrature error estimate to $\langle u,f_t(z)R_X(z)v\rangle$ for arbitrary unit vectors $u,v$ and summing panel lengths gives total quadrature operator error at most $\mathcal{O}(\eta^{-1}e^{c_\alpha t\alpha_A^{1/\alpha}}\varrho^{-2k})$. Denote each node, its arclength parameter, and its positive Gauss weight by $z_j,s_j,w_j$, and set the complex Cauchy coefficient
\begin{equation}
 a_j=\frac{w_j z'(s_j)f_t(z_j)}{2\pi\ii}.
 \label{eq:SM-aj-def}
\end{equation}
Because the exponential majorant changes by at most a constant factor across any panel of length $\mathcal{O}(\eta)$, the discrete positive sum obeys the same estimate as Eq.~\eqref{eq:SM-accall-mass}, giving
\begin{equation}
 \sum_j \frac{4|a_j|}{\eta}=\mathcal{O}\!\left(e^{c_\alpha t\alpha_A^{1/\alpha}}\right).
 \label{eq:SM-discrete-4aj}
\end{equation}

\paragraph{4. Bounded odd polynomial for a scaled inverse.}
The same reciprocal polynomial implements the shifted inverses here and the block-triangular inverse in Sec.~\ref{sec:SM-poly}.

\begin{lemma}[A bounded polynomial for a scaled inverse]\label{lem:SM-reciprocal}
For any $0<h\le 1/16$ and $0<\epsilon_{\mathrm{inv}}<1/4$, there exists a real odd polynomial $q(x)$ of degree $\mathcal{O}(h^{-1}\log(1/\epsilon_{\mathrm{inv}}))$ such that
\begin{equation}
 |q(x)|\le 1\quad (|x|\le 1),\qquad
 \left|q(x)-\frac{5h}{8x}\right|\le\epsilon_{\mathrm{inv}}\quad (h\le|x|\le 1).
 \label{eq:SM-poly-reciprocal}
\end{equation}
\end{lemma}
\begin{proof}
Set $n=\lceil 2/h\rceil$, write $\phi=\arcsin x\in[-\pi/2,\pi/2]$, and define
\begin{align}
 u(x)&=1-\left(\frac{\sin(n\phi)}{n\sin\phi}\right)^2,\nonumber\\
 b_N(u)&=\sum_{k=\lceil 2N/3\rceil}^N \binom{N}{k}u^k(1-u)^{N-k},\nonumber\\
 q(x)&=\frac{5h}{8x}\,b_N\big(u(x)\big),
 \label{eq:SM-lemma-defs}
\end{align}
with $u(0)=q(0)=0$.

\emph{Polynomial parity, degree, and range of $u(x)$.}
Since $\frac{\sin(n\phi)}{\sin\phi}=U_{n-1}(\cos\phi)$ where $U_{n-1}$ is the $(n-1)$th Chebyshev polynomial of the second kind, its square $U_{n-1}(\cos\phi)^2$ is even in $\cos\phi$ and hence is a polynomial in $\cos^2\phi=1-x^2$ of degree $2(n-1)$. Thus $u(x)$ is an even polynomial in $x$ of degree at most $2(n-1)$ with $u(0)=0$. Because $b_N(0)=0$, $b_N(u(x))$ is an even polynomial divisible by $x^2$, so dividing by $x$ leaves a real odd polynomial $q(x)$ of degree at most $2N(n-1)-1$. Furthermore,
\[
 \left(\frac{\sin(n\phi)}{n\sin\phi}\right)^2
 =\left|\frac{1}{n}\sum_{j=0}^{n-1}e^{2\ii j\phi}\right|^2\in[0,1],
\]
which implies $0\le u(x)\le 1$ and $0\le b_N(u(x))\le 1$ for every $x\in[-1,1]$.

\emph{Region 1: $|x|\ge h$ (and $|x|\ge 5h/8$).}
For every $|x|\ge 5h/8$, $b_N(u(x))\le 1$ directly gives
\[
 |q(x)|=\frac{5h}{8|x|}\,b_N(u(x))\le\frac{5h}{8(5h/8)}=1.
\]
For $h\le|x|\le 1$, since $n\ge 2/h$ and $|\sin\phi|=|x|\ge h$, we have
\[
 \left|\frac{\sin(n\phi)}{n\sin\phi}\right|\le\frac{1}{n|x|}\le\frac{1}{2}
 \quad\Longrightarrow\quad
 u(x)=1-\left(\frac{\sin(n\phi)}{n\sin\phi}\right)^2\ge\frac{3}{4}.
\]
Interpreting $b_N(u)$ as the upper tail $\Pr(\operatorname{Bin}(N,u)\ge\lceil 2N/3\rceil)$, Hoeffding's inequality~\cite{Hoeffding1963} gives
\begin{equation}
 1-b_N(u)
 =\Pr\!\left(\frac{\operatorname{Bin}(N,u)}{N}<\frac{2}{3}\right)
 \le\exp\!\left[-2N\left(\frac{3}{4}-\frac{2}{3}\right)^2\right]
 =e^{-N/72},
\end{equation}
and hence
\[
 \left|q(x)-\frac{5h}{8x}\right|
 =\frac{5h}{8|x|}\big(1-b_N(u(x))\big)
 \le\frac{5}{8}\,e^{-N/72}
 <e^{-N/72}.
\]

\emph{Region 2: $h/8\le|x|\le 5h/8$.}
Using $h\le 1/16$, $n\le(2+h)/h\le 33/(16h)$, and $|\arcsin x|\le|x|/\sqrt{1-x^2}$ gives
\[
 n|\phi|
 \le\frac{33}{16h}\cdot\frac{5h/8}{\sqrt{1-(5/128)^2}}
 <1.30.
\]
Since $\frac{\sin t}{t}\ge 1-\frac{t^2}{6}$ for $|t|\le 1.30$ and $|\phi|\ge|x|=|\sin\phi|$, we obtain
\[
 \left|\frac{\sin(n\phi)}{n\sin\phi}\right|
 =\frac{\sin(n|\phi|)}{n|\phi|}\cdot\frac{|\phi|}{|\sin\phi|}
 \ge 1-\frac{(1.30)^2}{6}>\frac{1}{\sqrt{2}}
 \quad\Longrightarrow\quad
 u(x)<\frac{1}{2}.
\]
Applying Hoeffding's upper-tail inequality with $u<1/2$ yields
\begin{equation}
 b_N(u)
 =\Pr\!\left(\frac{\operatorname{Bin}(N,u)}{N}\ge\frac{\lceil 2N/3\rceil}{N}\right)
 \le\exp\!\left[-2N\left(\frac{2}{3}-\frac{1}{2}\right)^2\right]
 =e^{-N/18},
\end{equation}
so throughout $h/8\le|x|\le 5h/8$,
\[
 |q(x)|\le\frac{5h}{8(h/8)}\,b_N(u(x))\le 5\,e^{-N/18}.
\]

\emph{Region 3: $0<|x|\le h/8$.}
Expanding the squared modulus of the mean of $e^{2\ii j\phi}$ and using $1-\cos\vartheta\le\vartheta^2/2$, $|\arcsin x|\le\pi|x|/2$, and $nh\le 2+h\le 33/16$ gives
\begin{align}
 u(x)
 &=1-\frac{1}{n^2}\sum_{j,k=0}^{n-1}\cos\!\big(2(j-k)\phi\big)\nonumber\\
 &=\frac{1}{n^2}\sum_{j,k=0}^{n-1}\Big(1-\cos\!\big(2(j-k)\phi\big)\Big)\nonumber\\
 &\le\frac{2\phi^2}{n^2}\sum_{j,k=0}^{n-1}(j-k)^2\nonumber\\
 &=\frac{n^2-1}{3}\phi^2\nonumber\\
 &\le\frac{\pi^2(n^2-1)}{12}x^2
 \le 4\left(\frac{x}{h}\right)^2.
 \label{eq:SM-u-near-zero}
\end{align}
By Markov's inequality on $\operatorname{Bin}(N,u)$, $b_N(u)\le\frac{Nu}{2N/3}=\frac{3}{2}u$. Therefore, on $0<|x|\le h/8$,
\begin{align}
 |q(x)|
 &\le\frac{5h}{8|x|}\cdot\frac{3}{2}\cdot 4\left(\frac{x}{h}\right)^2\nonumber\\
 &=\frac{15}{4}\frac{|x|}{h}
 \le\frac{15}{32}<1.
\end{align}
Setting $N=\lceil 72\log(1/\epsilon_{\mathrm{inv}})\rceil$ (so $e^{-N/72}\le\epsilon_{\mathrm{inv}}$ and $5e^{-N/18}<1$ since $\epsilon_{\mathrm{inv}}<1/4$) proves Eq.~\eqref{eq:SM-poly-reciprocal} with degree $\le 2N(n-1)-1=\mathcal{O}(h^{-1}\log(1/\epsilon_{\mathrm{inv}}))$.
\end{proof}

\paragraph{5. Encoding the normalized shifted inverses and coherent LCU assembly.}
Let $a\in(0,1]$ be a lower bound on the nonzero singular values of a normalized block. To approximate $a/(4x)$ on $a\le|x|\le 1$, invoke Lemma~\ref{lem:SM-reciprocal} with $h=a/16\le 1/16$ and accuracy $\epsilon_{\mathrm{inv}}<1/4$, denoting the resulting polynomial by $q_h$. Then $\frac{2}{5}q_h(x/16)$ is real, odd, bounded by $1$ on $[-1,1]$, of degree $\mathcal{O}(a^{-1}\log(1/\epsilon_{\mathrm{inv}}))$, and on $a\le|x|\le 1$ satisfies
\[
 \left|\frac{2}{5}q_h\!\left(\frac{x}{16}\right)-\frac{a}{4x}\right|
 =\frac{2}{5}\left|q_h\!\left(\frac{x}{16}\right)-\frac{5(a/16)}{8(x/16)}\right|
 \le\frac{2}{5}\epsilon_{\mathrm{inv}}<\epsilon_{\mathrm{inv}}.
\]

For each quadrature node $z_j$ (with $|z_j|\le 2$ and certified distance bound $0<d_j\le\dist(z_j,W(X))$), combining $U_A$ with a scalar rotation encodes $S_j=(z_j I-X)/4$ at unit scale using one controlled matrix query. By Eq.~\eqref{eq:SM-resolvent-gap}, its smallest singular value is at least $a=d_j/4$. Writing the singular value decomposition $S_j=V_j\Sigma_j W_j^\dagger$, the inverse $S_j^{-1}=W_j\Sigma_j^{-1}V_j^\dagger$ reverses left and right singular vectors. Applying the odd polynomial $q(x)=\frac{2}{5}q_{a/16}(x/16)$ via QSVT~\cite{Gilyen2019} to the \emph{adjoint} block $S_j^\dagger=W_j\Sigma_j V_j^\dagger$ yields a unitary $V_j^{\mathrm{inv}}$ whose all-zero auxiliary block $Z_j$ satisfies
\begin{equation}
 Z_j=W_j q(\Sigma_j)V_j^\dagger,\qquad
 \left\|Z_j-\frac{a}{4}S_j^{-1}\right\|\le\epsilon_{\mathrm{inv}},\qquad
 \frac{a}{4}S_j^{-1}=\frac{d_j}{4}(z_j I-X)^{-1},
 \label{eq:SM-Zj-def}
\end{equation}
using
\begin{equation}
 \mathcal{O}\!\left(d_j^{-1}\log\frac{1}{\epsilon_{\mathrm{inv}}}\right)
 \label{eq:SM-ntfrac-inversion}
\end{equation}
original matrix queries.

Now fix a classically computed common scale $C$ dominating both the continuous norm bound and twice the uniform upper bound on $\sum_j 4|a_j|/d_j$. Set $p_j=4|a_j|/(d_j C)$ (so $\sum_j p_j\le 1/2<1$), and let unitary $P$ prepare on the node register from $\ket{0}$ the state
\begin{equation}
 P\ket{0}=\sum_j \sqrt{\frac{4|a_j|}{d_j C}}\,\ket{j}+\sqrt{1-\sum_j \frac{4|a_j|}{d_j C}}\,\ket{\mathrm{pad}}.
 \label{eq:SM-ntfrac-prepare}
\end{equation}
Applying $e^{\ii\arg a_j}V_j^{\mathrm{inv}}$ conditioned on $\ket{j}$ (and a zero-signal block conditioned on $\ket{\mathrm{pad}}$), then uncomputing $P$, yields the block $Z_{\mathrm{sum}}$ on the system register:
\begin{align}
 Z_{\mathrm{sum}}&=\sum_j p_j e^{\ii\arg a_j}Z_j,\\[4pt]
 \left\|Z_{\mathrm{sum}}-\frac{1}{C}\sum_j a_j(z_j I-X)^{-1}\right\|
 &\le\sum_j p_j\left\|Z_j-\frac{d_j}{4}(z_j I-X)^{-1}\right\|
 \le\left(\sum_j p_j\right)\epsilon_{\mathrm{inv}}
 \le\epsilon_{\mathrm{inv}}.
 \label{eq:SM-Zsum-err}
\end{align}
All nodes share the same matrix oracle $U_A,U_A^\dagger$ coherently in superposition, so one call to the combined block costs only the largest inversion degree in Eq.~\eqref{eq:SM-ntfrac-inversion}. For the rounded half-disk, $d_j=\eta$, $C=\mathcal{O}(e^{c_\alpha t\alpha_A^{1/\alpha}})$, and $k=\mathcal{O}(\log(\max\{1,t\alpha_A^{1/\alpha}\}/\epsilon_{\mathrm{BE}}))$ nodes per panel suffice. Setting $\epsilon_{\mathrm{inv}}=\epsilon_{\mathrm{BE}}/4$, quadrature error at most $C\epsilon_{\mathrm{BE}}/4$, and gate-synthesis error at most $\epsilon_{\mathrm{BE}}/4$, the synthesized circuit block $\widetilde{V}_{00}$ satisfies
\begin{equation}
 \left\|\widetilde{V}_{00}-\frac{E_\alpha(-t^\alpha A)}{C}\right\|
 \le\underbrace{\|\widetilde{V}_{00}-Z_{\mathrm{sum}}\|}_{\text{gate synthesis}}
 +\underbrace{\epsilon_{\mathrm{inv}}}_{\text{normalized inverses}}
 +\underbrace{\frac{1}{C}\left\|\sum_j a_j R_X(z_j)-f_t(X)\right\|}_{\text{quadrature}}
 \le\epsilon_{\mathrm{BE}},
 \label{eq:SM-3term}
\end{equation}
using $\mathcal{O}(t\alpha_A^{1/\alpha}\log(1/\epsilon_{\mathrm{BE}}))$ matrix queries (for $t\alpha_A^{1/\alpha}\ge 1$). This proves Theorem~2(i).

\paragraph{6. Classical finite scalar tables and gate synthesis.}
Gauss nodes and weights follow by root isolation and recurrence for Legendre polynomials. On the contour panels, the absolute term sum of the Mittag-Leffler series is $\mathcal{O}(\exp[K_\alpha t\alpha_A^{1/\alpha}])$, and the gamma-ratio estimate yields a $2^{-b}$ tail in $\mathcal{O}(t\alpha_A^{1/\alpha}+b)$ terms. By the resolvent identity $R_X(z_j')-R_X(z_j)=(z_j-z_j')R_X(z_j')R_X(z_j)$, rounding a node shifts its resolvent by at most $\mathcal{O}((\min_j d_j)^{-2}|z_j'-z_j|)$. Hence certified values of all normalized coefficients and node parameters require only polynomial bit cost for a fixed efficiently computable order; loading the coefficients via binary-tree rotations and budgeting coefficient and synthesis errors to fixed fractions of $\epsilon_{\mathrm{BE}}$ gives additional gate costs polynomial in the node count, inverse degree, and working precision~\cite{Gilyen2019,Haah2019}.

\subsection{\texorpdfstring{Strict stable sector ($1<\alpha<2$), positive real axis, and certified sector above order two ($\alpha>2$)}{Strict stable sector, positive real axis, and certified sector above order two}}
\label{sec:SM-high-sector}

\paragraph{1. Strict stable sector ($1<\alpha<2$, proof of Theorem~\ref{thm:higher}(ii)).}
For $1<\alpha<2$, the sector asymptotic expansion and compactness of closed disks give algebraic decay outside the growing Mittag-Leffler sector: for any $0<\sigma<\pi(1-\alpha/2)$, there exists a constant $M_{\alpha,\sigma}>0$ such that
\begin{equation}
 |E_\alpha(w)|\le\frac{M_{\alpha,\sigma}}{1+|w|},
 \qquad
 |\arg w|\ge\frac{\alpha\pi}{2}+\sigma.
 \label{eq:SM-ntfrac-stable}
\end{equation}
Fix $0\le\theta<\theta_c=\pi(1-\alpha/2)$ and assume $-(\tan\theta)L\preceq H\preceq(\tan\theta)L$, $L\succeq 0$. For every unit vector $v$, $\Rea(v^\dagger Av)=v^\dagger Lv\ge 0$ and $|\Ima(v^\dagger Av)|=|v^\dagger Hv|\le(\tan\theta)v^\dagger Lv$, so
\begin{equation}
 W(X)\subseteq\big\{re^{\ii\phi}:0\le r\le 1,\ |\phi|\le\theta\big\}.
 \label{eq:SM-sector-WX}
\end{equation}
For $t>0$, set $\theta'=(\theta+\theta_c)/2$ and $\Delta=\theta'-\theta>0$, and choose an inner radius $r_0$ satisfying
\begin{equation}
 \frac{1}{2}\min\!\left\{1,\,(t^\alpha\alpha_A)^{-1}\right\}
 \le r_0
 \le\min\!\left\{1,\,(t^\alpha\alpha_A)^{-1}\right\}.
 \label{eq:SM-r0-def}
\end{equation}
Construct the positively oriented contour [Fig.~1(b) of the main text] from four pieces:
\begin{itemize}
\item the outer circular arc $z=2e^{\ii\phi}$ from $\phi=-\theta'$ to $\phi=\theta'$, at distance at least $1$ from $W(X)$;
\item the upper ray $z=re^{\ii\theta'}$ from $r=2$ down to $r=r_0$, at distance at least $r\sin\Delta$ from the enclosing sector;
\item the long inner arc $z=r_0 e^{\ii\phi}$ from $\phi=\theta'$ to $\phi=2\pi-\theta'$ through the left half-plane, at distance at least $r_0\sin\Delta$ from the enclosing sector (beyond angle $\theta+\pi/2$, the closest point of the cone is the origin at distance $r_0\ge r_0\sin\Delta$);
\item the lower ray $z=re^{-\ii\theta'}$ from $r=r_0$ back up to $r=2$, at distance at least $r\sin\Delta$ from the enclosing sector.
\end{itemize}
Crucially, this contour encloses the origin as well as the entire promised numerical range $W(X)$, covering singular matrices without restriction.

On the two rays and the outer arc, $|\arg(-z)|=\pi-|\phi|\ge\pi-\theta'=\alpha\pi/2+\Delta$, so Eq.~\eqref{eq:SM-ntfrac-stable} bounds $|f_t(z)|\le M_{\alpha,\Delta}/(1+t^\alpha\alpha_A|z|)$. On the inner arc, $t^\alpha\alpha_A r_0\le 1$ gives $|f_t(z)|\le E_\alpha(1)$. Therefore, the weighted mass $|f_t(z)|/\dist(z,W(X))$ integrated along the two rays is bounded uniformly in $t$ by a constant multiple of
\begin{align}
 \int_{r_0}^2 \frac{dr}{r(1+t^\alpha\alpha_A r)}
 &=\int_{r_0}^2 \left(\frac{1}{r}-\frac{t^\alpha\alpha_A}{1+t^\alpha\alpha_A r}\right)dr\nonumber\\
 &=\left[\log\frac{r}{1+t^\alpha\alpha_A r}\right]_{r_0}^2\nonumber\\
 &=\log\frac{2(r_0^{-1}+t^\alpha\alpha_A)}{1+2t^\alpha\alpha_A}\nonumber\\
 &\le\log 4\qquad (\text{for }r_0=\min\{1,(t^\alpha\alpha_A)^{-1}\};\ \text{or }\le\log 6\text{ in Eq.~\eqref{eq:SM-r0-def}}).
 \label{eq:SM-ntfrac-rays}
\end{align}
The inner arc has length $\mathcal{O}(r_0)$ and inverse norm $\mathcal{O}(1/r_0)$, and the outer arc has bounded length and bounded inverse norm. Cauchy's integral formula therefore gives a time-uniform operator norm bound $\|f_t(X)\|=\mathcal{O}(1)$; since $X=0$ gives $\|f_t(0)\|=1$, we obtain $C_\star=\Theta(1)$.

To discretize the contour, panelize the two rays geometrically into $\mathcal{O}(\log(2+t^\alpha\alpha_A))$ panels of length $\ell$ at most a small fixed multiple of the local radius $r$ times $\sin\Delta$, and divide the two arcs into panels of fixed small angular width. A fixed Bernstein ellipse around each ray panel stays at radius comparable to its smaller endpoint $r$, at distance $\Omega(r)$ from $W(X)$, and retains stability margin at least $\Delta/2$. With $k$ positive Gauss nodes per panel, the operator error on a ray panel of length $\ell$ is $\mathcal{O}(\ell\varrho^{-2k}/[r(1+t^\alpha\alpha_A r)])$, whose prefactors sum to $\mathcal{O}(1)$ by Eq.~\eqref{eq:SM-ntfrac-rays} and bounded adjacent radius ratios. Parameterizing the two arcs by angle (including the analytic Jacobian $\mathcal{O}(r_0)$ on the inner arc and $\mathcal{O}(1)$ on the outer arc) likewise yields total arc quadrature error $\mathcal{O}(\varrho^{-2k})$. Hence $k=\mathcal{O}(\log(1/\epsilon_{\mathrm{BE}}))$ nodes per panel suffice.

Choose $d_j=1$ on the outer arc, $d_j=r_0\sin\Delta$ on the inner arc, and on each ray group radii dyadically, setting $d_j$ equal to the lower radius of the dyadic group times $\sin\Delta$ (losing at most a factor of $2$ in inverse scale). The positive upper sums on the rays and arcs yield $\sum_j 4|a_j|/d_j=\mathcal{O}(1)$, allowing a fixed constant scale $C=\mathcal{O}(1)$ dominating twice this mass and the continuous bound. Applying Eq.~\eqref{eq:SM-ntfrac-prepare} with $p_j=4|a_j|/(d_j C)$, setting $\epsilon_{\mathrm{inv}}$ to a small constant multiple of $\epsilon_{\mathrm{BE}}$, and assigning one controlled QSVT phase schedule per radius group (padding shorter schedules with controlled identities), the total matrix-query cost is set by the smallest distance $d_{\min}=r_0\sin\Delta$ in Eq.~\eqref{eq:SM-ntfrac-inversion}:
\begin{equation}
 \mathcal{O}\!\left(t^\alpha\alpha_A\log\frac{1}{\epsilon_{\mathrm{BE}}}\right)\qquad (t^\alpha\alpha_A\ge 1),
 \label{eq:SM-ntfrac-sectorquery}
\end{equation}
where the constants depend on $\alpha$ and the angular margin $\theta_c-\theta$. This proves Theorem~2(ii).

\paragraph{2. The positive real axis ($\alpha\ge 2$).}
At $\alpha=2$ and $0\preceq X\preceq I$, spectral calculus gives $E_2(-t^2 A)=\cos(t\sqrt{A})$ and $\|\cos(t\sqrt{A})\|\le 1$, attained by $X=0$, so the positive semidefinite class has exact benchmark $C_\star=1$.

For any fixed $\alpha>2$, examine $E_\alpha(-s^\alpha)$ ($s>0$) via the roots-of-unity filter Eq.~\eqref{eq:SM-accall-filter} ($m=\lceil\alpha/2\rceil$, $\beta=\alpha/m\in(1,2]$). The two $m$th roots of $-s^\alpha$ with smallest absolute argument have arguments $\pm\pi/m$, which satisfy $\pi/m<\beta\pi/2$ (since $\alpha>2$). Their leading exponential terms are complex conjugates with real exponent $s\cos(\pi/\alpha)>0$ and phases $e^{\pm\ii s\sin(\pi/\alpha)}$, while every remaining root (and every remaining exponential in the hyperbolic cosines when $\beta=2$) has a strictly smaller real exponent. Summing the leading conjugate pair yields, for some $\sigma_\alpha>0$ as $s\to\infty$,
\begin{equation}
 E_\alpha(-s^\alpha)
 =e^{s\cos(\pi/\alpha)}\left[\frac{2}{\alpha}\cos\!\left(s\sin\frac{\pi}{\alpha}\right)+\mathcal{O}\big(e^{-\sigma_\alpha s}\big)\right].
 \label{eq:SM-accall-real-axis}
\end{equation}
At the sequence $s_n=2\pi n/\sin(\pi/\alpha)$ ($n\in\mathbb{N}$), the cosine equals $+1$ and the two leading branches add in phase. For every sufficiently large $t\alpha_A^{1/\alpha}$, choose the largest $s_n\le t\alpha_A^{1/\alpha}$ (so $0\le t\alpha_A^{1/\alpha}-s_n<2\pi/\sin(\pi/\alpha)=\mathcal{O}(1)$) and take the admissible positive contraction $X=(s_n/(t\alpha_A^{1/\alpha}))^\alpha I$. Then $E_\alpha(-t^\alpha\alpha_A X)=E_\alpha(-s_n^\alpha)I$, giving the lower bound matching Eq.~\eqref{eq:SM-accall-envelope}:
\begin{equation}
 \sup_{0\preceq X\preceq I}\|E_\alpha(-t^\alpha\alpha_A X)\|
 =\Theta\!\left(e^{t\alpha_A^{1/\alpha}\cos(\pi/\alpha)}\right)\qquad (\alpha>2),
 \label{eq:SM-accall-psdbenchmark}
\end{equation}
with $X=0$ providing the lower bound $1$ on bounded times.

\paragraph{3. A sector and a norm certificate above second order ($\alpha>2$, proof of Theorem~\ref{thm:higher}(iii)).}
Fix $\alpha>2$, $0\le\theta\le\pi/2$, and $0<\rho\le 1$. Assume $\|X\|\le\rho$ and $W(X/\rho)\subseteq K_\theta$, where
\begin{equation}
 K_\theta=\big\{re^{\ii\phi}:0\le r\le 1,\ |\phi|\le\theta\big\}.
 \label{eq:SM-Ktheta}
\end{equation}
Set $c_\theta=\cos((\pi-\theta)/\alpha)>0$. On $z=re^{\ii\phi}\in K_\theta$, Eq.~\eqref{eq:SM-accall-envelope} bounds $|E_\alpha(-t^\alpha\rho\alpha_A z)|\le K_\alpha e^{t(\rho\alpha_A)^{1/\alpha}g(z)}$ with
\begin{equation}
 g(re^{\ii\phi})=r^{1/\alpha}\cos\!\left(\frac{\pi-|\phi|}{\alpha}\right)\le c_\theta.
 \label{eq:SM-g-Ktheta}
\end{equation}
By the Crouzeix--Palencia inequality~\cite{Crouzeix2017} (or Crouzeix's sharp bound~\cite{LoristSchwenninger2026}), $\|E_\alpha(-t^\alpha A)\|=\mathcal{O}(e^{c_\theta t(\rho\alpha_A)^{1/\alpha}})$. Conversely, for $\theta>0$ the boundary scalar $X=\rho e^{\ii\theta}I$ has a unique dominant branch attaining real exponent $c_\theta t(\rho\alpha_A)^{1/\alpha}$, and for $\theta=0$ Eq.~\eqref{eq:SM-accall-psdbenchmark} with $\rho\alpha_A$ gives the same lower bound, proving
\begin{equation}
 C_\star=\Theta\!\left(\exp\!\left[t(\rho\alpha_A)^{1/\alpha}\cos\frac{\pi-\theta}{\alpha}\right]\right).
 \label{eq:SM-higher-sector-scale}
\end{equation}

For the NTOBE circuit, let $\Gamma$ be the counterclockwise curve at uniform outward distance $\eta=\kappa_{\alpha,\theta}/\max\{1,t(\rho\alpha_A)^{1/\alpha}\}$ from $K_\theta$ [Fig.~1(c) of the main text], composed of offset sides and circular arcs (a stadium when $\theta=0$). At the outer corner(s) $r=1,|\phi|=\theta$, the radial and one-sided angular derivatives of $g$ are both strictly positive:
\begin{equation}
 \left.\frac{\partial g}{\partial r}\right|_{(1,\theta)}=\frac{c_\theta}{\alpha}>0,
 \qquad
 \left.\frac{\partial g}{\partial|\phi|}\right|_{(1,\theta)}=\frac{1}{\alpha}\sin\!\left(\frac{\pi-\theta}{\alpha}\right)>0.
 \label{eq:SM-corner-derivs}
\end{equation}
Near the outer corners, $g$ is Lipschitz, so offsetting by $\eta$ raises $g$ by at most $\mathcal{O}(\eta)$, while moving away along the offset boundary reduces $g$ at least linearly with arclength; the corner arcs have length $\mathcal{O}(\eta)$ and the remaining boundary (including near the origin) stays strictly below $c_\theta$. Integrating or summing with positive Gauss weights on panels of length $\le a\eta$ ($k=\mathcal{O}(\log(\max\{1,t(\rho\alpha_A)^{1/\alpha}\}/\epsilon_{\mathrm{BE}}))$ nodes per panel) therefore yields
\begin{equation}
 \int_\Gamma |E_\alpha(-t^\alpha\rho\alpha_A z)|\,|dz|
 =\mathcal{O}\!\left(\frac{e^{c_\theta t(\rho\alpha_A)^{1/\alpha}}}{\max\{1,t(\rho\alpha_A)^{1/\alpha}\}}\right).
 \label{eq:SM-higher-sector-mass}
\end{equation}
To express the Cauchy integral directly in terms of the supplied oracle $U_A$ for $X$, substitute $(zI-X/\rho)^{-1}=\rho(\rho zI-X)^{-1}$:
\begin{equation}
 E_\alpha(-t^\alpha A)
 =\frac{1}{2\pi\ii}\oint_\Gamma E_\alpha(-t^\alpha\rho\alpha_A z)\,\rho(\rho zI-X)^{-1}\,dz.
 \label{eq:SM-rho-sub}
\end{equation}
For every node $z_j\in\Gamma$, $\dist(\rho z_j,W(X))=\rho\,\dist(z_j,W(X/\rho))\ge\rho\eta$, so the normalized shifted signal $(\rho z_j I-X)/4$ has singular values bounded below by $\rho\eta/4$ and inverse encoding scale $4/(\rho\eta)$. Because the change of variables in Eq.~\eqref{eq:SM-rho-sub} multiplies each Cauchy coefficient by $\rho$, the factors of $\rho$ cancel in the LCU weight sum:
\[
 \sum_j \frac{4|\rho a_j|}{\rho\eta}
 =\sum_j \frac{4|a_j|}{\eta}
 =\mathcal{O}\!\left(e^{c_\theta t(\rho\alpha_A)^{1/\alpha}}\right),
\]
achieving $C=\Theta(C_\star)$ with no inverse power of $\rho$ in the normalization! Meanwhile, the gap $\rho\eta/4$ enters Eq.~\eqref{eq:SM-ntfrac-inversion} directly, giving matrix-query cost
\begin{equation}
 \mathcal{O}\!\left(\frac{t(\rho\alpha_A)^{1/\alpha}}{\rho}\log\frac{1}{\epsilon_{\mathrm{BE}}}\right)\qquad \big(t(\rho\alpha_A)^{1/\alpha}\ge 1\big),
 \label{eq:SM-higher-sector-query}
\end{equation}
and proving Theorem~2(iii).

\subsection{\texorpdfstring{Distinguishing two input oracles: proof of the time-query lower bounds (Theorem~\ref{thm:higher}(iv))}{Distinguishing two input oracles: proof of the time-query lower bounds}}
\label{sec:SM-high-lower}

Consider any quantum circuit using $q$ queries to a unitary oracle $U\in\{U_0,U_1\}$ (including adjoints and controlled calls), represented as a product of $q$ oracle calls separated by fixed oracle-independent unitaries. Replacing $U_0$ by $U_1$ one call at a time changes the output pure state by at most $\|U_0-U_1\|$ per step. By telescoping, the resulting pure states $\psi_0,\psi_1$ obey
\begin{equation}
 \sqrt{1-|\langle\psi_0|\psi_1\rangle|^2}
 \le\|\psi_0-\psi_1\|
 \le q\,\|U_0-U_1\|.
 \label{eq:SM-hybrid-pure}
\end{equation}
In both tests below we fix the normalized input vector $b=(\ket{0}+\ket{1})/\sqrt{2}$. On both test pairs, the exact output norm $\|f_t(X_j)b\|$ is a fixed constant fraction of $C_\star$, so any NTOBE at sufficiently small constant block error prepares each normalized output with constant success probability.

\paragraph{1. Accretive half-disk lower bound ($\Omega(t\alpha_A^{1/\alpha})$ for fixed $\alpha>1$).}
Fix a constant $h>0$ and define the two $2\times 2$ diagonal matrices
\begin{equation}
 X_0=\operatorname{diag}(\ii,\,\ii),\qquad
 X_1=\operatorname{diag}\!\left(\ii,\,\ii e^{-\ii h/(t\alpha_A^{1/\alpha})}\right).
 \label{eq:SM-ntlower-accretivepair}
\end{equation}
For all sufficiently large $t\alpha_A^{1/\alpha}$, $\Rea(\ii e^{-\ii h/(t\alpha_A^{1/\alpha})})=\sin(h/(t\alpha_A^{1/\alpha}))>0$, so both $X_0$ and $X_1$ are accretive unitary contractions. Taking $U_j=X_j$ (tensored with the identity on any prescribed ancilla qubits) gives exact input block-encodings whose operator distance is
\begin{equation}
 \|U_0-U_1\|
 =\left|1-e^{-\ii h/(t\alpha_A^{1/\alpha})}\right|
 =2\left|\sin\!\left(\frac{h}{2t\alpha_A^{1/\alpha}}\right)\right|
 \le\frac{h}{t\alpha_A^{1/\alpha}}.
 \label{eq:SM-accretive-Udiff}
\end{equation}
Put $x=f_t(\ii)$ and $y=f_t(\ii e^{-\ii h/(t\alpha_A^{1/\alpha})})$. By Eq.~\eqref{eq:SM-accall-leading}, the reference and perturbed eigenvalues have real growth exponents
\[
 t\alpha_A^{1/\alpha}\cos\!\left(\frac{\pi}{2\alpha}\right)
 \qquad\text{and}\qquad
 t\alpha_A^{1/\alpha}\cos\!\left(\frac{\pi}{2\alpha}+\frac{h}{\alpha\,t\alpha_A^{1/\alpha}}\right).
\]
Expanding the second cosine to first order in $1/(t\alpha_A^{1/\alpha})$ gives their difference:
\begin{equation}
 t\alpha_A^{1/\alpha}\left[\cos\!\left(\frac{\pi}{2\alpha}+\frac{h}{\alpha\,t\alpha_A^{1/\alpha}}\right)-\cos\!\left(\frac{\pi}{2\alpha}\right)\right]
 \xrightarrow{\ t\alpha_A^{1/\alpha}\to\infty\ }
 -\frac{h}{\alpha}\sin\!\left(\frac{\pi}{2\alpha}\right)<0.
\end{equation}
Hence $|y/x|\to\exp[-(h/\alpha)\sin(\pi/(2\alpha))]<1$. Up to global phases, the two normalized output vectors on $b=(\ket{0}+\ket{1})/\sqrt{2}$ and their trace distance are
\begin{equation}
 \frac{1}{\sqrt{2}}\begin{pmatrix}1\\ 1\end{pmatrix},\qquad
 \frac{1}{\sqrt{1+|y/x|^2}}\begin{pmatrix}1\\ y/x\end{pmatrix},\qquad
 \sqrt{1-|\langle\psi_0|\psi_1\rangle|^2}
 =\frac{|1-y/x|}{\sqrt{2(1+|y/x|^2)}}.
 \label{eq:SM-accretive-trdist}
\end{equation}
Because the limiting trace distance is bounded strictly away from zero while $\|U_0-U_1\|\le h/(t\alpha_A^{1/\alpha})$, Eq.~\eqref{eq:SM-hybrid-pure} forces $q=\Omega(t\alpha_A^{1/\alpha})$.

\paragraph{2. Strict stable-sector lower bound ($\Omega(t^\alpha\alpha_A)$ for fixed $1<\alpha<2$).}
Because $E_\alpha(-x)=1-x/\Gamma(1+\alpha)+\mathcal{O}(x^2)$ near $x=0$, fix a small constant $x_\alpha>0$ such that $\lambda=E_\alpha(-x_\alpha)\in(0,1)$. Set $d=x_\alpha/(t^\alpha\alpha_A)$ and take
\begin{equation}
 X_0=\operatorname{diag}(0,\,0),\qquad
 X_1=\operatorname{diag}(0,\,d).
 \label{eq:SM-ntlower-sectorpair}
\end{equation}
For all sufficiently large $t\alpha_A^{1/\alpha}$, both $X_0$ and $X_1$ are positive contractions ($0\preceq X_j\preceq I$), satisfying every fixed strict-sector promise in Theorem~2(ii) (including $\theta=0$). Because a valid algorithm must succeed for every admissible unitary dilation of $X_j$, embed each $2\times 2$ Hermitian $X\in\{X_0,X_1\}$ into the $1$-ancilla unitary
\begin{equation}
 U(X)=\begin{pmatrix}
  X & (I-X^2)^{1/2}\\
  (I-X^2)^{1/2} & -X
 \end{pmatrix},
 \label{eq:SM-ntlower-dilation}
\end{equation}
where each displayed block is $2\times 2$ (and any additional prescribed ancillas carry the identity). Direct block multiplication confirms $U(X)^\dagger U(X)=I_4$ (since $X$ commutes with $\sqrt{I-X^2}$) and $(\bra{0}\otimes I_2)U(X)(\ket{0}\otimes I_2)=X$. The two oracles agree identically on the first system eigenvector $\ket{0}$; on the second system eigenvector $\ket{1}$, their difference acts on the $2$-dimensional ancilla space as a symmetric $2\times 2$ block, giving
\begin{align}
 \|U(X_1)-U(X_0)\|
 &=\left\|\begin{pmatrix}
  d & \sqrt{1-d^2}-1\\
  \sqrt{1-d^2}-1 & -d
 \end{pmatrix}\right\|\nonumber\\
 &=\sqrt{d^2+\big(1-\sqrt{1-d^2}\big)^2}\nonumber\\
 &\le\sqrt{2}\,d=\frac{\sqrt{2}\,x_\alpha}{t^\alpha\alpha_A}.
 \label{eq:SM-sector-Udiff}
\end{align}
Meanwhile, on $b=(\ket{0}+\ket{1})/\sqrt{2}$, the exact output directions are $(1,1)$ and $(1,\lambda)$, whose trace distance is $(1-\lambda)/\sqrt{2(1+\lambda^2)}>0$. (Appending a third coordinate with eigenvalue $1$ outside $\operatorname{supp}(b)$ also saturates $\|X_0\|=\|X_1\|=1$.) Equation~\eqref{eq:SM-hybrid-pure} therefore proves $q=\Omega(t^\alpha\alpha_A)$ for both direct state preparation and NTOBEs at sufficiently small fixed block error.

\subsection{Integer clock circuits, rational orders, quadratic wave sampling, and all-order real-node residues}
\label{sec:SM-high-clock}

\paragraph{1. Integer-order clock circuits ($\alpha=m\ge 2$).}

\begin{theorem}[Integer clock]\label{thm:SM-integer}
At each fixed integer order $m\ge 2$, an $m$-state clock circuit attains the accretive benchmark $C_\star=\Theta(\exp[t\alpha_A^{1/m}\cos(\pi/(2m))])$ within a constant factor using $\mathcal{O}(t\alpha_A^{1/m}\log(1/\epsilon_{\mathrm{BE}}))$ matrix queries. The state-preparation query bound of Theorem~2(i) also applies to this circuit at $\alpha=m$.
\end{theorem}

\begin{proof}
Take integer order $\alpha=m\ge 2$ with block-encoded input $X=A/\alpha_A$, and introduce an $m$-dimensional clock register with basis $\ket{0},\dots,\ket{m-1}$. Define the backward-shift clock generator
\begin{equation}
 C_m=\sum_{j=0}^{m-2}\ket{j}\bra{j+1}\otimes I-\ket{m-1}\bra{0}\otimes X.
 \label{eq:SM-clock-integer-generator}
\end{equation}
Writing a clock-system vector as a column of $m$ system vectors, the generators for $m=2$ and $m=3$ read
\begin{equation}
 C_2=\begin{pmatrix}0 & I\\ -X & 0\end{pmatrix},\qquad
 C_3=\begin{pmatrix}0 & I & 0\\ 0 & 0 & I\\ -X & 0 & 0\end{pmatrix},\qquad
 C_3\begin{pmatrix}x_0\\ x_1\\ x_2\end{pmatrix}
 =\begin{pmatrix}x_1\\ x_2\\ -Xx_0\end{pmatrix}.
 \label{eq:SM-clock-23}
\end{equation}
For any power $k=am+r$ with $a=\lfloor k/m\rfloor$ and $0\le r<m$, a path of $k$ backward steps starting in clock state $j$ crosses the marked wraparound edge $0\mapsto m-1$ exactly $a+\mathbf{1}_{\{j<r\}}$ times. Hence $C_m^k$ uses at most $\lceil k/m\rceil$ controlled calls to $U_A$, shared across eligible clock labels, and its $(0,0)$ clock block is
\begin{equation}
 [C_m^k]_{00}=
 \begin{cases}
  (-X)^{\lfloor k/m\rfloor}, & r=0,\\
  0, & r>0.
 \end{cases}
 \label{eq:SM-clock-power-00}
\end{equation}
In particular, one complete turn yields $C_m^m=-I_m\otimes X$, so only powers divisible by $m$ contribute to the $(0,0)$ block of the matrix exponential:
\begin{align}
 \big[e^{t\alpha_A^{1/m}C_m}\big]_{00}
 &=\sum_{n=0}^\infty \frac{(t\alpha_A^{1/m})^{mn}}{(mn)!}[C_m^{mn}]_{00}\nonumber\\
 &=\sum_{n=0}^\infty \frac{(-t^m\alpha_A X)^n}{(mn)!}\nonumber\\
 &=E_m(-t^m A).
 \label{eq:SM-clock-integer-response}
\end{align}
To block-encode $C_m$ at scale $1$, apply one controlled call to $U_A$ together with a sign flip on clock state $\ket{0}$ to encode $\operatorname{diag}(-X,I,\dots,I)$, followed by a cyclic shift on the clock register (assigning a zero signal via a validity bit to any unused binary clock states).

Next, put $\theta=\pi/(2m)$ and $c_m=\cos\theta$. We prove the matrix inequality $2c_m I-C_m-C_m^\dagger\succeq 0$ from the accretive contraction promises $X^\dagger X\preceq I$ and $X+X^\dagger\succeq 0$:
\begin{itemize}
\item For $m=2$ ($\theta=\pi/4$, $2c_2=\sqrt{2}$), we have directly
\begin{align}
 2c_2 I-C_2-C_2^\dagger
 &=\begin{pmatrix}\sqrt{2}\,I & X^\dagger-I\\ X-I & \sqrt{2}\,I\end{pmatrix},\\[4pt]
 (X-I)^\dagger(X-I)
 &=I+X^\dagger X-(X+X^\dagger)\preceq 2I.
 \label{eq:SM-clock-m2}
\end{align}
Taking the Schur complement of the lower-right block $\sqrt{2}\,I\succ 0$ gives $\sqrt{2}\,I-\frac{1}{\sqrt{2}}(X-I)^\dagger(X-I)\succeq 0$, proving positivity.

\item For $m\ge 3$, set $n=m-2$ and eliminate the $n$ interior clock sites $\{1,\dots,m-2\}$ via a Schur complement. Their scalar $n\times n$ tridiagonal block $J_n$ has diagonal entries $2c_m=2\cos\theta$ and adjacent off-diagonal entries $-1$. Its eigenvalues $2\cos\theta-2\cos(\pi\ell/(n+1))$ ($1\le\ell\le n$) are strictly positive because $\theta=\frac{\pi}{2m}<\frac{\pi}{m-1}=\frac{\pi}{n+1}$, so $J_n\succ 0$. Expanding $D_j=\det J_j$ along the last row gives $D_0=1$, $D_1=2\cos\theta$, and $D_j=2\cos\theta\,D_{j-1}-D_{j-2}$, whose closed form is
\begin{equation}
 D_j=\det J_j=\frac{\sin\big((j+1)\theta\big)}{\sin\theta}\qquad (j\ge 0).
 \label{eq:SM-Dj}
\end{equation}
By cofactor expansion of the tridiagonal matrix $J_n$, its corner inverse entries are
\begin{equation}
 (J_n^{-1})_{11}=(J_n^{-1})_{nn}=\frac{D_{n-1}}{D_n},\qquad
 (J_n^{-1})_{1n}=(J_n^{-1})_{n1}=\frac{1}{D_n}.
 \label{eq:SM-Jn-inv}
\end{equation}
Eliminating $J_n\otimes I$ from $2c_m I-C_m-C_m^\dagger$ leaves on the endpoint sites $\{0,m-1\}$ the $2\times 2$ block Schur complement
\begin{equation}
 \begin{pmatrix}
  aI & X^\dagger-kI\\
  X-kI & aI
 \end{pmatrix},
 \label{eq:SM-endpoint-schur}
\end{equation}
where, using $n+1=m-1$, $(m-1)\theta=\pi/2-\theta$, $\sin((m-1)\theta)=\cos\theta$, and $\sin(m\theta)=1$:
\begin{align}
 a&=2c_m-\frac{D_{n-1}}{D_n}=\frac{D_{n+1}}{D_n}=\frac{\sin(m\theta)}{\sin((m-1)\theta)}=\sec\theta,\\[4pt]
 k&=\frac{1}{D_n}=\frac{\sin\theta}{\sin((m-1)\theta)}=\tan\theta.
 \label{eq:SM-a-k-trig}
\end{align}
Using $X^\dagger X\preceq I$, $X+X^\dagger\succeq 0$, and $k>0$, we obtain
\begin{align}
 (X-kI)^\dagger(X-kI)
 &=X^\dagger X-k(X+X^\dagger)+k^2 I\nonumber\\
 &\preceq (1+k^2)I\nonumber\\
 &=(1+\tan^2\theta)I
 =\sec^2\theta\,I
 =a^2 I.
 \label{eq:SM-endpoint-ineq}
\end{align}
Taking the Schur complement of the lower-right block $aI\succ 0$ in Eq.~\eqref{eq:SM-endpoint-schur} proves $2c_m I-C_m-C_m^\dagger\succeq 0$.
\end{itemize}

For $v_s=e^{sC_m}v$ ($s\ge 0$), differentiating $e^{-2c_m s}\|v_s\|^2$ yields
\begin{align}
 \frac{d}{ds}\!\left(e^{-2c_m s}\|v_s\|^2\right)
 &=e^{-2c_m s}\big\langle v_s,(C_m+C_m^\dagger-2c_m I)v_s\big\rangle\le 0.
 \label{eq:SM-clock-decay}
\end{align}
Setting $s=t\alpha_A^{1/m}$ gives $\|E_m(-t^m A)\|\le\|e^{t\alpha_A^{1/m}C_m}\|\le e^{c_m t\alpha_A^{1/m}}$. For the reverse bound, $X=\ii I$ gives by Eq.~\eqref{eq:SM-accall-filter}
\begin{equation}
 E_m(-\ii t^m\alpha_A)=\frac{1}{m}\sum_{j=0}^{m-1}\exp\!\left(t\alpha_A^{1/m}e^{\ii(2\pi j-\pi/2)/m}\right)
 \sim\frac{e^{c_m t\alpha_A^{1/m}}}{m},
 \label{eq:SM-clock-lower}
\end{equation}
since the $j=0$ term has strictly largest real exponent, while $X=0$ gives $1$ on bounded times. Thus $C_\star=\Theta(e^{c_m t\alpha_A^{1/m}})$.

Finally, the shifted generator $c_m I-C_m$ is accretive ($2c_m I-C_m-C_m^\dagger\succeq 0$) and is block-encoded at scale $1+c_m\le 2$ by a two-term LCU using a constant number of calls to $U_A$. Applying time-independent LCHS~\cite{LowSomma2025} encodes $e^{-t\alpha_A^{1/m}(c_m I-C_m)}/\kappa$ at a fixed common scale $\kappa\ge 1$ to normalized error $\epsilon_{\mathrm{BE}}$ in $\mathcal{O}(t\alpha_A^{1/m}\log(1/\epsilon_{\mathrm{BE}}))$ queries to $U_A$. Compressing onto the zero clock state $\ket{0_{\mathrm{c}}}$ returns
\begin{equation}
 (\bra{0_{\mathrm{c}}}\otimes I)\frac{e^{-t\alpha_A^{1/m}(c_m I-C_m)}}{\kappa}(\ket{0_{\mathrm{c}}}\otimes I)
 =\frac{E_m(-t^m A)}{\kappa\,e^{c_m t\alpha_A^{1/m}}}
 \label{eq:SM-clock-final}
\end{equation}
up to normalized block error $\epsilon_{\mathrm{BE}}$, leaving the system register free. The extra clock operations use $\poly(\log m)$ gates per query, and all kernel coefficients, controlled simulations, and rotation syntheses inherit the polynomial classical and gate costs of LCHS at time $t\alpha_A^{1/m}$ and precision $\epsilon_{\mathrm{BE}}$.
\end{proof}

\paragraph{2. Rational orders $\alpha=p/q>1$: $E_p((-t^\alpha A)^q)$ clock compression and loss of cancellation.}
Let $\alpha=p/q$ with coprime positive integers $p,q\ge 2$, and set $Z=-t^\alpha A=-t^{p/q}\alpha_A X$. Let $S\ket{j}=\ket{j-1\bmod p}$ be the backward shift on the $p$-state clock of Eq.~\eqref{eq:SM-clock-integer-generator}, and write $q=ap+r$ with $0\le r<p$. Advancing $q$ clock steps at once crosses the marked edge $a$ times from starting sites $j\ge r$ and $a+1$ times from starting sites $j<r$, giving
\begin{equation}
 C_p^q=(S^q\otimes I)\sum_{j=0}^{p-1}\ket{j}\bra{j}\otimes(-X)^{a+\mathbf{1}_{\{j<r\}}}.
 \label{eq:SM-rational-clock-power}
\end{equation}
Multiplying block-encodings with fresh signal ancillas encodes $C_p^q$ at scale $1$ using at most $\lceil q/p\rceil$ controlled calls to $U_A$ per call to $C_p^q$.

In the exponential $e^{t\alpha_A^{1/\alpha}C_p^q}=\sum_{k=0}^\infty \frac{(t\alpha_A^{1/\alpha})^k}{k!}C_p^{qk}$, a $k$-step path returns to clock state $\ket{0}$ if and only if $p\mid qk$. Because $\gcd(p,q)=1$, the returning indices are precisely $k=pn$ ($n\ge 0$), for which $C_p^{qpn}=(C_p^p)^{qn}=(-I_p\otimes X)^{qn}=I_p\otimes(-X)^{qn}$ and $(t\alpha_A^{1/\alpha})^{pn}=t^{pn}\alpha_A^{qn}$. Consequently,
\begin{align}
 \big[e^{t\alpha_A^{1/\alpha}C_p^q}\big]_{00}
 &=\sum_{n=0}^\infty \frac{t^{pn}\alpha_A^{qn}(-X)^{qn}}{(pn)!}\nonumber\\
 &=E_p\!\big(t^p\alpha_A^q(-X)^q\big)\nonumber\\
 &=E_p\!\big((-t^\alpha A)^q\big)=E_p(Z^q)
 \label{eq:SM-rational-clock-compression}
\end{align}
(which reduces at $t=1$ to $E_p((-A)^q)$). Equation~\eqref{eq:SM-rational-clock-compression} extracts the subseries of $E_{p/q}(Z)$ whose powers are divisible by $q$. Grouping all powers $k=qn+j$ by their remainder $j\in\{0,\dots,q-1\}$ modulo $q$ yields the exact residue-class decomposition
\begin{equation}
 E_{p/q}(Z)=\sum_{j=0}^{q-1} Z^j\,E_{p,\,1+pj/q}(Z^q),\qquad
 E_{p,b}(Y)=\sum_{n=0}^\infty \frac{Y^n}{\Gamma(pn+b)}.
 \label{eq:SM-rational-residue-classes}
\end{equation}
However, block-encoding the $q$ summands of Eq.~\eqref{eq:SM-rational-residue-classes} separately and taking their LCU loses exponential cancellation between residue classes. To see this explicitly, choose the accretive contraction
\[
 X=\begin{cases}
  I, & q\text{ even},\\
  e^{\ii\pi/q}I, & q\ge 3\text{ odd}.
 \end{cases}
\]
In both cases $\Rea X\succeq 0$, $\|X\|=1$, and $(-X)^q=I$, so $Z^q=t^p\alpha_A^q I$. Evaluating the $j=0$ summand alone via the $p$th roots of unity gives
\begin{equation}
 E_p(t^p\alpha_A^q)
 =\frac{1}{p}\sum_{j=0}^{p-1}\exp\!\left(t\alpha_A^{1/\alpha}e^{2\pi\ii j/p}\right)
 \sim\frac{e^{t\alpha_A^{1/\alpha}}}{p}
 \qquad (t\alpha_A^{1/\alpha}\to\infty),
 \label{eq:SM-rational-loss}
\end{equation}
where only the $j=0$ term has real exponent $t\alpha_A^{1/\alpha}$. Any separate exact block-encoding of the $j=0$ summand must therefore have scale at least $\Omega(e^{t\alpha_A^{1/\alpha}})$, strictly exceeding the accretive class benchmark $e^{t\alpha_A^{1/\alpha}\cos(\pi/(2\alpha))}$. Thus combining absolute weights before combining the residue classes forfeits the exponential gain captured by our half-disk contour.

\paragraph{3. Separate bounds on Hermitian parts: quadratic wave sampling and subordination ($1<\alpha\le 2$).}
Suppose separate bounds $L\succeq\ell I$ ($\ell\ge 0$) and $\|H\|\le h_{\max}$ ($h_{\max}>0$) are supplied. Define
\begin{equation}
 \gamma=\frac{\sqrt{\ell^2+h_{\max}^2}-\ell}{2},\qquad
 Q(z)=L+zH+\gamma(1+z^2)I.
 \label{eq:SM-wave-Q}
\end{equation}
Direct substitution gives $Q(\ii)=L+\ii H=A$ and $4\gamma(\ell+\gamma)=h_{\max}^2$. For every real sample $x\in\R$, $L+xH\succeq(\ell-|x|h_{\max})I$, so completing the square proves $Q(x)\succeq 0$:
\begin{align}
 Q(x)
 &\succeq\big(\ell-|x|h_{\max}+\gamma+\gamma x^2\big)I\nonumber\\
 &=\gamma\left(|x|-\frac{h_{\max}}{2\gamma}\right)^2 I
 \succeq 0.
 \label{eq:SM-wave-square}
\end{align}
For $1<\alpha\le 2$, put $\nu=\alpha/2\in(1/2,1]$ and define the entire matrix function $F_s(z)=\cos(st^\nu\sqrt{Q(z)})$ via its power series ($s\ge 0$). On the real axis, $Q(x)\succeq 0$ gives $\|F_s(x)\|\le 1$. In the complex plane,
\begin{equation}
 \|Q(z)\|\le\gamma|z|^2+\|H\|\,|z|+\|L+\gamma I\|,
 \qquad
 \|F_s(z)\|\le\exp\!\left(st^\nu\sqrt{\|Q(z)\|}\right),
 \label{eq:SM-wave-type}
\end{equation}
so $F_s(z)$ has exponential type at most $st^\nu\sqrt{\gamma}$ in $z$. Applying Bernstein's inequality for entire functions of exponential type to $\langle u,F_s(z)v\rangle$ for all unit vectors $u,v$ gives $\|F_s(\ii)\|\le e^{st^\nu\sqrt{\gamma}}$. At $\alpha=2$ ($\nu=1,s=1$), this proves $\|\cos(t\sqrt{A})\|\le e^{t\sqrt{\gamma}}$, which is sharp on the scalar $A=(\ell+\ii h_{\max})I$ (since $|\Ima\sqrt{\ell+\ii h_{\max}}|=\sqrt{\gamma}$) whenever $|\ell+\ii h_{\max}|\le\alpha_A$.

For $1<\alpha<2$, integrating against Pollard's positive measure $\mu_\nu$ from Eq.~\eqref{eq:SM-pollard-k} gives
\begin{align}
 \int_0^\infty F_s(\ii)\,\mu_\nu(ds)
 &=\sum_{n=0}^\infty \frac{(-t^{2\nu}A)^n}{(2n)!}\int_0^\infty s^{2n}\,\mu_\nu(ds)
 =\sum_{n=0}^\infty \frac{(-t^\alpha A)^n}{\Gamma(1+\alpha n)}
 =E_\alpha(-t^\alpha A),\\[4pt]
 \int_0^\infty e^{st^\nu\sqrt{\gamma}}\,\mu_\nu(ds)
 &=E_\nu(t^\nu\sqrt{\gamma}).
 \label{eq:SM-wave-sub}
\end{align}
Write $a=t^\nu\sqrt{\gamma}$. Truncate the $\mu_\nu$-clock integral at $R$ so that the weighted tail satisfies $\int_R^\infty e^{as}\mu_\nu(ds)\le e^{-yR}E_\nu(a+y)\le\epsilon_{\mathrm{abs}}$ for some $y>0$ (at $\nu=1$, use the single point $s=1$). Set $h=\pi/[2(aR+3)]$, choose an even integer $p\ge\max\{4,\log_2(4E_\nu(a)/\epsilon_{\mathrm{abs}})\}$, and define
\begin{equation}
 K_s(w)=\frac{\sin[(as+2)w]}{\pi w}\left(\frac{\sin(w/p)}{w/p}\right)^p.
 \label{eq:SM-Ks}
\end{equation}
By convolution with the compactly supported transform of the sinc power, the Fourier transform of $K_s$ equals $1$ on $[-as-1,as+1]$ and vanishes outside $[-as-3,as+3]$. Hence the product $w\mapsto K_s(\ii-w)F_s(w)$ has bandwidth at most $2as+3<2\pi/h$, and Poisson summation yields the exact series
\begin{equation}
 F_s(\ii)=h\sum_{j\in\mathbb{Z}} K_s(\ii-jh)\,F_s(jh).
 \label{eq:SM-poisson-wave}
\end{equation}
Each sampling coefficient is bounded in modulus by
\begin{equation}
 |hK_s(\ii-jh)|
 \le h\,\frac{e^{as+3}}{\pi\sqrt{1+(jh)^2}}\min\!\left\{1,\,\left(\frac{p}{\sqrt{1+(jh)^2}}\right)^p\right\},
 \label{eq:SM-Ks-bound}
\end{equation}
whose sum over $j\in\mathbb{Z}$ is $\mathcal{O}(e^{as}\log(2+p))$, with truncation tail $|jh|\ge 2p$ bounded by $\mathcal{O}(e^{as}2^{-p})$. Approximating the finite clock integral $[0,R]$ by a positive Gauss rule $\{s_j,w_j\}$ satisfies $\sum_j w_j e^{as_j}\le\int_0^R e^{as}\mu_\nu(ds)\le E_\nu(a)$ (because the quadrature error for $e^{as}$ has the sign of its positive even derivative). Writing $\sin[(as+2)(\ii-jh)]$ as the difference of two exponentials factors each coefficient magnitude into one spatial table and two clock tables proportional to $e^{\pm(as+2)}$, with cross-phase $\pm(as+2)jh$ implemented during controlled selection on real samples $Q(x)=\frac{1-\ii x}{2}A+\frac{1+\ii x}{2}A^\dagger+\gamma(1+x^2)I$. This yields normalization $\mathcal{O}(E_\nu(a)\log(2+p))$ (exponent $t\gamma^{1/\alpha}$). Note that taking absolute wave weights can lose cancellation: e.g., at $\alpha=3/2$, $A=1+\ii/2$ satisfies $\arg A=\arctan(1/2)<\pi/4$ and decays algebraically, whereas Theorem~2(ii) attains constant normalization $C=\Theta(1)$.

\paragraph{4. All-order real-node infinite-product residue formula ($\alpha>1$).}
For any fixed $\alpha>1$, define $F(z)=E_\alpha[-t^\alpha(L+zH)]$ (so $F(\ii)=E_\alpha(-t^\alpha A)$) together with mesh $h$ and entire infinite product $P(z)$:
\begin{equation}
 h=\frac{\pi\cot(\pi/(2\alpha))}{1+t h_{\max}^{1/\alpha}},\qquad
 P(z)=\prod_{k=1}^\infty \left(1-\frac{z^2}{(hk)^{2\alpha}}\right).
 \label{eq:SM-realnode-def}
\end{equation}
Applying the residue theorem to $\frac{F(z)}{z(z-\ii)P(z)}$ yields the real-node expansion
\begin{equation}
 F(\ii)=P(\ii)F(0)-\ii P(\ii)\sum_{k=1}^\infty \sum_{q=\pm(hk)^\alpha}\frac{F(q)}{q(q-\ii)P'(q)}.
 \label{eq:SM-realnode-exp}
\end{equation}
To verify contour closure, set $\vartheta=\pi/(2\alpha)$, $\sigma=th_{\max}^{1/\alpha}$, $c=\max(0,\cos(\pi/\alpha))$, and $p=2\alpha>2$. For real $x$, Hermitian spectral calculus on $L+xH$ (with $L\succeq 0$ and $\|H\|\le h_{\max}$) and Eq.~\eqref{eq:SM-accall-envelope} give
\begin{equation}
 \|F(x)\|=\mathcal{O}\!\left(e^{c t\alpha_A^{1/\alpha}+\sigma|x|^{1/\alpha}}\right)\qquad (x\in\R).
 \label{eq:SM-Fx-real}
\end{equation}
By the Phragm\'en--Lindel\"of principle on the sector $0\le\arg(z^{1/\alpha})\le\pi/\alpha$, this extends to the upper half-plane (and by conjugation to the lower half-plane) as
\begin{equation}
 \|F(z)\|=\mathcal{O}\!\left(e^{c t\alpha_A^{1/\alpha}+\sigma b(z)}\right),\qquad
 b(z)=\frac{|z|^{1/\alpha}\cos\!\big((\arg z-\pi/2)/\alpha\big)}{\cos\vartheta}.
 \label{eq:SM-Fz-PL}
\end{equation}
For $P_p(v)=\prod_{k=1}^\infty(1-v/k^p)$ on $|\arg w|\le\pi/p$ ($v=w^p$), cancel $\sin(\pi w)/(\pi w)=\prod_{k=1}^\infty(1-w^2/k^2)$ and take the logarithmic derivative:
\begin{equation}
 \frac{d}{dw}\log\frac{P_p(w^p)}{\sin(\pi w)/(\pi w)}
 =\frac{1}{w}\sum_{k=1}^\infty g\!\left(\frac{k}{w}\right),\qquad
 g(v)=\frac{p}{1-v^p}-\frac{2}{1-v^2},\qquad g(0)=p-2.
 \label{eq:SM-gv-def}
\end{equation}
The singularity at $v=1$ is removable. Evaluating the two principal-value integrals on $(0,\infty)$ gives $\int_0^\infty g(v)\,dv=\pi\cot(\pi/p)$, preserved under rotating the contour to the ray of $1/w$. Because $p>2$ near $v=0$ and $g''(v)=\mathcal{O}(|v|^{-4})$ as $|v|\to\infty$, $g''$ is absolutely integrable uniformly along these rays; Euler--Maclaurin summation therefore gives
\begin{equation}
 \frac{1}{w}\sum_{k=1}^\infty g\!\left(\frac{k}{w}\right)
 =\pi\cot\!\left(\frac{\pi}{p}\right)-\frac{p-2}{2w}+\mathcal{O}(|w|^{-2}),
 \label{eq:SM-EM-sum}
\end{equation}
uniformly on $|\arg w|\le\pi/p$. Integrating in $w$ yields
\begin{equation}
 P_p(w^p)=C_p\,w^{-p/2}e^{\pi w\cot(\pi/p)}\sin(\pi w)\big(1+\mathcal{O}(|w|^{-1})\big).
 \label{eq:SM-Pp-asym}
\end{equation}
On $|w|=n+1/2$ in this sector, $|\sin(\pi w)|^2=\sin^2(\pi\Rea w)+\sinh^2(\pi\Ima w)$ is bounded below uniformly (by $\Omega(e^{2\pi|\Ima w|})$ when $|\Ima w|\ge 1/4$, and by a fixed positive constant when $|\Ima w|<1/4$ since $\Rea w=n+1/2+\mathcal{O}(1/n)$). Thus on $|z|=[h(n+1/2)]^\alpha$, $P(z)$ grows with exponent $(1+\sigma)b(z)$ up to algebraic factors; the fixed positive growth gap $(1+\sigma)b(z)-\sigma b(z)=b(z)$ forces the contour integral to vanish as $n\to\infty$. Differentiating Eq.~\eqref{eq:SM-Pp-asym} at each real zero $q=\pm r^\alpha$ ($r=hk$) gives the termwise decay bound
\begin{equation}
 \left|\frac{P(\ii)}{q(q-\ii)P'(q)}\right|\|F(q)\|
 =\mathcal{O}\!\left(e^{c t\alpha_A^{1/\alpha}+\sigma/\cos\vartheta}\,h\,\frac{r^{\alpha-1}e^{-r}}{\sqrt{1+r^{2\alpha}}}\right).
 \label{eq:SM-realnode-decay}
\end{equation}
Each Hermitian node $L+qH$ admits block-encoding at scale $\alpha_A\sqrt{1+q^2}$, while the rounded half-disk contour of Sec.~\ref{sec:SM-high-accretive} achieves the sharper class-wide NTOBE normalization.

\subsection{\texorpdfstring{Numerical checks above first order ($\alpha>1$)}{Numerical checks above first order}}
\label{sec:SM-high-numerics}

Setting $\alpha_A=1$ ($A=X$), we validate our contour quadratures on two nonnormal test matrices (each with $[L,H]\ne 0$) and the scalar growth witness:
\begin{equation}
 X_g=\begin{pmatrix}0.15 & 0.4\ii\\ 0.4\ii & 0.35\end{pmatrix},\qquad
 X_s=\begin{pmatrix}0.25 & 0.03\ii\\ 0.03\ii & 0.65\end{pmatrix},\qquad
 X=\ii.
 \label{eq:SM-num-matrices}
\end{equation}
On every contour panel we applied an $8$-point positive Gauss rule and compared against an independently evaluated $80$-decimal-digit Mittag-Leffler series:
\begin{itemize}
\item \emph{Rectangular and strict-sector contours (Table~\ref{tab:SM-validation}):} At $t=8$, the rectangular contour follows the four sides of $[-\eta,1+\eta]+\ii[-1-\eta,1+\eta]$ with $\eta=1/[16(1+t)]$, while the sector test follows the keyhole contour of Eq.~\eqref{eq:SM-ntfrac-rays}.
\item \emph{Rounded half-disk contour across $\alpha\in[1.5,5.5]$ (Table~\ref{tab:SM-half-disk}):} Traversing the circular arc of Eq.~\eqref{eq:SM-accall-contour} counterclockwise and descending the vertical chord at $t=8,\eta=1/144$ ($47\,848$ nodes) confirms $10^{-14}$--$10^{-16}$ relative accuracy and bounded scaled mass $(\sum_j 4|a_j|/\eta)/e^{c_\alpha t}$.
\item \emph{Higher-order sector $\alpha=5/2$ (Table~\ref{tab:SM-higher-witnesses}):} Evaluating the offset contour of Sec.~\ref{sec:SM-high-sector} at $\alpha=5/2$, $t=8$, $\rho\in\{1/2,1\}$, and $\theta\in\{0,\pi/4\}$---on the boundary scalar $X=\rho e^{\ii\theta}$, the diagonal matrix $\rho\,\operatorname{diag}(0.30,0.75)$ ($\theta=0$), and the Jordan block with diagonal $\rho(0.45+0.10\ii)$ and superdiagonal $0.16\rho$ ($\theta=\pi/4$)---gave a largest scaled error of $2.49\times 10^{-13}$ across all eight cases. Table~\ref{tab:SM-higher-witnesses} compares the scalar responses at $t=16,32,64$ against $\exp[t\rho^{1/\alpha}\cos((\pi-\theta)/\alpha)]$.
\item \emph{Real-node residue and quadratic wave checks:} For Eq.~\eqref{eq:SM-realnode-exp} at $\alpha=3/2$, $t=2$, $\alpha_A=0.5$, $h_{\max}=0.2$ with
\[
 L=\begin{pmatrix}0.2 & 0\\ 0 & 0.05\end{pmatrix},\qquad
 H=\begin{pmatrix}0.06 & 0.08\\ 0.08 & -0.02\end{pmatrix},\qquad
 A=L+\ii H,
\]
the operator errors at $4$, $8$, and $16$ pairs of nodes were $9.07\times 10^{-4}$, $2.52\times 10^{-6}$, and $3.54\times 10^{-11}$ against a $100$-digit matrix-series reference. For quadratic sampling Eq.~\eqref{eq:SM-wave-sub} with
\[
 L_0=\begin{pmatrix}0.05 & 0\\ 0 & 0.02\end{pmatrix},\qquad
 H_0=\begin{pmatrix}0.6 & 0.3\\ 0.3 & -0.5\end{pmatrix},\qquad
 A=\frac{L_0+\ii H_0}{\|L_0+\ii H_0\|},
\]
at $\alpha=3/2$, $t=20$, and $\alpha_A=1$, the relative operator error was $9.22\times 10^{-11}$, while the separated coefficient sum was $8.70\times 10^{-3}$ of the Taylor sum $C_{\mathrm{Tay}}$.
\end{itemize}

\begin{table}[!htbp]
\centering
\caption{Arithmetic validation at $t=8$. The rectangular error is the larger relative error for $X_g$ and $X=\ii$, with denominator $\max\{1,\norm{E_\alpha(-t^\alpha A)}\}$. The strict-sector column reports the absolute error for $X_s$. Node counts specify the classical quadrature meshes.}
\label{tab:SM-validation}
\small
\setlength{\tabcolsep}{11pt}
\renewcommand{\arraystretch}{1.22}
\begin{tabular}{@{}c rr rr@{}}
\toprule
 & \multicolumn{2}{c}{\textbf{Rectangular contour}} & \multicolumn{2}{c}{\textbf{Strict-sector contour}} \\
\cmidrule(lr){2-3}\cmidrule(lr){4-5}
$\alpha$ & Nodes $J_{\mathrm{rect}}$ & Relative error & Nodes $J_{\mathrm{sec}}$ & Absolute error \\
\midrule
1.25 & $55\,808$ & $7.69\times 10^{-14}$ & $2\,888$ & $1.79\times 10^{-13}$ \\
1.50 & $55\,808$ & $2.51\times 10^{-14}$ & $4\,632$ & $5.82\times 10^{-14}$ \\
1.75 & $55\,808$ & $8.90\times 10^{-15}$ & $9\,824$ & $1.43\times 10^{-13}$ \\
\bottomrule
\end{tabular}
\end{table}

\begin{table}[!htbp]
\centering
\caption{Rounded half-disk contour of Eq.~\eqref{eq:SM-accall-contour} at $t=8$ and $\eta=1/144$ ($47\,848$ quadrature nodes). Error columns report $\|\widetilde{M}-M\|/\max(1,\|M\|)$ for $M=E_\alpha(-t^\alpha A)$; the final column gives the discrete coefficient mass with inverse-encoding scale $4/\eta$, divided by $e^{c_\alpha t}$.}
\label{tab:SM-half-disk}
\small
\setlength{\tabcolsep}{11pt}
\renewcommand{\arraystretch}{1.22}
\begin{tabular}{@{}c rr r@{}}
\toprule
 & \multicolumn{2}{c}{\textbf{Relative operator error}} & \\
\cmidrule(lr){2-3}
$\alpha$ & General matrix $X_g$ & Imaginary witness $X=\ii$ & Scaled mass \\
\midrule
1.5 & $2.55\times 10^{-14}$ & $1.91\times 10^{-14}$ & 67.66 \\
2.0 & $6.99\times 10^{-15}$ & $6.46\times 10^{-15}$ & 58.04 \\
2.5 & $1.27\times 10^{-15}$ & $1.40\times 10^{-15}$ & 56.46 \\
3.5 & $2.86\times 10^{-15}$ & $3.68\times 10^{-15}$ & 59.14 \\
5.5 & $9.83\times 10^{-16}$ & $2.83\times 10^{-15}$ & 46.29 \\
\bottomrule
\end{tabular}
\end{table}

\begin{table}[!htbp]
\centering
\caption{Higher-order scalar witnesses at $\alpha=5/2$. Entries give $|E_\alpha(-t^\alpha A)|/\exp[t\rho^{1/\alpha}\cos((\pi-\theta)/\alpha)]$. Under $\theta=0$, the first column fixes $X=\rho$ while the second chooses $X\in[0,\rho]$ at each time so the two leading branches add in phase. Under $\theta=\pi/4$, the final column fixes $X=\rho e^{\ii\theta}$.}
\label{tab:SM-higher-witnesses}
\small
\setlength{\tabcolsep}{10pt}
\renewcommand{\arraystretch}{1.22}
\begin{tabular}{@{}c r rr r@{}}
\toprule
 &  & \multicolumn{2}{c}{\textbf{$\theta=0$ (positive axis)}} & \textbf{$\theta=\pi/4$} \\
\cmidrule(lr){3-4}\cmidrule(lr){5-5}
$\rho$ & $t$ & Endpoint ($X=\rho$) & Aligned mode ($X\in[0,\rho]$) & Endpoint ($X=\rho e^{\ii\theta}$) \\
\midrule
0.5 & 16 & 0.409 & 0.145 & 0.400 \\
0.5 & 32 & 0.382 & 0.203 & 0.400 \\
0.5 & 64 & 0.436 & 0.398 & 0.400 \\
\addlinespace[4pt]
1.0 & 16 & 0.705 & 0.338 & 0.400 \\
1.0 & 32 & 0.444 & 0.143 & 0.400 \\
1.0 & 64 & 0.307 & 0.197 & 0.400 \\
\bottomrule
\end{tabular}
\end{table}

\section{An NTOBE for a Matrix Polynomial on a Convex Numerical Range}
\label{sec:SM-poly}

\subsection{Normalization gains for Chebyshev polynomials, upwind differences, and diameter relations}
\label{sec:SM-poly-examples}

\paragraph{1. Defective two-site matrix under Chebyshev polynomials $T_d$.}
Let $T_d$ be the degree-$d$ Chebyshev polynomial of the first kind ($T_d(\cos\theta)=\cos(d\theta)$). Consider the $2\times 2$ nonnormal matrix with single eigenvalue $1$:
\begin{equation}
 N=\begin{pmatrix}0 & 0\\ 1 & 0\end{pmatrix},\qquad
 A=I+N,\qquad
 T_d(A)=T_d(1)I+T_d'(1)N=\begin{pmatrix}1 & 0\\ d^2 & 1\end{pmatrix},
 \label{eq:SM-cheb-matrix}
\end{equation}
using $N^2=0$, $T_d(1)=1$, and $T_d'(1)=d^2$. Because $W(N)$ is the closed disk of radius $1/2$ about zero, $W(A)$ is the disk $\{z:|z-1|\le 1/2\}$. Setting input scale $\alpha_A=2$, we compare $\|T_d(A)\|_2$, the numerical-range maximum, and the full-disk maximum:
\begin{align}
 \|T_d(A)\|_2&=\frac{d^2+\sqrt{d^4+4}}{2},\nonumber\\
 \max_{z\in W(A)}|T_d(z)|&=T_d(3/2),\nonumber\\
 \max_{|z|\le 2}|T_d(z)|&=|T_d(2\ii)|\ge T_d(2).
 \label{eq:SM-poly-chebyshev-scales}
\end{align}
To verify the second equality, note that all roots $\cos\theta_j$ of $T_d$ are real and strictly less than $1$; thus $T_d(1+w)$ is a positive multiple of $\prod_{j=1}^d(w+1-\cos\theta_j)$ with $1-\cos\theta_j>0$, whose largest modulus on $|w|\le 1/2$ is attained at $w=+1/2$. To verify the third equality, note that $\ii^{-d}T_d(\ii x)$ satisfies the recurrence $q_{k+1}(x)=2xq_k(x)+q_{k-1}(x)$ starting from $1,x$, so all its coefficients are nonnegative; hence $|T_d(z)|$ is maximized on $|z|\le 2$ at $z=2\ii$. For $x>1$, $T_d(x)\sim(x+\sqrt{x^2-1})^d/2$, so the numerical-range scale grows exponentially more slowly than the full-disk bound, even though $\|T_d(A)\|_2$ grows only as $d^2$. At $d=8$, the numerical-range circuit has scale $4T_8(3/2)=4414$, the full-disk scale is $|T_8(2\ii)|=51\,841$ (with the real point $z=2$ already giving $T_8(2)=18\,817$), and the actual norm is $\|T_8(A)\|_2\approx 64.016$.

\paragraph{2. Open-chain upwind difference and sharpness of Crouzeix's inequality.}
Let $S_n$ denote the forward shift on an $n$-site open chain ($S_n e_j=e_{j+1}$ for $1\le j<n$, $S_n e_n=0$). Define the upwind difference matrix and degree-$d$ polynomial ($1\le d<n$):
\begin{equation}
 A=\frac{I-S_n}{2},\qquad
 p(z)=(1-2z)^d,\qquad
 p(A)=S_n^d,\qquad
 p(A)e_1=e_{d+1},\qquad
 \|p(A)\|_2=1,
 \label{eq:SM-upwind-shift}
\end{equation}
with input scale $\alpha_A=1$. Putting $c_n=\cos(\pi/(n+1))$, the numerical range of $S_n$ is the closed disk of radius $c_n$ about zero~\cite{Wu1998Jordan,Haagerup1992Nilpotent}, which gives
\begin{align}
 W(A)&=\left\{z:\left|z-\frac{1}{2}\right|\le\frac{c_n}{2}\right\},\nonumber\\
 M=\max_{z\in W(A)}|p(z)|&=c_n^d,\qquad
 \max_{|z|\le 1}|p(z)|=|1-2(-1)|^d=3^d.
 \label{eq:SM-upwind-M}
\end{align}
As $d$ grows with $n>d$, $c_n^d\le 1$, so the $4M$ normalization stays within a constant factor ($\le 4$) of $\|p(A)\|_2=1$. On $e_1$, the full-disk scale gives ideal success probability $9^{-d}$, whereas scale $4M$ gives $1/(16c_n^{2d})\ge 1/16$. At $n=3$ and $d=2$, $p(A)=e_3 e_1^\dagger$ and $M=1/2$, so $\|p(A)\|_2=2M=1$ (Crouzeix's constant $2$ is sharp), and scales $9$, $4M=2$, and $2M=1$ yield success probabilities $1/81$, $1/4$, and $1$, respectively.

\paragraph{3. Class benchmark, degenerate cases, enlargement trade-off, and intrinsic diameter estimates.}
For any compact convex enclosure $W(A)\subseteq K\subseteq\{|z|\le\alpha_A\}$ with $D=\max_{z,w\in K}|z-w|$ and $M=\max_{z\in K}|p(z)|$, Crouzeix's inequality gives $\|p(A)\|\le 2M$~\cite{LoristSchwenninger2026,Jin2026Crouzeix}, while scalar inputs $A=zI$ ($z\in K$) attain $M$, yielding
\begin{equation}
 M\le C_\star=\sup_{\substack{W(A)\subseteq K\\ \|A\|\le\alpha_A}}\|p(A)\|\le 2M.
 \label{eq:SM-poly-class-scale}
\end{equation}
Hence scale $4M$ satisfies $2\le 4M/C_\star\le 4$ (an NTOBE). (If $K=\{c\}$ is a single point, then $A=cI$ and $p(A)=p(c)I$; a nonzero constant polynomial $p(z)=c$ gives $(c/|c|)I$ at scale $|c|$ with zero queries; $p\equiv 0$ gives the zero block at any positive scale.)

Setting $K=W(A)$ expresses the query bound in dimensionless form through $W(X)=W(A)/\alpha_A$:
\begin{equation}
 M=\max_{z\in W(X)}|p(\alpha_A z)|,\qquad
 \frac{\alpha_A d^2}{\operatorname{diam}W(A)}=\frac{d^2}{\operatorname{diam}W(X)}.
 \label{eq:SM-poly-dimless}
\end{equation}
Enlarging $K$ can leave $M$ unchanged while increasing $D$, lowering the query bound at the same normalization: for $p(z)=z^d$ and $A=\operatorname{diag}(1-\ell,1)$ ($0<\ell<1$, $\alpha_A=1$), both $W(A)=[1-\ell,1]$ ($D=\ell$) and the unit disk ($D=2$) give $M=1$. For exact $K=W(A)$, $D$ can also be estimated directly from $A$: the spectral spreads of $L=(A+A^\dagger)/2$ and $H=(A-A^\dagger)/(2\ii)$ are the horizontal and vertical widths of $W(A)$, whose larger value lies in $[D/\sqrt{2},D]$; for any eigenvalue $\lambda$ of $A$, $D/2\le\|A-\lambda I\|\le 2D$ (since $\lambda\in W(A)$ and the operator norm is at most twice the numerical radius); and for normal $A$, $D$ equals the spectral diameter.

\subsection{Quadrature for the Cauchy integral on an exterior conformal map}
\label{sec:SM-poly-quadrature}

We now prove Theorem~3 of the main text for compact convex $W(A)\subseteq K\subseteq\{|z|\le\alpha_A\}$ with $D=\operatorname{diam}K>0$, $d=\deg p\ge 1$, $M=\max_K|p|>0$, and $0<\epsilon_{\mathrm{BE}}\le 1/4$.

Let $\psi$ map $\{|w|>1\}$ conformally onto $\C\setminus K$ with $\psi(\infty)=\infty$ and $\psi'(\infty)>0$ (for a line segment, $\psi$ is the translated, rotated, and scaled Joukowski map). Put $r_d=e^{1/d}$. Applying the maximum modulus principle at $\infty$ to $p(\psi(w))/w^d$ and $\psi(w)/w$ on $\{|w|>1\}$ gives on $|w|=r_d$:
\begin{equation}
 |p(\psi(w))|\le r_d^d M=e\,M,\qquad
 |\psi(w)|\le r_d\,\alpha_A.
 \label{eq:SM-poly-maxmod}
\end{equation}
For $z=\psi(w)$ ($|w|=r_d$), put $h=\dist(z,K)$ and define the computable distance certificate $h_*(w)=(r_d-1)|\psi'(w)|/4$. We prove
\begin{equation}
 h_*(w)=\frac{(r_d-1)|\psi'(w)|}{4},\qquad
 \frac{D}{8d^2}\le h,\qquad
 \frac{h}{16}\le h_*(w)\le h.
 \label{eq:SM-poly-contour-geometry}
\end{equation}

\emph{Proof of $D/(8d^2)\le h$:} Choose a nearest point $x\in K$ with $|z-x|=h$ and an endpoint $y\in K$ of a diameter of $K$ such that $|x-y|\ge D/2$. By convexity, the segment $[x,y]$ lies inside $K$. The exterior Green function of $K$ at $z$ is $\log|w|$; enlarging $[x,y]$ to $K$ can only decrease this potential, and $[x,y]$ has the explicit Joukowski potential $\operatorname{arcosh}\frac{|z-x|+|z-y|}{|x-y|}$. Using $|z-x|=h$ and $|z-y|\le h+|x-y|$ gives
\begin{align}
 \frac{1}{d}=\log|w|
 &\le\operatorname{arcosh}\frac{|z-x|+|z-y|}{|x-y|}\nonumber\\
 &\le\operatorname{arcosh}\!\left(1+\frac{2h}{|x-y|}\right)\nonumber\\
 &\le\operatorname{arcosh}\!\left(1+\frac{4h}{D}\right)\nonumber\\
 &\le\sqrt{\frac{8h}{D}},
 \label{eq:SM-green-bound}
\end{align}
where $\operatorname{arcosh}(1+u)\le\sqrt{2u}$ for $u\ge 0$. Squaring both sides gives $h\ge D/(8d^2)$.

\emph{Proof of $h/16\le h_*(w)\le h$:} Applying Koebe's quarter theorem~\cite{Duren1983} to $\psi$ on the open disk of radius $r_d-1$ about $w$ (which lies inside $\{|\xi|>1\}$) shows that $\psi$ covers the disk of radius $\frac{1}{4}(r_d-1)|\psi'(w)|=h_*(w)$ around $z$ inside $\C\setminus K$, so $h\ge h_*(w)$. Applying Koebe's quarter theorem to $\psi^{-1}$ on the open disk of radius $h$ about $z$ (inside $\C\setminus K$) shows that $\psi^{-1}$ covers the disk of radius $\frac{h}{4|\psi'(w)|}$ around $w$ inside $\{|\xi|>1\}$, so $r_d-1\ge\frac{h}{4|\psi'(w)|}$, i.e., $h_*(w)\ge h/16$. Moreover, $\|(zI-A)v\|\ge|z-v^\dagger Av|\ge h$ for unit $v$ gives $\|(zI-A)^{-1}\|\le 1/h\le 1/h_*(w)$.

Now set for $0\le j<m$:
\begin{equation}
 w_j=r_d e^{2\pi\ii j/m},\qquad
 z_j=\psi(w_j),\qquad
 \omega_j=\frac{w_j\psi'(w_j)}{m},\qquad
 h_j=h_*(w_j),
 \label{eq:SM-poly-quad-nodes}
\end{equation}
and define the finite quadrature operator
\begin{equation}
 Y=\frac{1}{4M}\sum_{j=0}^{m-1}\omega_j p(z_j)(z_j I-A)^{-1}.
 \label{eq:SM-poly-discrete-target}
\end{equation}
Substituting $z=\psi(w)$ into Cauchy's formula and writing $g(w)=p(\psi(w))w\psi'(w)(\psi(w)I-A)^{-1}$ yields
\begin{equation}
 p(A)=\frac{1}{2\pi\ii}\oint_{|w|=r_d} g(w)\frac{dw}{w},\qquad
 4M\,Y=\frac{1}{m}\sum_{j=0}^{m-1}g(w_j).
 \label{eq:SM-poly-cauchy-g}
\end{equation}
Because $g(w)=\mathcal{O}(w^d)$ as $w\to\infty$, its Laurent series on $\{|w|>1\}$ takes the form $g(w)=\sum_{k=-\infty}^d g_k w^k$ with $g_0=p(A)$. On the intermediate circle $|w|=\sqrt{r_d}$, Koebe's quarter theorem gives $\|w\psi'(w)(\psi(w)I-A)^{-1}\|\le\frac{4\sqrt{r_d}}{\sqrt{r_d}-1}=\mathcal{O}(d)$ and $|p(\psi(w))|\le\sqrt{e}\,M$, so $\|g(w)\|=\mathcal{O}(dM)$ on $|w|=\sqrt{r_d}$. Whenever $m>d$, the root-of-unity identity
\begin{equation}
 \frac{1}{m}\sum_{j=0}^{m-1}e^{2\pi\ii jk/m}=
 \begin{cases}
  1, & m\mid k,\\
  0, & m\nmid k
 \end{cases}
\end{equation}
eliminates all terms except $k=0$ and negative multiples $k=-\ell m$ ($\ell\ge 1$). Applying Cauchy's coefficient estimate $\|g_{-\ell m}\|\le\mathcal{O}(dM)(\sqrt{r_d})^{\ell m}$ gives periodic trapezoidal convergence~\cite{Trefethen2014}:
\begin{align}
 \|4M\,Y-p(A)\|
 &\le\sum_{\ell=1}^\infty \|g_{-\ell m}\|\,r_d^{-\ell m}\nonumber\\
 &\le\mathcal{O}(dM)\sum_{\ell=1}^\infty r_d^{-\ell m/2}\nonumber\\
 &=\frac{\mathcal{O}(dM)}{e^{m/(2d)}-1}.
 \label{eq:SM-poly-trap}
\end{align}
Choosing $m=\mathcal{O}(d\log((d+1)/\epsilon_{\mathrm{BE}}))$ (rounded up to a power of $2$) ensures $\|Y-p(A)/(4M)\|\le\epsilon_{\mathrm{BE}}/8$.

\subsection{\texorpdfstring{Triangular linear system, $5$-way block-encoding, and Beckermann Faber-energy bounds}{Triangular linear system, 5-way block-encoding, and Beckermann Faber-energy bounds}}
\label{sec:SM-poly-system}

For any input $x$, the shifted equations $(z_j I-A)x_j=x$ and readout $4My=\sum_{j=0}^{m-1}\omega_j p(z_j)x_j$ yield $y=Yx$. Introducing an input scaling row $\eta x=u$ ($\eta>0$) and storing $4y$ in the final coordinate gives the unscaled linear system
\begin{equation}
 \begin{pmatrix}
  \eta I & 0 & \cdots & 0 & 0\\
  -I & z_0 I-A & \cdots & 0 & 0\\
  \vdots & \vdots & \ddots & \vdots & \vdots\\
  -I & 0 & \cdots & z_{m-1}I-A & 0\\
  0 & -\omega_0 p(z_0)I & \cdots & -\omega_{m-1}p(z_{m-1})I & MI
 \end{pmatrix}
 \begin{pmatrix}
  x\\ x_0\\ \vdots\\ x_{m-1}\\ 4y
 \end{pmatrix}
 =\begin{pmatrix}
  u\\ 0\\ \vdots\\ 0\\ 0
 \end{pmatrix}.
 \label{eq:SM-poly-unscaled-system}
\end{equation}
Store in the node register the rescaled node vectors
\begin{equation}
 v_j=(\mathcal{V}x)_j=\frac{\sqrt{d}\,h_j}{4\sqrt{m}}\,x_j=\frac{\sqrt{d}\,h_j}{4\sqrt{m}}(z_j I-A)^{-1}x,
 \label{eq:SM-poly-vj}
\end{equation}
and define the known scalars, block diagonal operator $\mathcal{D}$, uniform input column $J$, and readout row $\mathcal{C}$:
\begin{align}
 \kappa&=\max\!\left\{\sqrt{d},\,\max_j\frac{|z_j|+\alpha_A}{h_j}\right\}, &
 \mathcal{D}&=\bigoplus_{j=0}^{m-1}\frac{z_j I-A}{\kappa h_j},\nonumber\\
 c_j&=\frac{m\omega_j p(z_j)}{\sqrt{d}\,M h_j}, &
 s&=\max\!\left\{1,\,\max_j|c_j|\right\},\nonumber\\
 J&=\frac{1}{\sqrt{m}}\begin{pmatrix}I\\ \vdots\\ I\end{pmatrix}, &
 \mathcal{C}&=\frac{1}{\sqrt{m}}\begin{pmatrix}c_0 I & \cdots & c_{m-1}I\end{pmatrix}.
 \label{eq:SM-poly-node-scales}
\end{align}
Multiplying $\mathcal{C}$ by $\mathcal{V}x$ cancels the scaling factors identically:
\begin{align}
 \mathcal{C}\mathcal{V}x
 &=\sum_{j=0}^{m-1}\frac{c_j}{\sqrt{m}}\cdot\frac{\sqrt{d}\,h_j}{4\sqrt{m}}(z_j I-A)^{-1}x\nonumber\\
 &=\frac{1}{4M}\sum_{j=0}^{m-1}\omega_j p(z_j)(z_j I-A)^{-1}x
 =Yx.
 \label{eq:SM-CV-Y}
\end{align}
From Eq.~\eqref{eq:SM-poly-contour-geometry} and Eq.~\eqref{eq:SM-poly-maxmod}, we have
\begin{align}
 h_j&\ge\frac{D}{128d^2}, &
 \frac{|z_j|+\alpha_A}{h_j}&\le\frac{128(r_d+1)\alpha_A d^2}{D},\nonumber\\
 \frac{m|\omega_j|}{h_j}&=\frac{4r_d}{r_d-1}=\mathcal{O}(d), &
 |c_j|&=\frac{m|\omega_j|\,|p(z_j)|}{\sqrt{d}\,M h_j}=\mathcal{O}(\sqrt{d}).
\end{align}
Since $D\le 2\alpha_A$ and the inverse of the $j$th diagonal block is $\kappa h_j(z_j I-A)^{-1}$ (norm at most $\kappa$), we obtain
\begin{equation}
 \kappa=\mathcal{O}\!\left(\frac{\alpha_A d^2}{D}\right),\qquad
 s=\mathcal{O}(\sqrt{d}),\qquad
 \|\mathcal{D}^{-1}\|\le\kappa.
 \label{eq:SM-poly-node-costs}
\end{equation}

On the three coordinate spaces (of dimensions $n$, $mn$, and $n$, labeled $\ket{\mathrm{in}}$, $\ket{j}$, and $\ket{\mathrm{out}}$), assemble the square matrix
\begin{equation}
 \mathcal{S}=\begin{pmatrix}
  \eta I & 0 & 0\\
  -\dfrac{\sqrt{d}}{4\kappa}J & \mathcal{D} & 0\\
  0 & -\dfrac{1}{s}\mathcal{C} & \dfrac{1}{4s}I
 \end{pmatrix},\qquad
 \eta=\frac{1}{100\big[(1+4e)\kappa+s\big]}.
 \label{eq:SM-poly-constraints}
\end{equation}
\paragraph{1. Block-encoding $\mathcal{S}/5$ with $\mathcal{O}(1)$ matrix queries.}
Each of the five nonzero blocks in Eq.~\eqref{eq:SM-poly-constraints} is a contraction:
\begin{itemize}
\item $\eta I$ and $\frac{1}{4s}I$: scalar rotations on $\ket{\mathrm{in}}$ and $\ket{\mathrm{out}}$;
\item $-\frac{\sqrt{d}}{4\kappa}J$: mapping $\ket{\mathrm{in}}$ to $m^{-1/2}\sum_{j=0}^{m-1}\ket{j}$ with scalar factor $\frac{\sqrt{d}}{4\kappa}\le\frac{1}{4}$ and minus phase;
\item $\mathcal{D}$: on node $\ket{j}$, $\mathcal{D}_j=\frac{z_j}{\kappa h_j}I-\frac{\alpha_A}{\kappa h_j}X$, whose two coefficient magnitudes sum to at most $1$ by Eq.~\eqref{eq:SM-poly-node-scales}; preparing these weights on a selector, attaching their phases, adding a zero-signal branch for any unused weight, and applying \emph{one} controlled call to $U_A$ on the $X$ branch acts on all $j$ in superposition;
\item $-\frac{1}{s}\mathcal{C}$: applying a flag rotation conditioned on $\ket{j}$ with success amplitude $-c_j/s$ and projecting onto the uniform label $m^{-1/2}\sum_j\bra{j}$ returns $-\frac{1}{\sqrt{m}}\sum_j(c_j/s)v_j=-(\mathcal{C}/s)v$.
\end{itemize}
Preparing and unpreparing an equal superposition over these five branches yields a unitary $U_{\mathcal{S}}$ satisfying
\begin{equation}
 (\bra{0}\otimes I)U_{\mathcal{S}}(\ket{0}\otimes I)=\frac{1}{5}\mathcal{S}
 \label{eq:SM-US-block}
\end{equation}
using $\mathcal{O}(1)$ calls to $U_A$ or $U_A^\dagger$ (with unused binary coordinate labels assigned a zero signal, on which our odd polynomial vanishes).

\paragraph{2. Exact inverse of $\mathcal{S}$ and Beckermann's collective Faber-energy bound.}
Allowing arbitrary residuals $(u,r,w)$ in $\mathcal{S}(x,v,y_{\mathrm{store}})^\top=(u,r,w)^\top$ gives row by row:
\begin{align}
 x&=\frac{u}{\eta},\nonumber\\
 v&=\mathcal{D}^{-1}\!\left(\frac{\sqrt{d}}{4\kappa}Jx+r\right)=\mathcal{V}x+\mathcal{D}^{-1}r=\frac{1}{\eta}\mathcal{V}u+\mathcal{D}^{-1}r,\nonumber\\
 y_{\mathrm{store}}&=4sw+4\mathcal{C}v=\frac{4}{\eta}Yu+4\mathcal{C}\mathcal{D}^{-1}r+4sw.
\end{align}
Reading off the three block columns gives
\begin{equation}
 \mathcal{S}^{-1}=\begin{pmatrix}
  \eta^{-1}I & 0 & 0\\
  \eta^{-1}\mathcal{V} & \mathcal{D}^{-1} & 0\\
  4\eta^{-1}Y & 4\mathcal{C}\mathcal{D}^{-1} & 4sI
 \end{pmatrix},\qquad
 \left[\frac{\eta}{4}\mathcal{S}^{-1}\right]_{\mathrm{out,in}}=Y.
 \label{eq:SM-poly-inverse-readout}
\end{equation}

To bound $\|\mathcal{C}\mathcal{D}^{-1}\|$ and $\|\mathcal{V}\|$ jointly across all nodes, define
\begin{equation}
 G_j=w_j\psi'(w_j)(z_j I-A)^{-1},\qquad
 K_d=\frac{2}{(1-r_d^{-m})\sqrt{1-r_d^{-2}}}.
 \label{eq:SM-Gj-Kd}
\end{equation}
The Faber polynomials $F_\ell$ of $K$ ($F_0=1$) have generating function $\frac{w\psi'(w)}{\psi(w)-z}=\sum_{\ell=0}^\infty F_\ell(z)w^{-\ell}$ (since changing variables $\zeta=\psi(w)$ in the Laurent coefficient integral extracts the polynomial part of $(\psi^{-1}(\zeta))^\ell$ at $z$). Applying the same contour identity to $(\zeta I-A)^{-1}$ gives $G_j=\sum_{\ell=0}^\infty F_\ell(A)w_j^{-\ell}$. By Beckermann's convex numerical-range estimate~\cite[Theorem~1.1]{Beckermann2005}, $\|F_\ell(A)\|\le 2$ for every $\ell\ge 1$, so the series converges absolutely. For any unit vector $u$, grouping $\ell=b+am$ ($0\le b<m$, $a\ge 0$) and applying root-of-unity orthogonality yields
\begin{align}
 \frac{1}{m}\sum_{j=0}^{m-1}\|G_j u\|^2
 &=\sum_{b=0}^{m-1}\left\|\sum_{a=0}^\infty r_d^{-(b+am)}F_{b+am}(A)u\right\|^2\nonumber\\
 &\le\sum_{b=0}^{m-1}\left(\sum_{a=0}^\infty 2\,r_d^{-(b+am)}\right)^2\nonumber\\
 &=\frac{4\sum_{b=0}^{m-1}r_d^{-2b}}{(1-r_d^{-m})^2}
 \le K_d^2.
 \label{eq:SM-faber-energy-steps}
\end{align}
Taking adjoints and reversing Fourier phases yields the same estimate for $G_j^\dagger u$. For $m>d$ and $r_d=e^{1/d}$, we have $r_d^{-m}<e^{-1}$ and $(1-e^{-2/d})^{-1}\le 1+d/2$, giving $K_d\le 4\sqrt{d}$:
\begin{equation}
 \max\left\{\left\|\frac{1}{m}\sum_{j=0}^{m-1}G_j^\dagger G_j\right\|^{1/2},\,
            \left\|\frac{1}{m}\sum_{j=0}^{m-1}G_j G_j^\dagger\right\|^{1/2}\right\}
 \le K_d\le 4\sqrt{d}.
 \label{eq:SM-poly-faber-energy}
\end{equation}

Using Eq.~\eqref{eq:SM-poly-faber-energy}, we bound both blocks cleanly:
\begin{itemize}
\item The $j$th block of $\mathcal{C}\mathcal{D}^{-1}$ is $\frac{\kappa p(z_j)}{M\sqrt{dm}}G_j$. Since $|p(z_j)|\le eM$,
\begin{align}
 (\mathcal{C}\mathcal{D}^{-1})(\mathcal{C}\mathcal{D}^{-1})^\dagger
 &=\frac{\kappa^2}{dm}\sum_{j=0}^{m-1}\frac{|p(z_j)|^2}{M^2}\,G_j G_j^\dagger\nonumber\\
 &\preceq\frac{e^2\kappa^2}{d}\cdot(16d)\,I=(4e\kappa)^2 I
 \quad\Longrightarrow\quad
 \|\mathcal{C}\mathcal{D}^{-1}\|\le 4e\kappa.
 \label{eq:SM-CD-bound}
\end{align}
\item In $\mathcal{V}$, $h_j(z_j I-A)^{-1}=\frac{h_j}{w_j\psi'(w_j)}G_j$ with $\big|\frac{h_j}{w_j\psi'(w_j)}\big|=\frac{r_d-1}{4r_d}\le\frac{1}{4d}$, so
\begin{align}
 \|\mathcal{V}u\|^2
 &=\frac{d}{16m}\sum_{j=0}^{m-1}\frac{h_j^2}{|w_j\psi'(w_j)|^2}\|G_j u\|^2\nonumber\\
 &\le\frac{d}{16}\cdot\frac{1}{16d^2}\,(4\sqrt{d})^2\|u\|^2
 =\frac{1}{16}\|u\|^2
 \quad\Longrightarrow\quad
 \|\mathcal{V}\|\le\frac{1}{4}.
 \label{eq:SM-V-col-bound}
\end{align}
\end{itemize}

\emph{Why node-by-node estimation loses an extra factor of $d$.}
If one omits $\sqrt{d}$ from $\mathcal{V}$, $c_j$, and the $(2,1)$ block of $\mathcal{S}$, then $\mathcal{C}\mathcal{V}=Y$ and $\|\mathcal{V}\|\le 1/4$ still follow node by node from $h_j\|(z_j I-A)^{-1}\|\le 1$, but $s=\mathcal{O}(d)$. Using only $\|\mathcal{C}\mathcal{D}^{-1}\|\le s\kappa$ then forces $\eta=[100(\kappa+s\kappa+s)]^{-1}$, giving $\eta^{-1}=\mathcal{O}(d\kappa)=\mathcal{O}(\alpha_A d^3/D)$. The collective Faber bound Eq.~\eqref{eq:SM-poly-faber-energy} removes this extra power of $d$.

Finally, separating the first block column of $(\eta/4)\mathcal{S}^{-1}$ in Eq.~\eqref{eq:SM-poly-inverse-readout} from its second and third columns---whose combined norm is at most $\eta(\|\mathcal{D}^{-1}\|+\|\mathcal{C}\mathcal{D}^{-1}\|+s)\le 1/100$---and using Crouzeix's inequality $\|p(A)/(4M)\|\le 1/2$ together with $\|Y-p(A)/(4M)\|\le\epsilon_{\mathrm{BE}}/8\le 1/32$ (hence $\|Y\|\le 17/32$) yields
\begin{align}
 \left\|\frac{\eta}{4}\mathcal{S}^{-1}\right\|
 &\le\sqrt{\frac{1+\|\mathcal{V}\|^2}{16}+\|Y\|^2}+\frac{1}{100}\nonumber\\
 &\le\sqrt{\frac{1+1/16}{16}+\left(\frac{17}{32}\right)^2}+\frac{1}{100}\nonumber\\
 &=\sqrt{\frac{357}{1024}}+\frac{1}{100}<\frac{5}{8}.
 \label{eq:SM-poly-inverse-slack}
\end{align}
Hence on the valid space,
\begin{equation}
 \sigma_{\min}\!\left(\frac{\mathcal{S}}{5}\right)
 =\frac{1}{5\|\mathcal{S}^{-1}\|}
 >\frac{2\eta}{25}=:h,
 \label{eq:SM-poly-h}
\end{equation}
with all singular values lying in $[h,1]$ and $h^{-1}=\mathcal{O}(\kappa)=\mathcal{O}(\alpha_A d^2/D)$.

\subsection{\texorpdfstring{Single-QSVT circuit, endpoint $2M$ clipping, Hamiltonian readout, and literature comparison}{Single-QSVT circuit, endpoint 2M clipping, Hamiltonian readout, and literature comparison}}
\label{sec:SM-poly-qsvt}

Let $\mathcal{S}/5=U\Sigma V^\dagger$ be the singular value decomposition of $\mathcal{S}/5$. Apply the odd polynomial $q(x)$ of Lemma~\ref{lem:SM-reciprocal} with $h=2\eta/25$ and $\epsilon_{\mathrm{inv}}=\epsilon_{\mathrm{BE}}/4$ via QSVT~\cite{Gilyen2019} to the \emph{adjoint} block $(\mathcal{S}/5)^\dagger=V\Sigma U^\dagger$. Because $(5h/8)(\mathcal{S}/5)^{-1}=(\eta/4)\mathcal{S}^{-1}$, the transformed block satisfies
\begin{equation}
 \left\|Vq(\Sigma)U^\dagger-\frac{\eta}{4}\mathcal{S}^{-1}\right\|
 =\left\|q(\Sigma)-\frac{5h}{8}\Sigma^{-1}\right\|
 \le\frac{\epsilon_{\mathrm{BE}}}{4}.
 \label{eq:SM-poly-qsvt-err}
\end{equation}
Selecting the coordinate labels $(\bra{\mathrm{out}}\otimes I)Vq(\Sigma)U^\dagger(\ket{\mathrm{in}}\otimes I)$ leaves the entire system register free and extracts $Y$ up to error $\epsilon_{\mathrm{BE}}/4$. Allotting $\epsilon_{\mathrm{BE}}/4$ to finite elementary gate synthesis gives the final block $Z_{\mathrm{out}}$ obeying
\begin{equation}
 \left\|Z_{\mathrm{out}}-\frac{p(A)}{4M}\right\|
 \le\underbrace{\frac{\epsilon_{\mathrm{BE}}}{4}}_{\text{inverse}}
 +\underbrace{\frac{\epsilon_{\mathrm{BE}}}{8}}_{\text{quadrature}}
 +\underbrace{\frac{\epsilon_{\mathrm{BE}}}{4}}_{\text{synthesis}}
 <\epsilon_{\mathrm{BE}},
 \label{eq:SM-poly-budget}
\end{equation}
using total matrix queries
\begin{equation}
 Q_{4M}=\mathcal{O}\!\left(\frac{\alpha_A d^2\log(1/\epsilon_{\mathrm{BE}})}{D}\right).
 \label{eq:SM-poly-single-inverse-cost}
\end{equation}

\paragraph{1. Reducing the normalization to the sharp Crouzeix endpoint $2M$.}
First construct a block $Z=U_Z\Sigma_Z V_Z^\dagger$ approximating $p(A)/(4M)$ to error $\epsilon_{\mathrm{BE}}/8$, so $\|Z\|\le 1/2+\epsilon_{\mathrm{BE}}/8$. Define the odd Lipschitz clipping function $g(x)=\max(-1,\min(1,2x))$ on $[-1,1]$, and convolve the $2\pi$-periodic function $g(\cos\theta)$ with the normalized positive Jackson kernel proportional to $(\sin(N\theta/2)/\sin(\theta/2))^4$. This kernel has trigonometric degree $2N-2$: integrating over $|\theta|\le 1/N$ gives an unnormalized integral $\Omega(N^3)$, while $|\sin(N\theta/2)/\sin(\theta/2)|\le\min\{N,\pi/|\theta|\}$ bounds the unnormalized integral by $\mathcal{O}(N^3)$ and the unnormalized first absolute moment by $\mathcal{O}(N^2)$, giving normalized first moment $\mathcal{O}(1/N)$ on $[-\pi,\pi]$. Hence the convolution is bounded by $1$ and approximates the Lipschitz function $g(\cos\theta)$ uniformly to error $\mathcal{O}(1/N)$. Evenness in $\theta$ and sign reversal under $\theta\mapsto\theta+\pi$ retain only odd cosine harmonics, yielding a unit-bounded real odd polynomial of degree $\mathcal{O}(1/\epsilon_{\mathrm{BE}})$ approximating $g$ to $\epsilon_{\mathrm{BE}}/4$ on $[-1,1]$. Applying QSVT to $Z$, note that $U_Z g(\Sigma_Z)V_Z^\dagger$ differs from $2Z$ only on singular values with $2\sigma_j(Z)>1$, so
\begin{equation}
 \big\|U_Z g(\Sigma_Z)V_Z^\dagger-2Z\big\|=(2\|Z\|-1)_+\le\frac{\epsilon_{\mathrm{BE}}}{4}.
 \label{eq:SM-clip-err}
\end{equation}
Adding the polynomial approximation error $\epsilon_{\mathrm{BE}}/4$ and $\|2Z-p(A)/(2M)\|\le\epsilon_{\mathrm{BE}}/4$ attains $p(A)/(2M)$ within error $\epsilon_{\mathrm{BE}}$, incurring an additional $\mathcal{O}(1/\epsilon_{\mathrm{BE}})$ multiplicative query factor.

\paragraph{2. Alternative Hamiltonian-simulation readout and classical gate loading.}
The quadrature sum $Y$ also admits a Hamiltonian-simulation readout: setting $\mathcal{H}(Z)=\bigl(\begin{smallmatrix}0 & Z\\ Z^\dagger & 0\end{smallmatrix}\bigr)$, compressing $\bigoplus_{j=0}^{m-1}\mathcal{H}(p(z_j)G_j/(2M))$ (each node having scale $\mathcal{O}(d)$ by Eq.~\eqref{eq:SM-poly-contour-geometry}) onto the uniform node state yields $\mathcal{H}(2Y)$. Simulating the compressed Hamiltonian and combining forward and backward unitaries produces $\sin(\pi\mathcal{H}(2Y)/4)$~\cite{Gilyen2019}. Since $\|2Y\|\le 17/16$, its norm is at most $\sin(17\pi/64)<1$, on which the unit-bounded odd Taylor polynomials of $(2/\pi)\arcsin x$ converge geometrically to recover $\mathcal{H}(Y)$. The direct inverse Eq.~\eqref{eq:SM-poly-inverse-readout} gives the single-logarithmic bound directly.

Classically, evaluating $p(z_j)$ and the conformal data at all $m$ nodes and loading them via a direct multiplexor uses $\mathcal{O}(m)$ addressed rotations per call to $U_{\mathcal{S}}$; rounding elementary angles so their errors sum within the unused budget in Eq.~\eqref{eq:SM-poly-budget} suffices by telescoping. For comparison with earlier non-Hermitian algorithms: contour quadrature~\cite{Takahira2022,Chen2026Contour} evaluates shifted inverses via LCU without bounding the $\ell_1$ sum to $\Theta(M)$; Low and Su~\cite[Theorems~5 and~10]{LowSu2024} construct polynomial operator blocks for real spectra and use Faber expansions for state preparation on general spectra; Ref.~\cite[Lemma~6]{ZhangWuYuan2025} takes a certified output norm (giving $p(A)/(4M)$ when supplied with $2M$) with final amplification and query cost expressed in Faber coefficients and derivatives; and regular unitary dilation~\cite{Gutierrez2026Regular} uses $d$ queries at the full-disk scale.

\subsection{\texorpdfstring{Proof of the worst-case $\Omega(\alpha_A d^2/D)$ query lower bound}{Proof of the worst-case quadratic-degree query lower bound}}
\label{sec:SM-poly-lower}

For any integer $d\ge 2$ and $r>0$, define the diagonal Hermitian pair and Chebyshev polynomial
\begin{equation}
 A_0=\operatorname{diag}(-r,\,r,\,r),\qquad
 A_1=\operatorname{diag}\!\big(-r,\,r,\,r\cos(\pi/d)\big),\qquad
 p(z)=T_d\!\left(\frac{z}{r}\right).
 \label{eq:SM-poly-lower-pair}
\end{equation}
Both matrices share the exact same numerical range $W(A_0)=W(A_1)=[-r,r]$, diameter $D=2r$, and scalar maximum $M=\max_{[-r,r]}|T_d(z/r)|=1$. Direct evaluation via $T_d(\cos\phi)=\cos(d\phi)$ gives
\begin{equation}
 p(A_0)=\operatorname{diag}\!\big((-1)^d,\,1,\,1\big),\qquad
 p(A_1)=\operatorname{diag}\!\big((-1)^d,\,1,\,-1\big),
 \label{eq:SM-poly-lower-eval}
\end{equation}
so the two normalized target blocks $p(A_0)/(4M)$ and $p(A_1)/(4M)$ differ in operator norm by $1/2$.

For any supplied oracle scale $\alpha_A\ge 2r=D$, build valid input oracles $U_{A_0},U_{A_1}$ by taking the direct sum over the three diagonal sites of
\begin{equation}
 U(\xi)=\begin{pmatrix}\xi & \sqrt{1-\xi^2}\\ \sqrt{1-\xi^2} & -\xi\end{pmatrix},\qquad
 \xi=\frac{\text{diagonal entry of }A_i}{\alpha_A}\in\left[-\frac{1}{2},\,\frac{1}{2}\right].
 \label{eq:SM-poly-Uxi}
\end{equation}
On $|\xi|\le 1/2$, the derivatives of all entries of $U(\xi)$ are bounded by an absolute constant. Since $1-\cos(\pi/d)\le\pi^2/(2d^2)$, the two input unitaries (as well as their controlled versions and adjoints) differ in operator norm by
\begin{equation}
 \|U_{A_0}-U_{A_1}\|
 =\mathcal{O}\!\left(\frac{r[1-\cos(\pi/d)]}{\alpha_A}\right)
 =\mathcal{O}\!\left(\frac{r}{\alpha_A d^2}\right).
 \label{eq:SM-poly-oracle-diff}
\end{equation}
Let $Z_0,Z_1$ denote the output blocks produced after $Q$ queries on oracles $U_{A_0},U_{A_1}$. Combining the triangle inequality with the $Q$-step hybrid replacement argument yields
\begin{equation}
 \frac{1}{2}-2\epsilon_{\mathrm{BE}}
 \le\|Z_0-Z_1\|
 \le Q\cdot\mathcal{O}\!\left(\frac{r}{\alpha_A d^2}\right).
 \label{eq:SM-poly-hybrid-ineq}
\end{equation}
For any fixed block accuracy $\epsilon_{\mathrm{BE}}\le 1/8$, the left-hand side is at least $1/4$, forcing
\begin{equation}
 Q=\Omega\!\left(\frac{\alpha_A d^2}{D}\right)\qquad (\alpha_A\ge D,\ \epsilon_{\mathrm{BE}}\le 1/8).
 \label{eq:SM-poly-query-lower}
\end{equation}
Because both matrices are diagonal Hermitian with identical fixed numerical range $[-r,r]$, this establishes the worst-case quadratic degree and input-scale lower bound of Theorem~3.

\end{document}